\documentclass[aps,prx,reprint,superscriptaddress,longbibliography,floatfix]{revtex4-2}

\usepackage{amsmath,amssymb,bm,mathtools}
\usepackage{graphicx}
\usepackage{xcolor}
\usepackage{etoolbox}
\usepackage{microtype}

\usepackage[colorlinks=true,allcolors=blue]{hyperref}
\newcommand{\ket}[1]{\lvert #1\rangle}
\newcommand{\bra}[1]{\langle #1\rvert}
\newcommand{\dd}{\mathop{}\!\mathrm{d}}
\newcommand{\ii}{\mathrm{i}}
\newcounter{theorem}
\newenvironment{theorem}[1][]{%
  \par\medskip\refstepcounter{theorem}\noindent
  \textbf{Theorem~\thetheorem%
  \if\relax\detokenize{#1}\relax\else\ (#1)\fi.}\enspace
  \normalfont\ignorespaces}%
  {\par\medskip}

\begin{document}

\title{Unified Framework for Quantum State Transfer through Multimode Channels}

\author{Xiang Deng}
\thanks{These authors contributed equally to this work}
\affiliation{National Laboratory of Solid State Microstructures, School of Physics, Nanjing University, Nanjing 210093, China}
\affiliation{Shishan Laboratory, Nanjing University, Suzhou 215163, China}
\affiliation{Jiangsu Key Laboratory of Quantum Information Science and Technology, Nanjing University, Suzhou 215163, China}
\author{Wei Xin}
\thanks{These authors contributed equally to this work}
\affiliation{National Laboratory of Solid State Microstructures, School of Physics, Nanjing University, Nanjing 210093, China}
\affiliation{Shishan Laboratory, Nanjing University, Suzhou 215163, China}
\affiliation{Jiangsu Key Laboratory of Quantum Information Science and Technology, Nanjing University, Suzhou 215163, China}
\affiliation{Synergetic Innovation Center of Quantum Information and Quantum Physics, University of Science and Technology of China, Hefei, Anhui 230026, China}
\affiliation{Hefei National Laboratory, Hefei 230088, China}

\author{Haoyang Cai}
\affiliation{National Laboratory of Solid State Microstructures, School of Physics, Nanjing University, Nanjing 210093, China}
\affiliation{Shishan Laboratory, Nanjing University, Suzhou 215163, China}
\affiliation{Jiangsu Key Laboratory of Quantum Information Science and Technology, Nanjing University, Suzhou 215163, China}
\affiliation{Synergetic Innovation Center of Quantum Information and Quantum Physics, University of Science and Technology of China, Hefei, Anhui 230026, China}
\affiliation{Hefei National Laboratory, Hefei 230088, China}
\author{Muyao Yan}
\affiliation{National Laboratory of Solid State Microstructures, School of Physics, Nanjing University, Nanjing 210093, China}
\affiliation{Shishan Laboratory, Nanjing University, Suzhou 215163, China}
\affiliation{Jiangsu Key Laboratory of Quantum Information Science and Technology, Nanjing University, Suzhou 215163, China}
\author{Yuyang Zhou}
\affiliation{National Laboratory of Solid State Microstructures, School of Physics, Nanjing University, Nanjing 210093, China}
\affiliation{Shishan Laboratory, Nanjing University, Suzhou 215163, China}
\affiliation{Jiangsu Key Laboratory of Quantum Information Science and Technology, Nanjing University, Suzhou 215163, China}
\author{Xudong Liao}
\affiliation{National Laboratory of Solid State Microstructures, School of Physics, Nanjing University, Nanjing 210093, China}
\affiliation{Shishan Laboratory, Nanjing University, Suzhou 215163, China}
\affiliation{Jiangsu Key Laboratory of Quantum Information Science and Technology, Nanjing University, Suzhou 215163, China}
\author{Xiangmin Yu}
\affiliation{National Laboratory of Solid State Microstructures, School of Physics, Nanjing University, Nanjing 210093, China}
\affiliation{Shishan Laboratory, Nanjing University, Suzhou 215163, China}
\affiliation{Jiangsu Key Laboratory of Quantum Information Science and Technology, Nanjing University, Suzhou 215163, China}

\author{Yu Zhang}
\affiliation{National Laboratory of Solid State Microstructures, School of Physics, Nanjing University, Nanjing 210093, China}
\affiliation{Shishan Laboratory, Nanjing University, Suzhou 215163, China}
\affiliation{Jiangsu Key Laboratory of Quantum Information Science and Technology, Nanjing University, Suzhou 215163, China}
\author{Shaoxiong Li}
\affiliation{National Laboratory of Solid State Microstructures, School of Physics, Nanjing University, Nanjing 210093, China}
\affiliation{Shishan Laboratory, Nanjing University, Suzhou 215163, China}
\affiliation{Jiangsu Key Laboratory of Quantum Information Science and Technology, Nanjing University, Suzhou 215163, China}
\affiliation{Synergetic Innovation Center of Quantum Information and Quantum Physics, University of Science and Technology of China, Hefei, Anhui 230026, China}
\affiliation{Hefei National Laboratory, Hefei 230088, China}
\author{Jie Zhao}
\affiliation{National Laboratory of Solid State Microstructures, School of Physics, Nanjing University, Nanjing 210093, China}
\affiliation{Shishan Laboratory, Nanjing University, Suzhou 215163, China}
\affiliation{Jiangsu Key Laboratory of Quantum Information Science and Technology, Nanjing University, Suzhou 215163, China}
\author{Xinsheng Tan}
\affiliation{National Laboratory of Solid State Microstructures, School of Physics, Nanjing University, Nanjing 210093, China}
\affiliation{Shishan Laboratory, Nanjing University, Suzhou 215163, China}
\affiliation{Jiangsu Key Laboratory of Quantum Information Science and Technology, Nanjing University, Suzhou 215163, China}
\affiliation{Synergetic Innovation Center of Quantum Information and Quantum Physics, University of Science and Technology of China, Hefei, Anhui 230026, China}
\affiliation{Hefei National Laboratory, Hefei 230088, China}

\author{Wen Zheng}
\email{zhengwen@nju.edu.cn}
\affiliation{National Laboratory of Solid State Microstructures, School of Physics, Nanjing University, Nanjing 210093, China}
\affiliation{Shishan Laboratory, Nanjing University, Suzhou 215163, China}
\affiliation{Jiangsu Key Laboratory of Quantum Information Science and Technology, Nanjing University, Suzhou 215163, China}
\affiliation{LaunchQ (Suzhou) Technology Co., Ltd., Suzhou 215163, China}
\author{Yang Yu}
\email{yuyang@nju.edu.cn}
\affiliation{National Laboratory of Solid State Microstructures, School of Physics, Nanjing University, Nanjing 210093, China}
\affiliation{Shishan Laboratory, Nanjing University, Suzhou 215163, China}
\affiliation{Jiangsu Key Laboratory of Quantum Information Science and Technology, Nanjing University, Suzhou 215163, China}
\affiliation{Synergetic Innovation Center of Quantum Information and Quantum Physics, University of Science and Technology of China, Hefei, Anhui 230026, China}
\affiliation{Hefei National Laboratory, Hefei 230088, China}
\affiliation{LaunchQ (Suzhou) Technology Co., Ltd., Suzhou 215163, China}

\date{\today}

\begin{abstract}
Coherent quantum state transfer across multimode optical, microwave, and acoustic channels sits at the intersection of quantum optics, non-Markovian control, and modular quantum networks.
When transfer times approach the one-way transit time $t_0$, however, single-mode protocols suffer off-resonant leakage, while unidirectional matching fails because returning echoes break Markovianity and reflection-free finite-time depletion requires a diverging switch-off coupling.
Here we unify standing-wave exchange and traveling-wave photon transfer via effective-source inversion (ESI), treating the products of each node's local coupling and state amplitude as prescribed sources driving the channel modes.
Evaluating the causal channel response determines the multimode trajectory by quadrature and yields the bounded local couplings algebraically,
establishing necessary and sufficient conditions for exact finite-time transfer that
recover adiabatic passage, dressed-state shortcuts, sequential SWAP, asynchronous dark-state conditions, and the Cirac--Zoller--Kimble--Mabuchi protocol.
Crucially, we prove that returning echoes are necessary for exact transfer,
while causality enforces transfer durations $T>3t_0$ and an unavoidable time-integrated channel occupation above $t_0$.
Across the non-Markovian regime, ESI yields two smooth protocol families, based on integer-delay phase matching and spectral zeros, enabling on-demand retrieval and surpassing the unidirectional error floor in low-loss channels.
Finally, in a two-stage exchange, a timed pause cancels the dominant detuned-mode contribution to the swap error.
Together, these results turn propagation memory from an obstacle into a controllable resource for distributed quantum networks.
\end{abstract}

\maketitle

\section{Introduction}
\label{sec:introduction}

Scaling quantum processors beyond single devices and linking remote nodes into quantum networks both rely on coherent state transfer across spatially extended channels~\cite{Kimble2008,Awschalom2021,Bravyi2022,Azuma2023,Barral2025}.
In modular architectures, microwave waveguides, coaxial cables, optical fibers and cavities, and acoustic resonators serve as low-loss interconnects bridging distant qubits, chips, or cryogenic stages~\cite{Bienfait2019,Deng2025,Ritter2012,Axline2018,Magnard2020,Niu2023,Storz2023,Qiu2025,Yam2025}.
Unlike engineered qubit chains with individually addressable intermediate sites, such distributed channels offer no direct access to their internal modes; instead, control is confined to the channel boundaries through local modulation of the node frequencies or node-channel couplings~\cite{Yin2013,Pechal2014,Blais2021,Sheremet2023,Xu2026}.
A central challenge is therefore to orchestrate multimode interference solely via boundary control, achieving complete finite-time transfer between the nodes while leaving every channel mode unpopulated~\cite{Malekakhlagh2024,HeZhang2025}.

Historically, two well-known paradigms have guided the design of quantum state-transfer protocols.
In the single-mode regime, where node-channel couplings and modulation rates remain well below the free spectral range (FSR) to isolate a single resonant bus mode, transfer is achieved via stimulated Raman adiabatic passage (STIRAP)~\cite{Gaubatz1990,Pellizzari1997,Vitanov2017,Li2021,Chang2020}, resonant or sequential SWAP operations~\cite{Sillanpaa2007,Burkhart2021,Niu2023,Mollenhauer2025}, or shortcuts to adiabaticity~\cite{Berry2009,GueryOdelin2019} such as dressed-state superadiabatic transitionless driving (SATD)~\cite{Baksic2016,Du2016,Zheng2022}.
At the opposite extreme lies the traveling-wave continuum, where a shaped photon wave packet carries the excitation across a long link; here, the Cirac--Zoller--Kimble--Mabuchi (CZKM) protocol exploits time-reversal symmetry within a cascaded Markovian model to match receiver absorption to sender emission~\cite{GardinerCollett1985,Gardiner1993,Carmichael1993,Cirac1997,Yao2005,Korotkov2011,Wenner2014,Li2022Flying}.
Despite their broad success across atomic, cavity-QED, and photonic platforms~\cite{Gaubatz1990,Hagley1997,Ritter2012,Du2016}, these two paradigms rest on disparate physical descriptions (coherent exchange through a single standing-wave mode versus unidirectional propagation of a flying wave packet), leaving their connection across intermediate link lengths opaque~\cite{Vogell2017}.

More recently, superconducting-circuit experiments spanning link lengths from centimeters to tens of meters~\cite{Axline2018,Kurpiers2018,CampagneIbarcq2018,Leung2019,Zhong2019,Magnard2020,Burkhart2021,Chang2020,Niu2023,Mollenhauer2025,Zhong2021,Yan2022,Kannan2023,Storz2023,Grebel2024,Almanakly2025,Qiu2025,Yam2025,HernandezAnton2026,Li2026Qutrit,Wang2026} have pushed both paradigms into an intermediate regime, exposing a sharp trade-off between transfer speed and fidelity.
From the single-mode side, lengthening the link shrinks the FSR, requiring weaker couplings and slower transfers to avoid leakage into off-resonant modes.
Conversely, once the transfer duration becomes comparable to the one-way propagation time $t_0$, multiple channel modes participate coherently and returning radiation can reach the emitter before emission ends, complicating control design and invalidating the cascaded Markovian assumption of standard CZKM theory.
A separate difficulty persists even without feedback: exact finite-time depletion of an emitter into a traveling wave requires a divergent switch-off coupling, whereas any bounded coupling incurs truncation errors~\cite{Nurdin2016,Dong2025}.
Together, these limitations leave fast, exact state transfer with bounded local controls seemingly out of reach in finite-length multimode channels.

Recent theoretical studies have pushed into this multimode regime via multimode superadiabatic driving~\cite{Malekakhlagh2024}, deterministic finite-link protocols~\cite{Penas2022}, pulse optimization~\cite{Chen2026}, photon-echo synchronization~\cite{Jiang2026}, and time-delayed collective bosonic dynamics~\cite{BarahonaPascual2025}.
In particular, the asynchronous dark-state condition (ADSC)~\cite{HeZhang2025} links emission and absorption through delayed source matching at the shortest causal delay $t_d=t_0$, clarifying the high performance of pitch-and-catch experiments in moderately short links~\cite{Zhong2019,Grebel2024,Qiu2025,HernandezAnton2026} while still permitting residual emitter excitation and leaving bounded realizability across arbitrary delays unresolved.
More broadly, eliminating the channel modes generates a non-Markovian memory kernel~\cite{Grimsmo2015,Pichler2016,Sheremet2023} that defeats local-in-time inverse engineering, such as single-mode shortcuts to adiabaticity~\cite{Berry2009,Chen2010STA,Masuda2010FastForward,Baksic2016,GueryOdelin2019} and CZKM wave-packet shaping~\cite{Cirac1997,Korotkov2011,Wenner2014}, because inverting a prescribed node trajectory requires accounting for all previously emitted radiation~\cite{Dong2025}.
These challenges leave two fundamental issues unresolved.
Across arbitrary link lengths where neither the single-mode nor the traveling-wave description applies, a unified physical principle governing exact finite-time state transfer with bounded local controls has remained elusive.
Equally unclear is whether coherent reflections represent merely a non-Markovian obstacle to be suppressed, or an essential, controllable resource for mediating quantum information.

\begin{figure}[!t]
 \centering
 \includegraphics[width=\columnwidth]{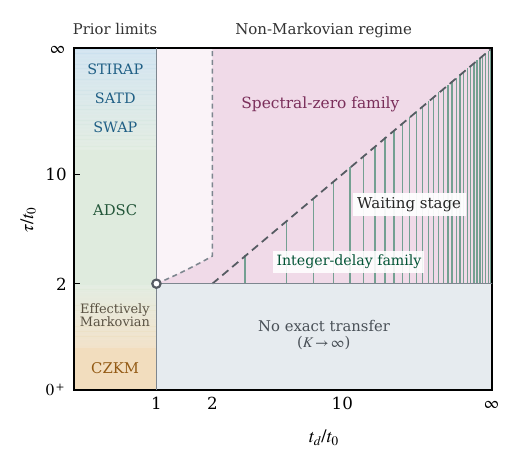}
 \caption{Unified state-transfer protocol map in the effective-source inversion framework.
  The left band schematically groups established limits,
  including single-mode schemes (STIRAP, SATD, SWAP), ADSC, and traveling-wave CZKM matching.
  On the right, $t_d$ is the absorption onset delay and $\tau$ is the emission duration, both normalized to the one-way transit time $t_0$.
  In the ideal delay line, exact transfer with bounded local couplings is impossible for $\tau\le 2t_0$ (gray band), since the emitter retains a nonzero excitation when the earliest echo returns, while symmetric spectral-zero protocols exist throughout both pink regions.
  In the darker pink region, we also construct exact protocols for every finite mode cutoff $K$.
  The sloping segment of the gray dashed boundary traces the short-window branch $\tau=t_d+t_0$, along which emission ends just as radiation generated by the receiver can first reach the emitter and the transfer time approaches the unattainable three-transit limit (open circle).
  Green vertical lines show odd-integer-delay protocols ($\tau\le t_d$), and the charcoal dashed diagonal ($t_d=\tau$) separates overlapping pulses from protocols with a waiting stage below it.}
 \label{fig:unified-regime-map}
\end{figure}

Here we answer both questions by treating the products of the local couplings and node amplitudes as independent effective emission and absorption sources driving the channel modes.
Prescribing these source histories and evaluating the linear causal channel response directly yields the local channel fields, multimode state, and node populations by quadrature, from which the physical boundary controls follow algebraically while retaining non-Markovian memory.
We refer to this control reconstruction as effective-source inversion (ESI).
In the traveling-wave limit, the effective emission source reduces to the emitted photon wave packet,
whereas in the single-mode limit it directly encodes the dressed-state dynamics.
ESI thus establishes a unified framework connecting standing-wave exchange and traveling-wave transfer across arbitrary mode numbers and delays (Fig.~\ref{fig:unified-regime-map}),
even where no propagating-photon picture applies (extensions beyond the broadband equidistant-mode model are developed in Appendix~\ref{app:general-mode-inversion}).
Rather than merely reparametrizing known schemes, ESI reveals how established paradigms emerge as distinct limits of a single exact non-Markovian protocol map.
In this unified picture, canceling returning echoes recovers traveling-wave CZKM matching while exposing its switch-off divergence as a singular limit, whereas broadening asymmetric pulses continuously recovers single-mode SATD and STIRAP dark states. Likewise, separating emission and absorption generalizes sequential SWAP through resonant-mode storage, while odd-transit delays extend finite-mode ADSC into echo-regularized branches.
Formulating state transfer in source space yields three main advances:

(i)~\emph{Exact realizability criterion.}
We prove necessary and sufficient conditions (final mode closure, population positivity, and endpoint control boundedness) for a prescribed pair of real effective sources to realize exact finite-time transfer under bounded local controls (Theorem~\ref{thm:completeness}). This criterion separates the spectral condition that empties the channel from the local conditions required to deplete the emitter, yields a canonical algebraic control reconstruction, and organizes all established limits alongside our multimode constructions, as shown in Fig.~\ref{fig:unified-regime-map} and Table~\ref{tab:source-space-map}.

(ii)~\emph{New multimode mechanisms, echo regularization, and causal limits.}
Across the non-Markovian interior ($t_d>t_0$), we construct two smooth analytical families:
odd-integer-delay phase-matched protocols and continuous-delay spectral-zero protocols,
in which each port independently leaves zero net amplitude in every detuned mode (green lines and pink regions in Fig.~\ref{fig:unified-regime-map}).
Unlike one-transit delayed matching, both families remain uniformly bounded across arbitrary mode cutoffs $K$ and in the continuum limit, where symmetric spectral-zero protocols span the entire causally allowed quadrant $t_d>t_0,\,\tau>2t_0$. Physically, returning round-trip echoes sustain a nonzero terminal field at the emitter, assisting depletion by interference to eliminate the switch-off coupling divergence of unidirectional matching.
Conversely, in an initially empty, lossless, dispersionless delay line, we prove that returning radiation is necessary for exact bounded transfer, enforcing the sharp bounds $T>3t_0$ and time-integrated channel occupation $\mathcal A_{\mathrm{ch}}>t_0$; both limits are approached simultaneously along a short-window spectral-zero branch.

(iii)~\emph{Hardware performance, programmable storage, and two-stage exchange.}
We prove uniform $O(K^{-1})$ waveform convergence as $K\to\infty$,
guaranteeing at most an $O(K^{-1})$ population error when applying the infinite-mode waveform at finite $K$,
and establish equal-duration, equal-peak-coupling crossovers showing where echo-regularized exact transfer surpasses the unidirectional error floor in realistic cryogenic links. Beyond one-way fidelity, spectral-zero protocols exhibit strong timing-error resilience and turn an idle waiting stage into lossless on-demand retrieval from the resonant mode~\cite{Axline2018,Bao2021}. Finally, extending ESI via exact fractional transfer yields a two-stage bidirectional exchange protocol~\cite{Lacour2006} in which a timed interstage wait actively cancels dominant nearest-detuned-mode residuals, together with an exact identity linking swap errors directly to initial thermal-photon leakage in passive linear cavity networks~\cite{Vermersch2017,Xiang2017,Qiu2026}.

The remainder of this paper is organized as follows.
Section~\ref{sec:unified-framework} formulates ESI, establishes the exact realizability theorem, and recovers the single-mode and traveling-wave limits.
Section~\ref{sec:perfect-conditions} constructs the integer-delay and spectral-zero families, explains the echo-regularization mechanism, and presents the delay-line causal limits.
Section~\ref{sec:numerical-results} evaluates channel occupation, dissipative crossovers, infinite-mode boundedness, calibration robustness, and on-demand retrieval.
Section~\ref{sec:main-application} develops two-stage bidirectional exchange, interstage phase cancellation, and initial thermal-noise decoupling, and Sec.~\ref{sec:discussion} discusses hardware scope and outlook (full proofs and extensions to general dispersive spectra are given in Appendices~\ref{app:real-amplitudes}--\ref{app:general-mode-inversion}).

\section{Unified description of state transfer}
\label{sec:unified-framework}

The field that carries the excitation can be a standing wave, a traveling pulse, or a superposition of many modes.
In each case both nodes act as sources for the field. We first derive the response to these sources and then ask which source histories the nodes can sustain as their populations change.

\subsection{Control reconstruction from effective sources}
\label{sec:source-response-inversion}

\begin{figure}[!t]
 \centering
 \includegraphics[width=\columnwidth]{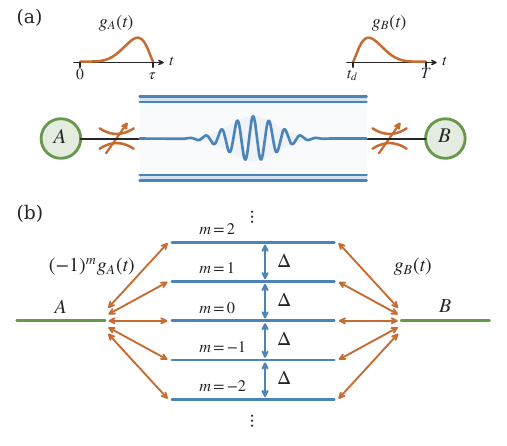}
 \caption{State transfer between nodes $A$ and $B$ through a multimode channel.
 (a) Emission control $g_A(t)$ acting on $[0,\tau]$ and absorption control $g_B(t)$ acting on $[t_d,T]$ (illustrated for equal source durations, $T=t_d+\tau$), with the blue profile depicting a propagating wave packet.
 (b) Representative channel modes with detunings $m\Delta$ from the common node resonance $\omega_0$ and angular-frequency spacing $\Delta$.
 Mode $m$ couples to $A$ with strength $(-1)^m g_A(t)$ and to $B$ with $g_B(t)$, where $(-1)^m$ encodes the alternating port parity.}
 \label{fig:source-inversion-schematic}
\end{figure}

In the setup of Fig.~\ref{fig:source-inversion-schematic}(a), an emitter node $A$ and an absorber node $B$,
each realized as a qubit or a single-mode cavity, couple to a multimode resonator via real time-dependent couplings $g_A(t)$ and $g_B(t)$, respectively.
Both nodes are resonant with the central channel mode ($\omega_A=\omega_B=\omega_0$). Within the broadband approximation, the coupling magnitudes are mode-independent;
with the alternating port phases shown in Fig.~\ref{fig:source-inversion-schematic}(b), the single-excitation Hamiltonian in the frame rotating at $\omega_0$ reads
\begin{equation}
\begin{aligned}
 H(t)&=\sum_m m\Delta\ket{C_m}\bra{C_m}\\
 &+\sum_m [g_B(t)\ket B+(-1)^mg_A(t)\ket A]\bra{C_m}+\mathrm{h.c.}
\end{aligned}
\label{eq:core-hamiltonian}
\end{equation}
Here $\ket A$ and $\ket B$ denote a single excitation in nodes $A$ and $B$, respectively, and $\ket{C_m}$ denotes one in channel mode $m$.
We retain $2K+1$ modes ($m=-K,\ldots,K$) with detunings $m\Delta$,
where $\Delta$ is the angular FSR; the alternating factor $(-1)^m$ reflects the standing-wave parity at opposite ends of a one-dimensional multimode resonator.
(Extensions of the inversion framework below to arbitrary finite spectra, mode-dependent couplings, detuned nodes, and complex controls are established in Appendix~\ref{app:general-mode-inversion},
while dissipation and hardware imperfections are analyzed in Sec.~\ref{sec:numerical-results}.)

By excitation-number conservation, the state takes the form
$\ket\psi=a\ket A+b\ket B+\sum_m c_m\ket{C_m}$,
where $a$ and $b$ are the node amplitudes and $c_m$ is the amplitude of channel mode $m$. For an excitation initially localized at $A$, the initial state is $a(0)=1$ and $b(0)=c_m(0)=0$.
Exact state transfer at time $T$ requires complete emitter depletion, $a(T)=0$, together with an empty channel, $\sum_m|c_m(T)|^2=0$ (equivalently, $c_m(T)=0$ for every retained mode);
excitation-number conservation then ensures unit absorption, $|b(T)|^2=1$.
Enforcing channel closure $c_m(T)=0$ alone, as in the ADSC~\cite{HeZhang2025}, does not by itself guarantee complete finite-time emitter depletion under bounded controls.

Eliminating the channel modes introduces a memory kernel into the node equations \cite{Grimsmo2015,Pichler2016,Sheremet2023} (see also Appendix~\ref{app:general-mode-inversion}),
making each node's evolution depend on its entire past history through the channel response.
Crucially, however, each channel mode is driven linearly by the products of the local controls and node amplitudes, $\ii\dot c_m=m\Delta c_m+g_B(t)b(t)+(-1)^mg_A(t)a(t)$.
Because the spectrum is symmetric under $m\mapsto -m$ and both the controls and initial state are real,
the node amplitudes $a(t)$ and $b(t)$ remain real throughout the evolution and $c_{-m}(t)=-c_m(t)^*$ (Appendix~\ref{app:real-amplitudes}).
Introducing an overall scale $\alpha>0$ so that the source normalization can be chosen freely,
we define the real effective emission and absorption sources
\begin{equation}
 s_A(t)=\frac{g_A(t)a(t)}{\alpha},\qquad
 s_B(t)=-\frac{g_B(t)b(t)}{\alpha},
 \label{eq:effective-sources}
\end{equation}
with $s_A$ confined to $[0,\tau]$ and $s_B$ to $[t_d,T]$ ($\tau\le T$). Here $\tau$ marks the end of emission (the emission duration in Fig.~\ref{fig:unified-regime-map}) and $t_d$ is the onset delay between $s_A$ and $s_B$; the minus sign in $s_B$ anticipates our canonical sign branch ($a\ge 0$, $b\le 0$) adopted below, on which nonnegative sources correspond to nonnegative couplings $g_A,g_B\ge 0$. In the continuum delay-line limit ($K\to\infty$), causality keeps $b(t)=0$, and hence $s_B(t)=0$, until the emitted front arrives at $t_0=\pi/\Delta$, so any nontrivial absorption onset requires $t_d\ge t_0$; at finite $K$, the algebraic inversion below holds for arbitrary $t_d\ge0$ (including overlapping single-mode protocols with $t_d=0$).

For prescribed couplings $(g_A,g_B)$, eliminating the channel modes leaves linear, history-dependent integro-differential equations for $(a,b)$; in the inverse design problem, however, both the controls and the node amplitudes are unknown and enter through the bilinear products $g_A a$ and $g_B b$. The central idea of ESI is to invert this design perspective by elevating the effective sources $(s_A,s_B)$ to independent primary design variables, from which the multimode dynamics follow by direct quadrature and the physical controls follow algebraically. Introducing the rephased, scaled mode amplitudes $\bar c_m(t)=(-1)^m c_m(t)/\alpha$, each channel mode is driven independently via $\ii\dot{\bar c}_m=m\Delta \bar c_m+s_A-(-1)^m s_B$; integrating from $\bar c_m(0)=0$ immediately yields
\begin{equation}
 \begin{aligned}
 \bar c_m(t)=-\ii\int_0^t &e^{-\ii m\Delta(t-t')}\\
 &\times[s_A(t')-(-1)^ms_B(t')]\dd t',
 \end{aligned}
 \label{eq:core-response}
\end{equation}
and the combined local channel fields $\mathcal E_A(t)=\ii\sum_m\bar c_m(t)$ and $\mathcal E_B(t)=\ii\sum_m(-1)^m\bar c_m(t)$ at nodes $A$ and $B$, which are real by spectral symmetry. Eliminating the controls from the node equations yields the excitation fluxes $\dd a^2/\dd t=-2\alpha^2 s_A\mathcal E_A$ and $\dd b^2/\dd t=2\alpha^2 s_B\mathcal E_B$ (Appendix~\ref{app:real-amplitudes}). Integrating backward from an empty emitter at switch-off [$a(\tau)=0$] and forward from an initially empty receiver [$b(0)=0$] expresses the node populations in terms of the causal integrals
\begin{equation}
 \begin{aligned}
  \mathcal P_A(t)&=2\int_t^{\tau} s_A(t')\mathcal E_A(t')\dd t',\\
  \mathcal P_B(t)&=2\int_0^t s_B(t')\mathcal E_B(t')\dd t',
 \end{aligned}
 \label{eq:core-tail}
\end{equation}
with $s_A$ extended by zero outside $[0,\tau]$ so that $\mathcal P_A(t)=0$ for $t\ge \tau$ (retaining a nonzero residual population $a(\tau)^2>0$ simply adds a constant offset to $a(t)^2$, as used for fractional transfer in Appendix~\ref{app:fractional-transfer}). For complete emission, $a(0)=1$ fixes $\alpha=\mathcal P_A(0)^{-1/2}$ (with $\mathcal P_A(0)>0$), so $\mathcal P_A(0)$ normalizes the node and channel populations.

Substituting the resulting node amplitudes back into Eq.~\eqref{eq:effective-sources} under the canonical sign convention $a\ge 0$ and $b\le 0$ reconstructs both the physical boundary controls and the full quantum state algebraically from the prescribed sources $s_A$ and $s_B$, without integrating any further equations of motion (Appendix~\ref{app:real-amplitudes}):
\begin{equation}
 \begin{aligned}
  g_A(t)&=\frac{s_A(t)}{\sqrt{\mathcal P_A(t)}},&
  g_B(t)&=\frac{s_B(t)}{\sqrt{\mathcal P_B(t)}},\\
  a(t)&=\sqrt{\frac{\mathcal P_A(t)}{\mathcal P_A(0)}},&
  b(t)&=-\sqrt{\frac{\mathcal P_B(t)}{\mathcal P_A(0)}},\\
  c_m(t)&=\frac{(-1)^m\bar c_m(t)}{\sqrt{\mathcal P_A(0)}}.
 \end{aligned}
 \label{eq:core-general-controls-state}
\end{equation}
In this canonical realization, we set $g_A(t)=0$ wherever $\mathcal P_A(t)=0$ and $g_B(t)=0$ wherever $\mathcal P_B(t)=0$. Complete emission ($a(\tau)=0$) forces the denominator $\sqrt{\mathcal P_A(t)}$ to vanish as $t\to\tau^-$ (just as $b(0)=0$ forces $\sqrt{\mathcal P_B(t)}\to0$ at absorption onset $t\to t_d^+$), exposing endpoint boundedness directly in source space.

\subsection{Physical realizability of effective sources}
\label{sec:completeness}

Which source histories can the nodes sustain as their populations change? Equation~\eqref{eq:core-general-controls-state} exposes the central difficulty: an empty node contributes no source field of its own (although it can still respond to an incident field), so each effective source must vanish rapidly enough as its node empties to keep the required coupling finite. The following theorem gives the exact necessary and sufficient realizability conditions.

\begin{theorem}[Exact transfer with bounded controls]
\label{thm:completeness}
For the Hamiltonian~\eqref{eq:core-hamiltonian}, consider bounded sources $s_A$ and $s_B$ on the active intervals specified after Eq.~\eqref{eq:effective-sources}.
Starting from $\ket A$, bounded controls on these intervals realize the prescribed sources through Eq.~\eqref{eq:effective-sources} for some $\alpha>0$ and transfer the excitation completely to node $B$ at time $T$ if and only if the following conditions hold.
\begin{enumerate}
 \item[(i)] \emph{Mode closure.} Every retained channel mode is empty at the end of the protocol, $\bar c_m(T)=0$.
 \item[(ii)] \emph{Physical populations.} The population integrals satisfy $\mathcal P_A(0)>0$ and $\mathcal P_A(t),\mathcal P_B(t)\ge0$ throughout the protocol.
 \item[(iii)] \emph{Bounded coupling.} For some finite coupling bound $g_*>0$,
  $|s_A(t)|\le g_*\sqrt{\mathcal P_A(t)}$ and $|s_B(t)|\le g_*\sqrt{\mathcal P_B(t)}$.
\end{enumerate}
When these conditions hold, Eq.~\eqref{eq:core-general-controls-state} gives a canonical realization with $\alpha=\mathcal P_A(0)^{-1/2}$ satisfying $|g_A(t)|,|g_B(t)|\le g_*$, and the sources uniquely determine the node populations and channel amplitudes.
\end{theorem}

Theorem~\ref{thm:completeness} replaces a nonlinear, history-dependent inverse problem with direct spectral and integral constraints in source space, cleanly separating channel closure from physical realizability. The distinction is immediate for a constant rectangular emission source $s_A(t)=t_0^{-1}$ on $(0,t_0)$ paired with its delayed copy $s_B(t)=s_A(t-t_0)$ ($\tau=t_d=t_0$, $T=2t_0$). This ADSC pair empties every retained channel mode at $T=2t_0$ and keeps $\mathcal P_{A,K}(t)>0$ prior to switch-off with $\mathcal E_{A,K}(t_0)=1$ (Appendix~\ref{app:rectangular-response-bounds}), satisfying conditions~(i) and~(ii) at every finite cutoff $K$.
Because the source stays nonzero while $\mathcal P_{A,K}(t)\sim 2(t_0-t)/t_0$ vanishes, however, condition~(iii) fails and the required coupling diverges as
$g_{A,K}(t)\sim\bigl[2t_0(t_0-t)\bigr]^{-1/2}$.
Perfect cancellation of the channel field alone therefore does not guarantee a physically realizable protocol; moreover, as shown in Sec.~\ref{sec:continuous-transfer}, even continuously vanishing delayed-copy sources $s_B(t)=s_A(t-t_0)$ violate condition~(iii) in the infinite-mode limit.

A common positive rescaling of both sources leaves the reconstructed controls and physical trajectory unchanged. Appendix~\ref{app:completeness-proof} proves Theorem~\ref{thm:completeness} in full $L^\infty$ (bounded measurable, almost-everywhere) generality and catalogs the control sign freedoms at interior population zeros, while Appendix~\ref{app:general-mode-inversion} extends the criterion to arbitrary finite spectra, detuned nodes, and complex controls.

\subsection{Time-reversed source pairs}
\label{sec:time-reversed-pairs}

Following the CZKM protocol~\cite{Cirac1997}, we simplify source design by prescribing only the effective emission source $s_A(t)$ (confined to $[0,\tau]$) and defining the effective absorption source via time reversal,
\begin{equation}
 s_B(t)=s_A(T-t),
 \label{eq:core-source-time-reversal}
\end{equation}
which is confined to $[t_d,T]$ with onset delay $t_d=T-\tau$. Once mode closure~(i) is imposed, time reversal makes the receiver response, population, and coupling the reflected counterparts of those at the emitter: $\mathcal E_B(t)=\mathcal E_A(T-t)$, $\mathcal P_B(t)=\mathcal P_A(T-t)$, $b(t)=-a(T-t)$, and $g_B(t)=g_A(T-t)$ (Appendix~\ref{app:real-amplitudes}), with $a(\tau)=a(T)=0$ and $b(T)=-1$. It therefore suffices to verify population positivity $\mathcal P_A(t)\ge0$ [with $\mathcal P_A(0)>0$] and bounded coupling $|s_A(t)|\le g_*\sqrt{\mathcal P_A(t)}$ at the emitter alone.

The complete-emission condition can also be relaxed to leave a prescribed residual population at the emitter,
extending the construction to exact fractional transfer (e.g., for deterministic remote entanglement generation) with zero final channel occupation (Appendix~\ref{app:fractional-transfer}).
In what follows, we focus on complete transfer and first examine the single-mode and infinite-mode limits to guide the effective-source constructions in Sec.~\ref{sec:perfect-conditions}.

\subsection{Dressed-state shortcuts in the single-mode limit}
\label{sec:single-mode-shortcuts}

Before filling the non-Markovian interior of Fig.~\ref{fig:unified-regime-map}, we first identify its two opposite boundary limits,
the single-mode slice and the echo-free delay-line edge, directly in source space.
The single-mode limit connects ESI to the dressed-state formulation of SATD, which reduces to STIRAP in the adiabatic limit.
Here we establish this correspondence by reconstructing an exact trajectory and its controls from the effective sources and expressing the result in terms of dressed-state angles.

When the controls remain weak and slowly varying compared with the mode spacing ($\sqrt{g_A^2+g_B^2}\ll\Delta$ on timescales much longer than $1/\Delta$), off-resonant modes remain negligibly excited, and the dynamics reduce to the effective single-mode Hamiltonian $H_0(t)=[g_{B,0}(t)\ket B+g_{A,0}(t)\ket A]\bra{C_0}+\mathrm{h.c.}$ In this single-mode limit, propagation delay is negligible ($t_0\to0$), allowing the two independent real effective sources $s_{A,0}$ and $s_{B,0}$ to act simultaneously on the same interval $[0,T]$.

Restricting Eqs.~\eqref{eq:core-response}--\eqref{eq:core-tail} to $m=0$ yields the single-mode response $\mathcal E_0(t)=\int_0^t[s_{A,0}(t')-s_{B,0}(t')]\dd t'$ (with $\bar c_0=-\ii\mathcal E_0$) and population integrals obeying $\mathcal P_{A,0}+\mathcal P_{B,0}+\mathcal E_0^2=\mathcal P_{A,0}(0)$. The central mode therefore ends empty [$\mathcal E_0(T)=0$] precisely when the two sources have equal areas, while Eq.~\eqref{eq:core-general-controls-state} directly supplies the candidate controls and state subject to the positivity and boundedness tests of Theorem~\ref{thm:completeness}.

To express this trajectory in dressed-state form, assume $\mathcal P_{A,0}+\mathcal P_{B,0}>0$ and introduce $\sin\chi=\mathcal E_0/\sqrt{\mathcal P_{A,0}(0)}$ ($|\chi|<\pi/2$) and $\theta\in[0,\pi/2]$ via $\tan\theta=\sqrt{\mathcal P_{B,0}/\mathcal P_{A,0}}$ (with $\theta=\pi/2$ where $\mathcal P_{A,0}=0$). The single-mode state $\ket{\psi_0(t)}$ then takes the form
\begin{equation}
 \begin{aligned}
 \ket{D_\theta}&=\cos\theta\ket{A}-\sin\theta\ket{B},\\
 \ket{\psi_0}&=\cos\chi\ket{D_\theta}
  -\ii\sin\chi\ket{C_0}.
 \end{aligned}
 \label{eq:single-mode-dressed-state}
\end{equation}
Here $\theta$ specifies the node superposition, while $\sin^2\chi$ gives the transient channel population. Substituting Eq.~\eqref{eq:single-mode-dressed-state} into the single-mode Schr\"odinger equation establishes the dynamical correspondence: for $0<|\chi|<\pi/2$, the reconstructed controls satisfy
\begin{equation}
 \begin{aligned}
 g_{A,0}&=\dot\theta\cot\chi\sin\theta
  +\dot\chi\cos\theta,\\
 g_{B,0}&=\dot\theta\cot\chi\cos\theta
  -\dot\chi\sin\theta.
 \end{aligned}
 \label{eq:single-mode-angle-controls}
\end{equation}
Equation~\eqref{eq:single-mode-angle-controls} reproduces the dressed-state control relations of single-mode SATD~\cite{Baksic2016}, with $\dot\theta\cot\chi$ playing the role of the adiabatic reference drive strength. Whereas conventional SATD prescribes $\theta$ and this reference drive strength and then determines $\chi$ from their ratio, ESI starts from prescribed effective sources that directly yield the exact state and physical controls via Eq.~\eqref{eq:core-general-controls-state} (restricted to $m=0$), with the dressed-state angles following from the resulting trajectory.

Although finite limits of $g_{A,0}=s_{A,0}/\sqrt{\mathcal P_{A,0}}$ and $g_{B,0}=s_{B,0}/\sqrt{\mathcal P_{B,0}}$ still define the physical controls at $\chi=0$, the angular representation becomes singular when $\mathcal P_{A,0}+\mathcal P_{B,0}=0$: the excitation then resides entirely in the central mode ($|\chi|=\pi/2$), leaving $\theta$ undefined. This condition can persist throughout an intermediate waiting stage between nonoverlapping emission and absorption pulses, implementing sequential SWAP operations through the central mode rather than SATD.

By contrast, in a multimode channel, ESI incorporates the full multimode response and requires every retained mode to be unpopulated at $T$. Single-mode SATD pulses applied directly to a multimode interconnect generally induce leakage into adjacent modes~\cite{Malekakhlagh2024}. From the perspective of shortcuts to adiabaticity, Eq.~\eqref{eq:core-general-controls-state} therefore generalizes dressed-state shortcuts to exact multimode state transfer.

\begin{table*}[t]
 \caption{Transfer protocols in the source representation, their corresponding regions in the unified protocol map (Fig.~\ref{fig:unified-regime-map}), and their realizability status under Theorem~\ref{thm:completeness}.
 The mode cutoff $K$ retains $2K+1$ channel modes, $s_A$ and $s_B$ are the effective emission and absorption sources separated by onset delay $t_d$, and $\ell$ is a nonnegative integer.
 Explicit sufficient envelope and delay conditions for the constructions in the last two rows are developed in Sec.~\ref{sec:perfect-conditions}.}
 \label{tab:source-space-map}
 \begingroup
 \footnotesize
 \setlength{\tabcolsep}{3pt}
 \begin{ruledtabular}
 \begin{tabular}{p{0.135\textwidth}p{0.07\textwidth}p{0.20\textwidth}p{0.18\textwidth}p{0.125\textwidth}p{0.22\textwidth}}
 \raggedright Protocol & \raggedright Modes & \raggedright Role in Fig.~\ref{fig:unified-regime-map} & \raggedright Source pair and delay & \raggedright Closure mechanism~(i) & \raggedright Positivity~(ii) and boundedness~(iii)\tabularnewline
 \hline
 \raggedright Sequential SWAP~\cite{Sillanpaa2007,Niu2023} & \raggedright $K=0$ & \raggedright Left band ($K=0$); multimode waiting sector below diagonal ($t_d>\tau$) & \raggedright $s_{A,0},s_{B,0}$ nonoverlapping & \raggedright Equal source areas & \raggedright Hold; excitation sits in $\ket{C_0}$ between pulses\tabularnewline
 \raggedright SATD~\cite{Baksic2016} & \raggedright $K=0$ & \raggedright Left band ($K=0$); approached at large $\tau/t_0$ & \raggedright $s_{A,0},s_{B,0}$ independent, overlapping & \raggedright Equal source areas & \raggedright Hold for all exact bounded SATD pulses\tabularnewline
 \raggedright STIRAP~\cite{Gaubatz1990,Pellizzari1997} & \raggedright $K=0$ & \raggedright Left band ($K=0$); dark-state limit & \raggedright Adiabatic limit of SATD & \raggedright Equal source areas & \raggedright Asymptotic dark-state limit ($\sin^2\chi\to0$)\tabularnewline
 \raggedright CZKM~\cite{Cirac1997} & \raggedright $K\to\infty$ & \raggedright Left band ($t_d=t_0$, $K\to\infty$, zero-echo limit) & \raggedright $s_B(t)=s_A(t-t_0)$, $t_d=t_0$ & \raggedright Echo cancellation & \raggedright Positivity holds; boundedness fails as $t\to \tau^-$\tabularnewline
 \raggedright ADSC~\cite{HeZhang2025} & \raggedright finite $K$ & \raggedright Left band ($t_d=t_0$, finite $K$, $\ell=0$) & \raggedright $s_B(t)=s_A(t-t_0)$, $t_d=t_0$ & \raggedright Phase matching, $\ell=0$ & \raggedright Closure only; (ii)--(iii) not guaranteed\tabularnewline
 \raggedright Integer delay \mbox{(this work)} & \raggedright finite $K$, $K\to\infty$ & \raggedright Green vertical lines (odd $t_d/t_0\ge 3$) & \raggedright Symmetric $s_B(t)=s_A(t-t_d)$, $t_d=(2\ell+1)t_0$ ($\ell\ge 1$) & \raggedright Phase matching, $\ell\ge 1$ & \raggedright Uniformly bounded for all $K$ and $K\to\infty$ via returning echoes\tabularnewline
 \raggedright Spectral zeros (this work) & \raggedright finite $K$, $K\to\infty$ & \raggedright Pink regions ($t_d>t_0,\,\tau>2t_0$); waiting stage below diagonal & \raggedright Time-reversed $s_B(t)=s_A(T-t)$, arbitrary $t_d>t_0$ & \raggedright Spectral zeros at $m\Delta\ne 0$ & \raggedright Uniformly bounded for all $K$ and $K\to\infty$ in darker pink; full pink region for $K\to\infty$\tabularnewline
 \end{tabular}
 \end{ruledtabular}
 \endgroup
\end{table*}

\subsection{Traveling-wave CZKM limit}
\label{sec:continuous-transfer}

The infinite-mode limit connects ESI to the CZKM protocol through the traveling-wave picture. We derive the channel response at fixed mode spacing and identify the effective-source matching that cancels returning echoes and yields time-reversed emission and absorption controls.

For independent effective sources $s_A$ and $s_B$, we take the symmetric limit $K\to\infty$ at fixed $\Delta$ in Eq.~\eqref{eq:core-response} and the local-field sums $\mathcal E_A,\mathcal E_B$, which defines the causal pure-delay-line response model analyzed below and in Appendix~\ref{app:input-output}. Poisson summation of the causal response integrals (with $s_A$ and $s_B$ extended by zero outside their active intervals) yields
\begin{equation}
\begin{aligned}
 &\mathcal E_{A,\infty}(t)=t_0s_A(t)+2t_0\sum_{n\ge1}s_A(t-2nt_0)\\
 &\qquad-2t_0\sum_{n\ge0}s_B(t-(2n+1)t_0),\\
 &\mathcal E_{B,\infty}(t)=2t_0\sum_{n\ge0}s_A(t-(2n+1)t_0)-t_0s_B(t)\\
 &\qquad-2t_0\sum_{n\ge1}s_B(t-2nt_0).
\end{aligned}
\label{eq:infinite-independent-source-responses}
\end{equation}
Equation~\eqref{eq:infinite-independent-source-responses} separates the field acting on each node into a local response and delayed radiation: at $A$, $t_0s_A(t)$ is the instantaneous self-response, the terms $s_A(t-2nt_0)$ represent echoes returning after $n$ round trips, and the terms $s_B(t-(2n+1)t_0)$ represent radiation from $B$ arriving after odd multiples of the one-way propagation time. The response at $B$ has the same structure with the two nodes interchanged.
For nonnegative real controls, we define the node decay rates $\kappa_A(t)=2t_0 g_A(t)^2$ and $\kappa_B(t)=2t_0 g_B(t)^2$.
To recover the CZKM protocol, we impose absorption matching at delay $t_d=t_0$~\cite{Cirac1997}. Setting $s_B(t)=s_A(t-t_0)$ with $T=\tau+t_0$ cancels every delayed echo term in Eq.~\eqref{eq:infinite-independent-source-responses} identically for \emph{any} emission profile $s_A$, leaving $\mathcal E_{A,\infty}(t)=t_0 s_A(t)$ and $\mathcal E_{B,\infty}(t)=t_0 s_A(t-t_0)$.
Whereas multiple reflections render the dynamics genuinely non-Markovian for $t_d>t_0$~\cite{Jiang2026,BarahonaPascual2025}, source matching at $t_d=t_0$ eliminates the returning field, leaving the memoryless emitter equation $\dot a=-\kappa_A a/2$ with the emitted wave packet reaching the absorber after a one-way delay $t_0$.
Imposing midpoint symmetry $s_A(\tau-t)=s_A(t)$ additionally makes the source pair satisfy Eq.~\eqref{eq:core-source-time-reversal}, enforcing time-reversed controls $\kappa_B(t)=\kappa_A(T-t)$.

With no incoming field at $A$, Eq.~\eqref{eq:core-tail} gives $\mathcal P_{A,\infty}(t)=2t_0\int_t^{\tau} s_A(t')^2\dd t'$. Introducing the normalized outgoing wave-packet amplitude $\xi(t)=\sqrt{2t_0/\mathcal P_{A,\infty}(0)}\,s_A(t)=\sqrt{\kappa_A(t)}\,a(t)$, which satisfies $\int_0^\tau \xi(t')^2\dd t'=1$ and inherits the symmetry $\xi(\tau-t)=\xi(t)$, Eqs.~\eqref{eq:core-general-controls-state} and \eqref{eq:core-source-time-reversal} give the node populations $a(t)^2=\int_t^\tau\xi(t')^2\dd t'$ and $b(t)^2=\int_0^{t-t_0}\xi(t')^2\dd t'$ (on the canonical branch $a\ge 0$, $b\le 0$) together with the time-reversed decay rates
\begin{equation}
 \begin{aligned}
 \kappa_A(t)&=\frac{\xi(t)^2}{\int_t^{\tau}\xi(t')^2\dd t'},\\
 \kappa_B(t)&=\frac{\xi(t-t_0)^2}{\int_0^{t-t_0}\xi(t')^2\dd t'}
  =\kappa_A(T-t).
 \end{aligned}
 \label{eq:continuous-time-reversed-solution}
\end{equation}
ESI thus recovers the CZKM solution~\cite{Cirac1997}; Appendix~\ref{app:input-output} derives the corresponding delayed input-output equations and confirms the cancellation of the returning field.
For any finite-duration envelope behaving as $\xi(t)\propto(\tau-t)^{\nu}$ ($\nu\ge 0$) at the end of emission, $\kappa_A(t)\simeq(2\nu+1)/(\tau-t)$ diverges as $t\to \tau^-$. In the language of Theorem~\ref{thm:completeness}, the finite-duration CZKM protocol satisfies closure~(i) and positivity~(ii) in the infinite-mode limit but violates boundedness~(iii), manifesting the coupling divergence at switch-off in finite-time wave-packet matching~\cite{Nurdin2016}. By contrast, the protocols constructed in Sec.~\ref{sec:perfect-conditions} maintain bounded controls at every finite cutoff $K$ as well as in the limit $K\to\infty$.

\subsection{Transfer protocols in the source representation}
\label{sec:source-space-map}

Figure~\ref{fig:unified-regime-map} and Table~\ref{tab:source-space-map} synthesize the limits analyzed above together with the non-Markovian protocols constructed in Sec.~\ref{sec:perfect-conditions}. In physical coupling space $(g_A,g_B)$, single-mode dressed-state shortcuts [Eq.~\eqref{eq:single-mode-angle-controls}] and traveling-wave photon matching [Eq.~\eqref{eq:continuous-time-reversed-solution}] appear governed by disparate physics; in source space $(s_A,s_B)$, both obey the same realizability criterion (Theorem~\ref{thm:completeness}), differing only through the channel response $\mathcal E_{A,K}$. Three structural features stand out. First, the single-mode protocols occupy the slice $K=0$, where closure reduces to equal source areas ($\int s_{A,0}\,\dd t=\int s_{B,0}\,\dd t$) and temporal overlap separates sequential SWAP, SATD, and STIRAP; as shown in Secs.~\ref{sec:representative-transfer-dynamics} and~\ref{sec:waiting-stage}, broadening asymmetric spectral-zero pulses continuously recovers the SATD--STIRAP limit uniformly in $K$, while nonoverlapping pulses generalize sequential SWAP through $\ket{C_0}$ to multimode channels across the waiting-stage region ($t_d>\tau$). Second, CZKM and the ADSC impose one-transit delayed matching $s_B(t)=s_A(t-t_0)$ along $t_d=t_0$: in the delay-line limit this cancels every returning echo [Eq.~\eqref{eq:infinite-independent-source-responses}] and exposes the CZKM switch-off divergence as the singular $t_d\to t_0^+$ limit of regular echo-assisted protocols (Sec.~\ref{sec:echo-regularization}), whereas at finite $K$ it enforces $\ell=0$ phase matching while leaving uniform boundedness unguaranteed (Sec.~\ref{sec:cutoff-boundedness}). Third, nothing in Theorem~\ref{thm:completeness} restricts exact transfer to $t_d=t_0$: stepping into the non-Markovian regime ($t_d>t_0$) admits both higher-order phase matching at odd-multiple delays ($\ell\ge 1$, green lines in Fig.~\ref{fig:unified-regime-map}) and continuous-delay spectral-zero protocols filling the causally allowed quadrant above $\tau\le 2t_0$ (pink regions), which Sec.~\ref{sec:perfect-conditions} constructs explicitly with proven positivity and uniform boundedness.

\begin{figure*}[!t]
 \centering
 \includegraphics[width=\textwidth]{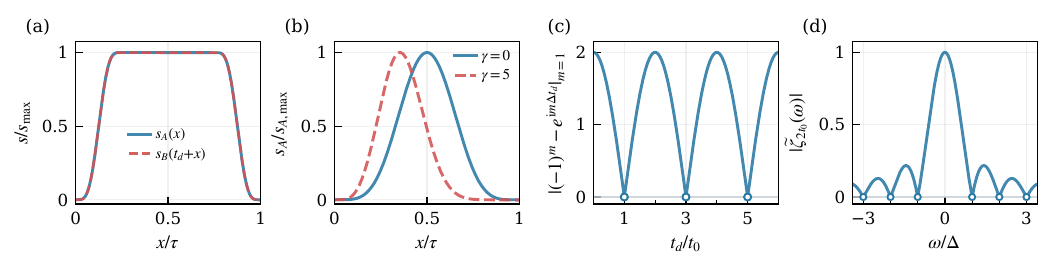}
 \caption{Effective-source constructions achieving zero final channel occupation.
 (a) Normalized source profiles $s/s_{\max}$ versus local time $x/\tau$ for the integer-delay construction: the shifted absorption source $s_B(t_d+x)$ (red dashed) coincides with the symmetric emission source $s_A(x)$ (blue solid).
 (b) Normalized emission profiles $s_A/s_{A,\max}$ for the spectral-zero construction using $\rho=4$ and $w=8t_0$ in the polynomial limit $\beta\to\infty$ of Eq.~\eqref{eq:illustrated-tilt-family}, yielding symmetric ($\gamma=0$, blue solid) and asymmetric ($\gamma=5$, red dashed) shapes.
 (c) Phase-mismatch magnitude $|(-1)^m-e^{\ii m\Delta t_d}|_{m=1}$, whose zeros at $t_d=(2\ell+1)t_0$ (open circles) select the integer-delay branches.
 (d) Spectrum $|\widetilde{\zeta}_{2t_0}(\omega)|$ of the one-round-trip rectangular filter, vanishing at every nonzero modal frequency $\omega=m\Delta$ (open circles) and imparting spectral zeros to both effective sources.}
 \label{fig:mode-closure-routes}
\end{figure*}

\section{Exact protocols in the non-Markovian regime}
\label{sec:perfect-conditions}

This section uses Theorem~\ref{thm:completeness} constructively. We identify two ways to satisfy mode closure~(i) away from $t_d=t_0$: phase matching at odd multiples of the propagation time, and spectral zeros at the nonzero modal frequencies. From a common convolution form for the effective-source pairs, we derive sufficient conditions on the envelope and delay that guarantee population positivity~(ii) and bounded controls~(iii) at every finite cutoff $K$, and specify the endpoint conditions for smooth switching. The resulting protocols are exact for $t_d>t_0$, where the channel echoes are not canceled and the node dynamics are genuinely non-Markovian.

\subsection{Two routes to channel closure}
\label{sec:source-realizability}

To derive the condition for zero final channel occupation, we first take the effective absorption source to be a delayed copy of the emission source, $s_B(t)=s_A(t-t_d)$ with $T=\tau+t_d$ and $t_d>0$.

For this delayed pair, the time-reversal relation in Eq.~\eqref{eq:core-source-time-reversal} requires the emission source to be symmetric about its midpoint, $s_A(x)=s_A(\tau-x)$ for $0\le x\le \tau$. As shown in Fig.~\ref{fig:mode-closure-routes}(a), the two symmetric sources coincide in local time, $s_B(t_d+x)=s_A(x)$. Defining $\widetilde s_A(\omega)=\int e^{\ii\omega t}s_A(t)\dd t$ and substituting the delayed pair into Eq.~\eqref{eq:core-response}, we find that the final channel occupation vanishes if and only if
\begin{equation}
 \bigl[(-1)^m-e^{\ii m\Delta t_d}\bigr]\widetilde s_A(m\Delta)=0
 \label{eq:main-closure}
\end{equation}
for every retained mode. This factorization yields two routes to channel closure. In the integer-delay construction, choosing $t_d=(2\ell+1)t_0$, $\ell=0,1,\ldots$, makes the phase factor vanish for every mode $m$. The zeros of the $m=1$ phase mismatch in Fig.~\ref{fig:mode-closure-routes}(c) mark these delay branches. The ADSC choice $t_d=t_0$ corresponds to the shortest phase-matched branch ($\ell=0$)~\cite{HeZhang2025}.

Alternatively, a midpoint-symmetric effective source with spectral zeros at every nonzero modal frequency, $\widetilde s_A(m\Delta)=0$ for $m\ne0$, ensures channel closure without restricting $t_d$ to discrete values. This defines the spectral-zero construction for symmetric effective sources.

However, for a fixed midpoint-symmetric effective-source shape, this symmetric delayed-copy construction becomes singular in the single-mode limit as $t_d\to0$. In this limit, $s_{B,0}(t)=s_{A,0}(T-t)=s_{A,0}(t)$, so Eqs.~\eqref{eq:core-response} and \eqref{eq:core-tail}, restricted to the central mode, give $\mathcal E_0=\mathcal P_{A,0}=0$. Thus, this symmetric delayed-copy construction does not directly yield a regular, nontrivial SATD trajectory. To capture such trajectories, we relax midpoint symmetry and retain the general time-reversed pair $s_B(t)=s_A(T-t)$ [Eq.~\eqref{eq:core-source-time-reversal}], or in local time $s_B(t_d+x)=s_A(\tau-x)$ for $0\le x\le\tau$.
For the emission profiles shown in Fig.~\ref{fig:mode-closure-routes}(b), the corresponding shifted absorption profile $s_B(t_d+x)$ coincides with $s_A(x)$ for the symmetric pair and is its reflection about $x=\tau/2$ for the asymmetric pair. For the time-reversed effective-source pair, the channel occupation vanishes at $T$ if and only if
\begin{equation}
 \widetilde s_A(m\Delta)-(-1)^m\widetilde s_B(m\Delta)=0
 \label{eq:general-reflected-source-closure}
\end{equation}
for every retained mode. With $\widetilde s_B(\omega)=\int e^{\ii\omega t}s_B(t)\dd t$, time reversal and the reality of $s_A$ give $\widetilde s_B(\omega)=e^{\ii\omega T}\widetilde s_A(-\omega)=e^{\ii\omega T}\widetilde s_A(\omega)^*$. Thus $s_A$ and $s_B$ share the same spectral zeros at nonzero modal frequencies. Time reversal also preserves the effective-source area, $\widetilde s_B(0)=\widetilde s_A(0)$, so the central mode $m=0$ also closes. The spectral-zero construction therefore applies to both symmetric and asymmetric effective sources, as summarized in Table~\ref{tab:mode-closure-conditions} (Appendix~\ref{app:unified-response-positivity}). Once channel closure is enforced, Sec.~\ref{sec:time-reversed-pairs} reduces realizability to emitter positivity ($\mathcal P_A(t)>0$ on $[0,\tau)$ suffices) and bounded coupling, $|s_A(t)|\le g_*\sqrt{\mathcal P_A(t)}$ for some finite coupling bound $g_*>0$.

We use the convolution form
\begin{equation}
 s_A(t)=(\zeta_\mu*\varphi_w)(t),\qquad
 s_B(t)=s_A(T-t).
 \label{eq:unified-filtered-source-pair}
\end{equation}
Here $\zeta_\mu$ controls the spectral zeros, while $\varphi_w$ sets the symmetry and smoothness of the effective sources.
We take the envelope $\varphi_w$ to be nonnegative on $[0,w]$ (vanishing outside) and positive on $(0,w)$,
and choose the simplest filter $\zeta_\mu$ to be the unit-area rectangular window on $[0,\mu]$.
The resulting emission source has duration $\tau=\mu+w$,
and placing the time-reversed absorption source at onset delay $t_d>0$ gives total protocol duration $T=\tau+t_d$.
For the spectral-zero construction, we set the filter width to one round-trip time, $\mu=2t_0$.
As shown in Fig.~\ref{fig:mode-closure-routes}(d), the spectrum of this filter vanishes at $\omega=m\Delta$ for $m\ne0$; $s_A$ inherits those zeros through Eq.~\eqref{eq:unified-filtered-source-pair}, and time reversal transmits them directly to $s_B$.

To establish positivity of the finite-cutoff population integral $\mathcal P_{A,K}$ in Eq.~\eqref{eq:core-tail}, substituting Eq.~\eqref{eq:unified-filtered-source-pair} into the emitter field $\mathcal E_{A,K}(t)=\ii\sum_{m=-K}^K\bar c_m(t)$ decomposes it into a positive self-response from emission (including returning echoes) minus a delayed response from absorption. As shown in Appendix~\ref{app:rectangular-response-bounds}, the competition between these two rectangularly filtered responses governs when $\mathcal E_{A,K}(t)>0$, and hence $\mathcal P_{A,K}(t)>0$, holds across all finite cutoffs $K$.

\begin{figure}[tbp]
 \centering
 \includegraphics[width=\columnwidth]{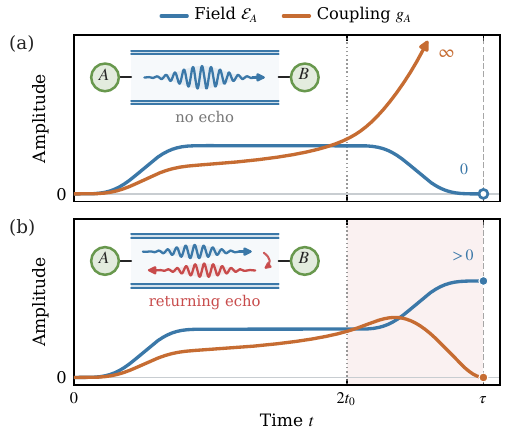}
 \caption{Echo regularization of finite-time emitter switch-off.
 Both panels compare the local emitter field $\mathcal E_A(t)$ (blue) and reconstructed coupling $g_A(t)$ (orange)
 for the same smooth emission source $s_A(t)$ ($\mu=2t_0$, $w=t_0$, $\tau=3t_0$, $\rho=4$ in the delay-line limit).
 (a) In unidirectional CZKM transfer (no returning echo, inset), $\mathcal E_A(t)$ vanishes alongside $s_A(t)$ at $t=\tau$ (open blue circle), forcing $g_A(t)$ to diverge (arrow).
 (b) In the echo-assisted protocol ($t_d=2t_0$), radiation returning after one round trip ($t>2t_0$, shaded; inset) sustains a positive terminal field $\mathcal E_A(\tau)>0$ (filled blue circle), allowing $g_A(t)$ to switch off smoothly to zero (filled orange circle).}
 \label{fig:echo-regularization}
\end{figure}

\subsection{Sufficient conditions for exact transfer}
\label{sec:exact-source-conditions}

Appendix~\ref{app:unified-response-positivity} (summarized in Table~\ref{tab:mode-closure-conditions} therein) establishes sufficient effective-source conditions for zero final channel occupation, strict positivity $\mathcal E_{A,K}(t)>0$ on $(0,\tau]$ at every finite cutoff $K$, and $C^j$-smooth control switching. For the integer-delay construction, symmetric envelopes suffice whenever $\mu\ge2t_0$ and $t_d=(2\ell+1)t_0\ge w+t_0$ ($\ell\ge1$). For the spectral-zero construction ($\mu=2t_0$), any smooth nonnegative envelope suffices for nonoverlapping emission and absorption ($t_d\ge \tau$); for overlapping pulses, Appendix~\ref{app:unified-response-positivity} derives a shape-dependent delay threshold $t_d\ge2t_0+\sigma_\varphi$ (with $0\le\sigma_\varphi\le w$) that guarantees $\mathcal E_{A,K}(t)>0$ for every finite $K$. Since $s_A(t)>0$ for $0<t<\tau$, the tail integral in Eq.~\eqref{eq:core-tail} then yields $\mathcal P_{A,K}(t)>0$ for $0\le t<\tau$. For symmetric envelopes, Appendix~\ref{app:short-window-branch} further extends all-finite-$K$ positivity into the short-delay strip $t_0+w\le t_d\le 2t_0$ ($2t_0<\tau\le t_d+t_0$, darker-pink triangle in Fig.~\ref{fig:unified-regime-map}), while in the ideal delay-line limit ($K\to\infty$) exact bounded transfer spans the entire open quadrant $t_d>t_0,\,\tau>2t_0$ (pale and darker pink).

For explicit constructions, we multiply a symmetric polynomial bump $u^\rho(1-u)^\rho$ by a tunable rational tilt factor that increases the trailing-edge smoothness while allowing arbitrarily weak bulk asymmetry,
\begin{equation}
 \varphi_w(t)=\frac{u^\rho(1-u)^{\rho+\gamma}}{w(1-u+\beta)^\gamma},
 \label{eq:illustrated-tilt-family}
\end{equation}
with $u=t/w\in[0,1]$, where integer $\rho\ge2$ controls the endpoint smoothness and $(\gamma,\beta)$ tune the envelope asymmetry ($\gamma\ge0$, $\beta>0$, reducing to the symmetric polynomial at $\gamma=0$). Its sufficient offset $\sigma_\varphi$ increases monotonically with $\rho$ [Eq.~\eqref{eq:polynomial-offset-maximization}, Appendix~\ref{app:mother-envelope-offsets}], and vanishes at $\rho=2$, where the sufficient delay reduces to $t_d\ge2t_0$ for arbitrary envelope width $w$.

\subsection{Physical mechanism of echo-regularized transfer}
\label{sec:echo-regularization}

The two constructions realize closure through different physics. In the integer-delay route, every mode is populated during emission, and the absorption source, delayed by an odd number of one-way propagation times, matches the parity $(-1)^m$ of each mode at the two ports so that each modal amplitude is canceled at $T$. The cancellation is therefore an interference between emission and absorption and relies on the timing $t_d$. In the spectral-zero route, the one-round-trip rectangular window averages the emission over an integer number of periods of every off-resonant mode. Off-resonant modes are populated transiently during emission, but the net amplitude deposited in them by the emission source alone vanishes, and the same holds for the absorption source. Closure for the prescribed sources then holds independently of $t_d$, which explains both the exact waiting stage in which the excitation resides entirely in the resonant mode for nonoverlapping pulses (Sec.~\ref{sec:waiting-stage}) and the weak sensitivity of overlapping protocols to timing errors over the sampled range (Sec.~\ref{sec:source-robustness}).

In both routes, the positivity $\mathcal E_{A,K}(t)>0$ established in Appendix~\ref{app:unified-response-positivity} has a direct meaning: by Eq.~\eqref{eq:core-tail}, the emitter population decreases monotonically, so returning echoes modulate the rate at which the emitter loses its excitation without reversing the flow. (The conditions in Table~\ref{tab:mode-closure-conditions} of Appendix~\ref{app:unified-response-positivity} are sufficient; Theorem~\ref{thm:completeness} admits a larger set of exact protocols, including protocols with transient backflow, which can be explored numerically within the same source representation.)

Crucially, coherent propagation memory explains how both protocol families eliminate the switch-off coupling divergence of unidirectional traveling-wave matching~(Fig.~\ref{fig:echo-regularization}).
By Eq.~\eqref{eq:core-general-controls-state}, the emitter control $g_A=s_A/\sqrt{\mathcal P_A}$ is a ratio of two quantities that vanish at $t=\tau$.
For an algebraic source taper $s_A(\tau-\varepsilon)\propto\varepsilon^\nu$, the scaling of the remaining population $\mathcal P_A$ is governed by the local field $\mathcal E_A$ acting on the emitter at switch-off.
In the unidirectional CZKM limit, perfect matching cancels every incoming field, so the local field falls with the source ($\mathcal E_{A,\infty}=t_0s_A\to0$) and the self-radiation flux scales quadratically as $s_A^2$;
consequently $\mathcal P_{A,\infty}\propto\varepsilon^{2\nu+1}$ and $g_{A,\infty}\propto\varepsilon^{-1/2}$ diverges universally regardless of the taper smoothness~[Fig.~\ref{fig:echo-regularization}(a)].
In both non-Markovian protocol families, by contrast, returning radiation persists at switch-off ($\mathcal E_{A,\infty}(\tau)>0$), assisting depletion by interference so that the terminal flux scales linearly with $s_A$:
for integer delays the first surviving round-trip echo already supplies a positive terminal field, while for spectral zeros the terminal field is set by the accumulated envelope area (Appendix~\ref{app:cutoff-convergence}).
A positive terminal field changes the denominator scaling to $\mathcal P_A\propto\varepsilon^{\nu+1}$, yielding $g_A\propto\varepsilon^{(\nu-1)/2}$,
which stays finite at $\nu=1$ and switches off continuously to zero for $\nu>1$ (and $C^1$-smoothly for $\nu>3$)~[Fig.~\ref{fig:echo-regularization}(b)].
In fact, taking $t_d\to t_0^+$ at fixed $\tau>2t_0$ along any symmetric spectral-zero protocol smoothly shuts off the returning echo and drives $\mathcal E_{A,\infty}(\tau)\to0^+$,
recovering unidirectional CZKM matching, and its switch-off divergence, as the singular $t_d=t_0$ boundary in Fig.~\ref{fig:unified-regime-map} (Appendix~\ref{app:short-window-branch}).
Coherent propagation memory thus turns from a non-Markovian complication into a physical resource for bounded finite-time control.

\subsection{Causal speed limit from returning echoes}
\label{sec:two-routes-picture}

\begin{figure}[tbp]
 \centering
 \includegraphics[width=\columnwidth]{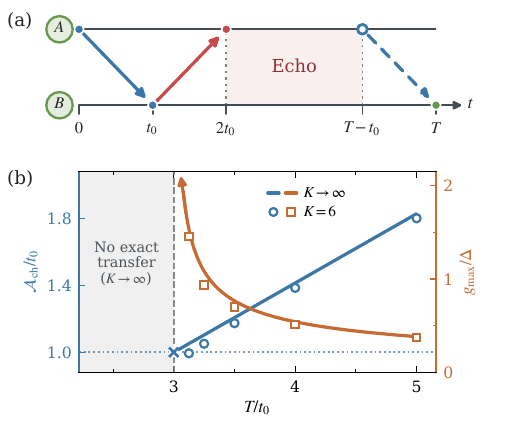}
 \caption{Causal speed limit and simultaneous approach to the delay-line bounds.
 (a) Spacetime diagram enforcing $T>3t_0$ in an ideal lossless delay line. Free decay leaves $|a(2t_0)|>0$ until the earliest round-trip echo (blue forward and red return arrows) arrives at emitter $A$ at $2t_0$ (red dot). Emptying the channel by $T$ forbids emission during the final transit $[T-t_0,T]$ (dashed blue arrow to receiver $B$, green dot), forcing $A$ to empty by $T-t_0$ (open circle) and leaving a positive echo window $(2t_0,T-t_0)$ of duration $\tau_{\mathrm{e}}=T-3t_0>0$ (shaded).
 (b) Approach to $T\to 3t_0^+$ (gray excluded region $T\le 3t_0$ for the ideal line) and $\mathcal A_{\mathrm{ch}}\to t_0^+$ (dotted line) along the short-window spectral-zero branch (Appendix~\ref{app:short-window-branch}, Table~\ref{tab:short-window-speed-limit}). Solid curves show the delay-line limit ($K\to\infty$) for $\mathcal A_{\mathrm{ch}}/t_0$ [blue, left axis; cross marks the unattainable limit $(T,\mathcal A_{\mathrm{ch}})=(3t_0,t_0)$] and peak coupling $g_{\max}/\Delta$ (orange, right axis); open markers show exact $K=6$ solutions, reaching $\mathcal A_{\mathrm{ch},6}/t_0=0.994<1$ at $T=3.125t_0$.}
 \label{fig:causal-spacetime-limit}
\end{figure}

\begin{figure*}[!t]
 \centering
 \includegraphics[width=\textwidth]{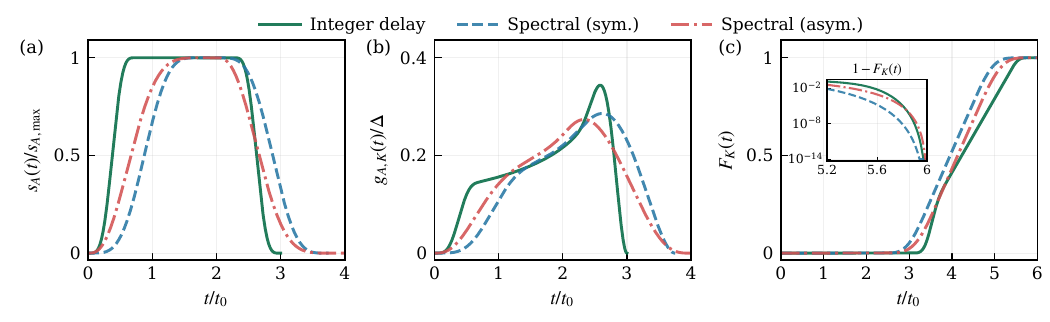}
 \caption{Effective emission sources, control waveforms, and transfer fidelity for the three protocols of Table~\ref{tab:chapter4-waveform-cases} ($K=6$, $T=6t_0$).
 Green solid, blue dashed, and red dash-dotted curves show the integer-delay, symmetric spectral-zero, and asymmetric spectral-zero protocols, respectively.
 (a) Normalized effective emission sources $s_A(t)/s_{A,\max}$.
 (b) Reconstructed emission controls $g_{A,K}(t)/\Delta$.
 (c) Transfer fidelity $F_K(t)=|b_K(t)|^2$; the inset shows the terminal infidelity $1-F_K(t)$ over $5.2\le t/t_0\le 6$ on a logarithmic scale, floored at $10^{-14}$.}
 \label{fig:chapter4-controls-and-dynamics}
\end{figure*}

Returning radiation is not merely sufficient to regularize emitter depletion; in an ideal lossless, initially empty delay line (Sec.~\ref{sec:continuous-transfer}),
it is necessary for exact finite-time transfer under arbitrary bounded complex local couplings and time-dependent real node detunings,
with no direct node-node link (Appendix~\ref{app:causal-speed-limit}).
The spacetime diagram of Fig.~\ref{fig:causal-spacetime-limit}(a) makes the resulting causal speed limit immediate. Before the earliest round-trip echo can return to $A$ at $t=2t_0$,
the emitter decays freely, so any bounded coupling leaves nonzero excitation $|a(2t_0)|>0$ (excluding any emission window $\tau\le 2t_0$,
i.e., the entire gray band in Fig.~\ref{fig:unified-regime-map}).
Conversely, leaving the channel empty at time $T$ demands that no radiation leave either node during the final one-way transit $[T-t_0,T]$;
by local excitation conservation, $|a|^2$ cannot decrease while no radiation leaves $A$ (Appendix~\ref{app:causal-speed-limit}), so $a(T)=0$ already forces $a(T-t_0)=0$. Separating these two events requires a positive echo window $\tau_{\mathrm{e}}=T-3t_0>0$, while integrating the instantaneous channel occupation $N_{\mathrm{ch}}(t)=1-|a(t)|^2-|b(t)|^2$ over $[0,T]$ fixes the total channel residence $\mathcal A_{\mathrm{ch}}=\int_0^T N_{\mathrm{ch}}(t)\dd t$:
\begin{equation}
 T>3t_0,\qquad
 \mathcal A_{\mathrm{ch}}=t_0+2t_0E_{\mathrm{return}}>t_0,
 \label{eq:delay-line-area-bound}
\end{equation}
where $E_{\mathrm{return}}=\int_0^T|\xi_{B,\mathrm{out}}(t)|^2\dd t>0$ is the energy carried by the outgoing field $\xi_{B,\mathrm{out}}$ reflected from $B$ (Appendix~\ref{app:input-output}).
The first term represents the minimal one-way transit occupation,
whereas the positive second term quantifies the round-trip echo overhead required to eliminate the switch-off coupling divergence.
Both delay-line bounds are simultaneously sharp and are approached arbitrarily closely by the short-window spectral-zero branch
$\tau/t_0=t_d/t_0+1$ on $t_0<t_d<2t_0$ ($3t_0<T<5t_0$) within the full delay-line quadrant $t_d>t_0,\,\tau>2t_0$ of Fig.~\ref{fig:unified-regime-map},
which remains exact at every finite mode cutoff $K$ [Fig.~\ref{fig:causal-spacetime-limit}(b)].
(Note that finite-$K$ truncations lack a strict light cone and therefore are not constrained by Eq.~\eqref{eq:delay-line-area-bound}, as highlighted by the $K=6$ markers in Fig.~\ref{fig:causal-spacetime-limit}(b) and Table~\ref{tab:short-window-speed-limit}.)

Moreover, under a peak port decay-rate bound $\kappa_A,\kappa_B\le\kappa_*$, any unidirectional link ($T>t_0$) or closed delay-line protocol with $t_0<T\le 3t_0$ faces a universal infidelity floor $1-P_B(T)\ge e^{-\kappa_*(T-t_0)/2}$, where $P_B(T)=|b(T)|^2$ (for $2t_0<T\le 3t_0$, an echo may reach the emitter but its effect cannot reach the receiver by $T$). For longer protocols ($T>3t_0$), returning radiation can remove the residual excitation, though at a fixed peak rate exact transfer still requires a positive time margin beyond three transits [Eq.~\eqref{eq:peak-constrained-speed-limit}]; full derivations, peak-constrained trade-offs, short-window scalings, and Table~\ref{tab:short-window-speed-limit} are given in Appendices~\ref{app:causal-speed-limit}--\ref{app:pre-echo-floor}.

\section{Performance of exact multimode protocols}
\label{sec:numerical-results}

We now benchmark the integer-delay and spectral-zero constructions of Sec.~\ref{sec:perfect-conditions}. Comparing three exact protocols at the same duration shows how their distinct closure mechanisms shape the transfer trajectory and transient channel occupation; we then evaluate equal-resource dissipative crossovers against unidirectional links, verify uniform boundedness in the infinite-mode limit, map calibration-error sensitivity, and demonstrate programmable storage and retrieval via a waiting stage.

\begin{table}[tbp]
 \caption{Timing and envelope parameters for the integer-delay and symmetric/asymmetric spectral-zero protocols [labeled Spectral~(sym.) and Spectral~(asym.) here and in Figs.~\ref{fig:chapter4-controls-and-dynamics}, \ref{fig:chapter4-duration-comparison}, \ref{fig:chapter4-waveform-convergence}, and~\ref{fig:chapter4-paired-robustness}] at $K=6$ and $T=6t_0$ using Eq.~\eqref{eq:illustrated-tilt-family}. Dashes indicate that $\beta$ drops out for $\gamma=0$; any overall envelope scale cancels in the reconstructed controls by Theorem~\ref{thm:completeness}.}
 \label{tab:chapter4-waveform-cases}
 \begingroup
 \small
 \setlength{\tabcolsep}{4.0pt}
 \begin{ruledtabular}
 \begin{tabular}{lrrrrrrr}
 Construction & $\mu/t_0$ & $w/t_0$ & $\tau/t_0$ & $t_d/t_0$ & $\rho$ & $\gamma$ & $\beta$\\
 \hline
 Integer delay & 2.25 & 0.75 & 3 & 3 & 4 & 0 & ---\\
 Spectral~(sym.) & 2 & 1.75 & 3.75 & 2.25 & 4 & 0 & ---\\
 Spectral~(asym.) & 2 & 2 & 4 & 2 & 2 & 6 & 0.5\\
 \end{tabular}
 \end{ruledtabular}
 \endgroup
\end{table}

\subsection{Transfer trajectories across protocol durations}
\label{sec:representative-transfer-dynamics}

All three protocols use the convolution~\eqref{eq:unified-filtered-source-pair} with the envelope~\eqref{eq:illustrated-tilt-family} (whose overall normalization drops out of Eq.~\eqref{eq:core-general-controls-state} by Theorem~\ref{thm:completeness}) and the parameters of Table~\ref{tab:chapter4-waveform-cases}.

Keeping the total transfer time fixed at $T=6t_0$ assigns each protocol a distinct emission duration $\tau=T-t_d$, with all three effective sources turning on and off with zero slope [Fig.~\ref{fig:chapter4-controls-and-dynamics}(a)].
Figure~\ref{fig:chapter4-controls-and-dynamics}(b) shows the corresponding emission controls reconstructed from Eq.~\eqref{eq:core-general-controls-state} (absorption follows by time reversal, $g_{B,K}(t)=g_{A,K}(T-t)$). Depletion of $\mathcal P_{A,K}(t)$ renders the physical control asymmetric even for a symmetric source. At $T=6t_0$, both spectral-zero controls switch off more gradually than the integer-delay pulse, with switch-on and switch-off vanishing orders $(5,2)$ for integer delay and symmetric spectral zeros and $(3,4)$ for asymmetric spectral zeros (Appendix~\ref{app:response-endpoints}).

Direct integration of Eq.~\eqref{eq:core-hamiltonian} confirms that all three protocols achieve $F_K(T)=|b_K(T)|^2=1$ to numerical precision at $T=6t_0$ [Fig.~\ref{fig:chapter4-controls-and-dynamics}(c)].
Absorption starts at $3t_0$ (just as emission ends) for integer delay and overlaps emission from $2.25t_0$ and $2t_0$ for symmetric and asymmetric spectral zeros
(whose smooth turn-on keeps $F_K(t)$ near zero until $t\approx 3t_0$),
crossing $F_K=0.9$ at $4.78t_0$ (symmetric spectral zeros), $4.98t_0$ (asymmetric spectral zeros), and $5.28t_0$ (integer delay).
For orientation, a coaxial link of length $\ell_{\mathrm{c}}$ with signal velocity $v\approx2\times10^8\,\mathrm{m/s}$ has $t_0=\ell_{\mathrm{c}}/v$, so $T=6t_0$ corresponds to about $30\,\mathrm{ns}$ for $\ell_{\mathrm{c}}=1\,\mathrm{m}$ ($\Delta/2\pi=100\,\mathrm{MHz}$) and $300\,\mathrm{ns}$ for $\ell_{\mathrm{c}}=10\,\mathrm{m}$ ($\Delta/2\pi=10\,\mathrm{MHz}$). All three examples operate at $t_d>t_0$ in the non-Markovian regime, retaining the full echo memory of Eq.~\eqref{eq:core-response}.

In practice, the intermediate channel often has an appreciable intrinsic decay rate $\kappa_{\mathrm{ch}}$. Whereas the nodes serve to store and process quantum information, the channel acts only as a transfer mediator, so keeping its transient population low mitigates excitation loss and preserves transfer fidelity. In the single-mode regime, STIRAP follows a dark state and suppresses population of the intermediate mode in the adiabatic limit. For a multimode channel, the ADSC extends the interference condition by shifting the absorption contribution by $t_0$~\cite{HeZhang2025}. Propagation delays the interference between fields at the nodes and the return of channel echoes, as discussed in Sec.~\ref{sec:continuous-transfer}. Even under the ADSC, radiation emitted within the preceding transit time contributes to the channel amplitudes until the receiver can absorb it. The channel thus inevitably acquires a transient population during transfer, even though it empties completely at the end of the protocol.

\begin{figure}[htbp]
 \centering
 \includegraphics[width=\columnwidth]{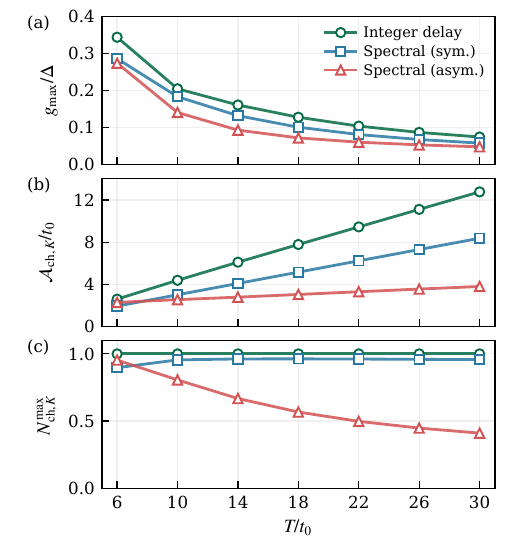}
 \caption{Scaling of control strength and channel occupation with total transfer duration $T$ at $K=6$ and fixed FSR, starting from the Table~\ref{tab:chapter4-waveform-cases} protocols.
 (a) Peak coupling $g_{\max}/\Delta$, identical for emission and absorption.
 (b) Normalized time-integrated channel occupation $\mathcal A_{\mathrm{ch},K}/t_0$.
 (c) Peak total channel population $N_{\mathrm{ch},K}^{\max}$.
 Green open circles, blue open squares, and red open triangles denote the integer-delay, symmetric spectral-zero, and asymmetric spectral-zero protocols, respectively; markers indicate sampled durations connected by straight guides.}
 \label{fig:chapter4-duration-comparison}
\end{figure}

Figure~\ref{fig:chapter4-duration-comparison} compares the control strength and transient channel occupation of the three protocols as functions of the total transfer time $T$. The peak control strength is $g_{\max}=\max_{0\le t\le T}|g_{A,K}(t)|$. We characterize the total channel population $N_{\mathrm{ch},K}(t)=\sum_{m=-K}^K|c_{m,K}(t)|^2$ by its time integral $\mathcal A_{\mathrm{ch},K}=\int_0^T N_{\mathrm{ch},K}(t)\dd t$ and its peak $N_{\mathrm{ch},K}^{\max}=\max_{0\le t\le T}N_{\mathrm{ch},K}(t)$. For uniform zero-temperature energy-decay rates $\gamma_{\mathrm{n}}$ on both nodes and $\kappa_{\mathrm{ch}}$ on all channel modes, weak-decay perturbation theory for an ideally exact protocol yields the leading-order transfer infidelity $1-P_B(T)\simeq\gamma_{\mathrm{n}} T+(\kappa_{\mathrm{ch}}-\gamma_{\mathrm{n}})\mathcal A_{\mathrm{ch},K}$~\cite{HeZhang2025} (obtained by separating the uniform decay $\gamma_{\mathrm{n}}$ from the excess channel loss $\kappa_{\mathrm{ch}}-\gamma_{\mathrm{n}}$ in the non-Hermitian effective Hamiltonian). Furthermore, with the time-reversed node amplitudes $b(t)=-a(T-t)$ from Sec.~\ref{sec:time-reversed-pairs}, excitation conservation gives
\begin{equation}
 \begin{aligned}
 N_{\mathrm{ch},K}(t)&=1-\frac{\mathcal P_{A,K}(t)+\mathcal P_{A,K}(T-t)}{\mathcal P_{A,K}(0)},\\
 \mathcal A_{\mathrm{ch},K}&=T-\frac{2}{\mathcal P_{A,K}(0)}\int_0^{\tau} \mathcal P_{A,K}(t)\dd t.
 \end{aligned}
 \label{eq:chapter4-occupation-area-identity}
\end{equation}

We adjust the envelope width $w$ as we vary the total transfer time $T$, subject to the sufficient conditions in Table~\ref{tab:mode-closure-conditions} (Appendix~\ref{app:unified-response-positivity}). The conditions constrain the delay differently for the two constructions, and the spectral-zero delay bound depends on the envelope shape. We start from the parameters in Table~\ref{tab:chapter4-waveform-cases} and keep the FSR, $K=6$, and each protocol's filter width $\mu$ fixed. 

For integer delay, we step through the allowed odd multiples of $t_0$ and choose $t_d=\tau$, so emission ends just as absorption begins: $\tau=t_d=(2\ell+1)t_0$, $w=\tau-\mu$, and $T=2(2\ell+1)t_0$ for $\ell=1,\ldots,7$.
Since $t_d=w+\mu$ and $\mu\ge2t_0$, these choices satisfy the bound $t_d\ge w+t_0$ in Table~\ref{tab:mode-closure-conditions}. For symmetric spectral zeros, the sufficient delay bound in Eq.~\eqref{eq:polynomial-offset-maximization} (Appendix~\ref{app:mother-envelope-offsets}) increases with $w$ at $\rho=4$. We increase the delay as $t_d=3T/8$ and broaden the envelope through $w=T-t_d-\mu$. These choices keep emission and absorption overlapped and satisfy the bound for $T\ge6t_0$. For asymmetric spectral zeros, the tilted envelope with $\rho=2$ allows $\sigma_\varphi=0$. We can therefore keep $t_d=2t_0$ at the sufficient bound as we broaden the envelope with $w=T-4t_0$.

To reach the STIRAP dark-state limit along the fixed-delay path, we use the sufficient joint scaling in Eq.~\eqref{eq:asymmetric-dark-limit-condition} (Appendix~\ref{app:asymmetric-dark-limit}), in which both $\beta$ and $(t_d+t_0)/(w\beta)$ tend to zero. Choosing $\beta(T)=\tfrac12\sqrt{2t_0/w}$ makes both quantities decrease as $w^{-1/2}$, with $(t_d+t_0)/[w\beta(T)]=3\sqrt{2t_0/w}$, which vanishes as $T\to\infty$.
Under this joint scaling, the peak and time-averaged channel populations vanish and the node populations converge to those of the STIRAP dark-state trajectory.

As $T$ increases, peak drives fall monotonically for all three families [Fig.~\ref{fig:chapter4-duration-comparison}(a)]. At $T=6t_0$, the normalized peaks are $g_{\max}/\Delta\simeq0.344$, $0.286$, and $0.274$ for integer delay, symmetric spectral zeros, and asymmetric spectral zeros, corresponding to $3.4$, $2.9$, and $2.7\,\mathrm{MHz}$ for a $10\,\mathrm{m}$ link ($\Delta/2\pi=10\,\mathrm{MHz}$) or $34$, $29$, and $27\,\mathrm{MHz}$ for a $1\,\mathrm{m}$ link ($\Delta/2\pi=100\,\mathrm{MHz}$). The asymmetric family achieves the lowest peak because its larger envelope width $w$ spreads the source over a longer interval at fixed $T$. Correspondingly, $\mathcal A_{\mathrm{ch},K}$ grows roughly linearly across the sampled range [Fig.~\ref{fig:chapter4-duration-comparison}(b)], reaching $12.8t_0$ (integer delay), $8.37t_0$ (symmetric spectral zeros), and $3.79t_0$ (asymmetric spectral zeros) at $T=30t_0$.

In Fig.~\ref{fig:chapter4-duration-comparison}(c), integer delay fully populates the channel at handoff at every duration and symmetric spectral zeros exceed $0.95$ from $T=10t_0$ onward, whereas asymmetric spectral zeros suppress the peak channel occupation steadily down to $0.411$. At fixed $t_d$ and $t_0$, broadening $w$ shrinks the dimensionless ratios $t_d/w$ and $t_0/w$: at fixed tilt $\beta>0$, the multimode trajectory converges uniformly in $K$ to an exact single-mode SATD protocol, whereas under the joint scaling $\beta(T)\propto w^{-1/2}\to0$ it continuously enters the STIRAP dark-state limit (Appendix~\ref{app:asymmetric-dark-limit}). Even along this dark-state path, however, the time-integrated channel occupation still grows asymptotically as $\mathcal A_{\mathrm{ch},K}\sim T\beta(T)\propto T^{1/2}$, underscoring that suppressing channel loss favors compact protocol durations rather than the adiabatic tail.

\begin{figure}[tbp]
 \centering
 \includegraphics[width=\columnwidth]{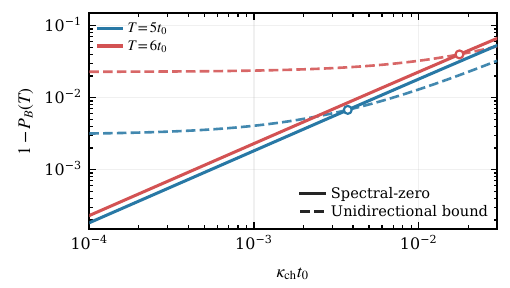}
 \caption{Equal-resource comparison under uniform channel decay $\kappa_{\mathrm{ch}}$ in the ideal delay line ($K\to\infty$, $\gamma_{\mathrm{n}}=0$). Solid curves show the transfer infidelity $1-P_B(T)$ from exact delayed input-output propagation for the $T=5t_0$ short-window spectral-zero protocol ($g_{\max}/\Delta\simeq0.383$, blue) and the $T=6t_0$ asymmetric spectral-zero protocol ($g_{\max}/\Delta\simeq0.277$, red). Dashed curves show the universal unidirectional lower bound $1-e^{-\kappa_{\mathrm{ch}}t_0}[1-e^{-\kappa_*(T-t_0)/2}]$ at the same $T$ and $g_{\max}$ ($\kappa_*=2t_0g_{\max}^2$). Open circles mark the crossovers at $\kappa_{\mathrm{ch}}t_0=3.7\times10^{-3}$ and $1.8\times10^{-2}$.}
 \label{fig:chapter4-loss-crossover}
\end{figure}

Because returning echoes enforce $\mathcal A_{\mathrm{ch}}>t_0$, a practical question is whether exact echo-regularized transfer still outperforms truncated unidirectional transfer in a lossy channel. Figure~\ref{fig:chapter4-loss-crossover} makes this comparison under identical hardware resources, namely the same total duration $T$ and peak coupling $g_{\max}$, in the ideal delay line ($K\to\infty$) with uniform zero-temperature channel decay $\kappa_{\mathrm{ch}}$ and negligible node loss ($\gamma_{\mathrm{n}}=0$). In a unidirectional link, every emitted photon spends exactly one transit time $t_0$ in flight, attenuating the lossless fidelity upper bound of Sec.~\ref{sec:two-routes-picture} by $e^{-\kappa_{\mathrm{ch}}t_0}$ and yielding the universal lower bound $1-P_B^{\mathrm{uni}}(T)\ge 1-e^{-\kappa_{\mathrm{ch}}t_0}\bigl[1-e^{-\kappa_*(T-t_0)/2}\bigr]$ with $\kappa_*=2t_0g_{\max}^2$ (Appendix~\ref{app:pre-echo-floor}). Whenever the exact dissipative infidelity of an echo-regularized protocol (solid curves, from delayed input-output propagation) lies below this dashed bound,
it outperforms every unidirectional waveform of the same $T$ and $g_{\max}$.

Notably, lower peak couplings widen the regime of echo advantage despite their larger channel residence, because the unidirectional truncation floor rises exponentially as $\kappa_*$ decreases.
For the $T=5t_0$ short-window protocol ($g_{\max}/\Delta\simeq0.383$, $\mathcal A_{\mathrm{ch}}\simeq1.83t_0$;
Table~\ref{tab:short-window-speed-limit}), echo transfer achieves lower infidelity below the crossover at $\kappa_{\mathrm{ch}}t_0\simeq3.7\times10^{-3}$,
corresponding to a channel quality factor $Q_{\mathrm{ch}}=\omega_0/\kappa_{\mathrm{ch}}\simeq4.2\times10^5$ on a $10\,\mathrm{m}$, $5\,\mathrm{GHz}$ cryogenic link ($t_0=50\,\mathrm{ns}$).
For the weaker-drive $T=6t_0$ asymmetric spectral-zero protocol ($g_{\max}/\Delta\simeq0.277$ as $K\to\infty$, $\mathcal A_{\mathrm{ch}}\simeq2.30t_0$; Table~\ref{tab:chapter4-waveform-cases}),
the crossover relaxes to $\kappa_{\mathrm{ch}}t_0\simeq1.8\times10^{-2}$ ($Q_{\mathrm{ch}}\simeq8.9\times10^4$), placing the entire $Q_{\mathrm{ch}}\sim10^5\text{--}10^6$ range of cryogenic waveguides and superconducting coaxial links on the echo-advantage side; at $Q_{\mathrm{ch}}=10^6$, total infidelity drops from at least $2.4\%$ for any equal-resource unidirectional pulse to $0.36\%$. At stronger coupling ($T=4t_0$, $g_{\max}/\Delta\simeq0.541$, $\mathcal A_{\mathrm{ch}}\simeq1.41t_0$), by contrast, the unidirectional truncation floor falls to $1.7\times10^{-4}$, shifting the crossover to $Q_{\mathrm{ch}}\simeq3.8\times10^6$ (all crossover $Q_{\mathrm{ch}}$ values scale down by a factor of $10$ for a $1\,\mathrm{m}$ link).

\subsection{Bounded control in the infinite-mode limit}
\label{sec:cutoff-boundedness}

An exact transfer protocol with bounded controls at every finite mode cutoff may nevertheless require arbitrarily large couplings as additional channel modes are retained. To illustrate this distinction at the same total duration $T=6t_0$, we compare the three echo-assisted protocols of Table~\ref{tab:chapter4-waveform-cases} with a sinusoidal emission source $s_A(t)\propto\sin[\pi t/(5t_0)]$ on $[0,5t_0]$ matched to its one-transit delayed copy $s_B(t)=s_A(t-t_0)$. This reference satisfies the asynchronous dark-state condition ($t_d=t_0$) and achieves exact transfer with bounded controls at every finite cutoff $K$ (Appendix~\ref{app:cutoff-convergence}).

\begin{figure}[htbp]
 \centering
 \includegraphics[width=\columnwidth]{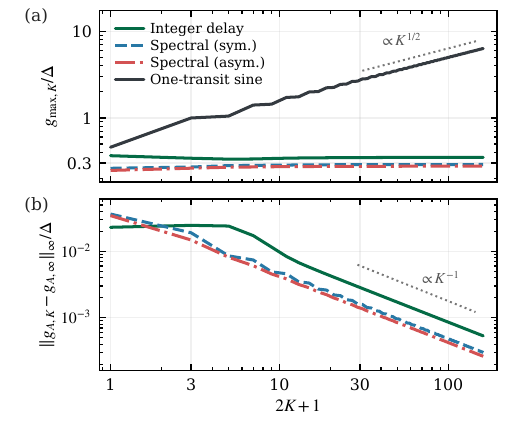}
 \caption{Bounded control in the infinite-mode limit at fixed transfer duration $T=6t_0$. (a) Peak emission coupling $g_{\max,K}/\Delta$ versus retained mode count $2K+1$ ($K=0,\ldots,80$) for the three echo-assisted protocols of Table~\ref{tab:chapter4-waveform-cases} (colored curves, styles as in Fig.~\ref{fig:chapter4-controls-and-dynamics}) and the exact one-transit sinusoidal ADSC reference (dark gray solid). While all four protocols are exact and bounded at every finite $K$, the one-transit reference diverges asymptotically as $\sqrt{K/2}$ (dotted $K^{1/2}$ guide), whereas the echo-assisted controls remain uniformly bounded. (b) Uniform waveform deviation $\|g_{A,K}-g_{A,\infty}\|_\infty/\Delta$ from the infinite-mode limits for the three echo-assisted protocols, confirming $O(K^{-1})$ convergence (dotted guide); by time reflection, $g_{B,K}$ shares the same peak and deviation.}
 \label{fig:chapter4-waveform-convergence}
\end{figure}

Figure~\ref{fig:chapter4-waveform-convergence}(a) compares the peak coupling $g_{\max,K}=\sup_{0\le t<\tau}|g_{A,K}(t)|$ across $2K+1$ retained modes ($K=0,\ldots,80$). Even though $T=6t_0$ is twice the causal limit $3t_0$, the one-transit sinusoidal reference requires a peak coupling that grows unboundedly as $g_{\max,K}/\Delta\sim\sqrt{K/2}$ (reaching $6.33\Delta$ at $K=80$), manifesting the switch-off coupling divergence of unidirectional matching as the mode cutoff is removed~\cite{Cirac1997,Nurdin2016}. (Note that Ref.~\cite{HeZhang2025} avoids exact complete depletion at finite $K$ by retaining an exponentially small residual emitter population, whereas any bounded unidirectional link incurs the coupling-limited infidelity floor of Sec.~\ref{sec:two-routes-picture}.) By contrast, all three echo-assisted protocols remain uniformly bounded throughout the scan ($g_{\max,K}/\Delta\in[0.247,0.365]$, roughly $18\text{--}23$ times smaller at $K=80$), and their complete waveforms converge uniformly to bounded infinite-mode limits at the $O(K^{-1})$ rate proven in Appendix~\ref{app:cutoff-convergence} [Fig.~\ref{fig:chapter4-waveform-convergence}(b)]. Applying those fixed infinite-mode waveforms directly to the $K=6$ resonator still achieves target populations of $99.97\%$ (integer delay), $99.98\%$ (symmetric spectral zeros), and $99.98\%$ (asymmetric spectral zeros), in agreement with the $O(K^{-1})$ population-error bound of Appendix~\ref{app:cutoff-convergence}. Together, Figs.~\ref{fig:chapter4-duration-comparison} and~\ref{fig:chapter4-waveform-convergence} probe complementary resource axes, transfer duration at fixed cutoff and mode cutoff at fixed duration, linking the echo regularization of Fig.~\ref{fig:echo-regularization} directly to uniform physical realizability in the continuum limit.

\subsection{Robustness against calibration errors}
\label{sec:source-robustness}

Calibration errors can disturb the matching between emission and absorption and reduce the transfer fidelity. We study three pairs of simultaneous errors using the nominal controls in Table~\ref{tab:chapter4-waveform-cases}. The common amplitude error $\epsilon_c$ is the mean fractional error of the two control amplitudes, and the differential amplitude error $\epsilon_d$ is half their fractional difference, scaling the controls as $g_A\mapsto(1+\epsilon_c-\epsilon_d)g_A$ and $g_B\mapsto(1+\epsilon_c+\epsilon_d)g_B$.
For frequency errors, we normalize the node frequency mismatch, the central-mode offset from the mean node frequency, and the channel FSR error to the nominal FSR $\Delta$ via the signed fractional parameters $\epsilon_{\mathrm{n}}$, $\epsilon_{\mathrm{ch}}$, and $\epsilon_{\mathrm{FSR}}$, respectively. In the frame of the mean node frequency, nodes $A$ and $B$ have detunings $\pm\epsilon_{\mathrm{n}}\Delta/2$, and channel mode $m$ has detuning $m(1+\epsilon_{\mathrm{FSR}})\Delta+\epsilon_{\mathrm{ch}}\Delta$.

\begin{figure}[!tbp]
 \centering
 \includegraphics[width=\columnwidth]{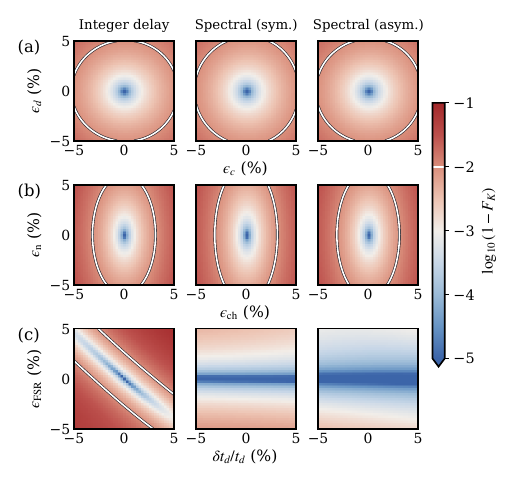}
 \caption{Transfer infidelity $1-F_K$ for the three protocols of Table~\ref{tab:chapter4-waveform-cases} under paired calibration errors at $K=6$.
 (a) Common and differential amplitude errors $\epsilon_c$ and $\epsilon_d$.
 (b) Channel frequency offset $\epsilon_{\mathrm{ch}}$ and node frequency mismatch $\epsilon_{\mathrm{n}}$.
 (c) Relative errors in absorption delay $\delta t_d/t_d$ and FSR $\epsilon_{\mathrm{FSR}}$.
 Data are obtained by direct time-domain integration of Eq.~\eqref{eq:core-hamiltonian} on a $41\times41$ error grid, propagated to $\max(\tau,T+\delta t_d)$ in (c) so that the shifted absorption pulse completes.
 White contours mark $99\%$ fidelity; in (c), both spectral-zero protocols exceed $99\%$ across the entire grid, leaving a contour only for the integer-delay protocol.
 The shared color bar shows $\log_{10}(1-F_K)$ from $-5$ to $-1$ (white tick at $-2$); values below $10^{-5}$ saturate at the lower color limit (downward triangle).}
 \label{fig:chapter4-paired-robustness}
\end{figure}

Conventional pitch-and-catch transfer requires precise timing of the absorption control relative to the arriving wave packet to suppress reflection~\cite{Cirac1997,Wenner2014}. We model an absorption timing error $\delta t_d/t_d$ by shifting the onset of the absorption control by $\delta t_d$ from its nominal delay $t_d$, replacing $g_B(t)$ with $g_B(t-\delta t_d)$ while keeping $g_A(t)$ unchanged.
Figure~\ref{fig:chapter4-paired-robustness} shows the final population-transfer infidelity when each pair of signed errors is varied from $-5\%$ to $5\%$. Panel (a) pairs the common and differential amplitude errors to probe the combined effects of overall amplitude scaling and imbalance between the emission and absorption controls. Panel (b) pairs the node frequency mismatch and the channel frequency offset to probe the combined effects of detuning the nodes from each other and the central channel mode from their mean frequency. An FSR calibration error also affects the inferred one-way propagation time $t_0=\pi/\Delta$. Since both the FSR and absorption-delay errors affect the ratio $t_d/t_0$, we scan them together in panel (c).

The amplitude-error maps in Fig.~\ref{fig:chapter4-paired-robustness}(a) are similar across the three protocols. All three retain more than $99\%$ fidelity when only one control has an amplitude error of magnitude $5\%$, corresponding to $|\epsilon_c|=|\epsilon_d|=2.5\%$. Both control amplitude errors and node frequency mismatch can distort the realized sources through the node dynamics, which may explain why the three protocols respond similarly to these errors.
The $99\%$ fidelity contours in Fig.~\ref{fig:chapter4-paired-robustness}(b)
span a narrower range of channel frequency offset than of node frequency mismatch.
A channel offset of magnitude $5\%$ on its own reduces the population-transfer fidelity to about $97.5\%$ for all three protocols.
At $1\%$ offset, the fidelity is about $99.9\%$. For example, with a nominal FSR of $\Delta/(2\pi)=10\,\mathrm{MHz}$,
a $1\%$ channel offset corresponds to $0.1\,\mathrm{MHz}$. Note that $F_K=|b_K(T)|^2$ measures population-transfer fidelity;
under amplitude, delay, and FSR errors [Figs.~\ref{fig:chapter4-paired-robustness}(a) and~(c)], spectral symmetry keeps the final receiver amplitude real and negative across these scans, giving zero phase error, whereas for arbitrary single-qubit superposition states, static detuning errors additionally induce a deterministic phase shift $\arg[-b_K(T)]$. For instance, at $+5\%$ channel offset in the asymmetric spectral-zero protocol ($F_K\simeq97.5\%$), the phase shift is $-0.358\,\mathrm{rad}$, giving an average single-qubit state fidelity of $97.1\%$ under fixed nominal phase compensation, or $99.2\%$ after static phase recalibration.

In the delay--FSR scans of Fig.~\ref{fig:chapter4-paired-robustness}(c), the minimum sampled fidelities are $91.6\%$ for integer delay, $99.2\%$ for symmetric spectral zeros, and $99.6\%$ for asymmetric spectral zeros. Both spectral-zero protocols thus maintain more than $99\%$ fidelity across the sampled grid. The maps in panel (c) show a stronger directional dependence than those in panels (a) and (b), reflecting the conditions for canceling the channel modes. For integer delay, the points of lowest infidelity at each sampled delay follow a descending band, with a slope of about $-0.84$ from a linear fit through the origin in the $(\delta t_d/t_d,\epsilon_{\mathrm{FSR}})$ plane. Delay and FSR errors of opposite sign partially compensate because the accumulated phase $m\Delta t_d$ in Eq.~\eqref{eq:main-closure} is unchanged to first order along $\epsilon_{\mathrm{FSR}}+\delta t_d/t_d=0$.

For both spectral-zero protocols, the lowest infidelity at each sampled delay occurs along the horizontal line $\epsilon_{\mathrm{FSR}}=0$. While shifting a prescribed absorption source $s_B$ preserves its spectral zeros identically, shifting the physical control $g_B(t-\delta t_d)$ during overlapping emission and absorption ($t_d<\tau$) perturbs the node trajectories and leaves a small nonzero error (of order $10^{-7}\text{--}10^{-6}$ at $|\delta t_d|/t_d=5\%$ for $\epsilon_{\mathrm{FSR}}=0$); exact timing invariance holds in the lossless model whenever the shifted pulses remain nonoverlapping ($t_d+\delta t_d\ge \tau$, Sec.~\ref{sec:waiting-stage}). By contrast, an FSR error moves the nonzero modal frequencies away from the spectral zeros.

\subsection{On-demand retrieval via a waiting stage}
\label{sec:waiting-stage}

\begin{figure}[!t]
 \centering
 \includegraphics[width=\columnwidth]{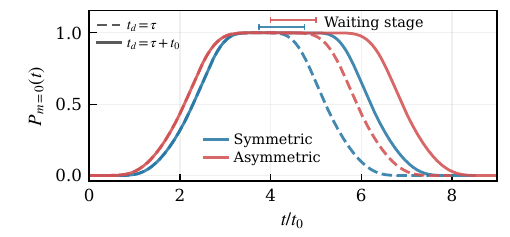}
 \caption{Central-mode occupation $P_{m=0}(t)=|c_{0,K}(t)|^2$ for two absorption onset delays at $K=6$. Blue and red curves correspond to the symmetric ($\tau=3.75t_0$) and asymmetric ($\tau=4t_0$) spectral-zero sources of Table~\ref{tab:chapter4-waveform-cases}, with $t_d=\tau$ (dashed) and $t_d=\tau+t_0$ (solid). Horizontal brackets mark the waiting stage $[\tau,\tau+t_0]$ for the solid curves, over which $P_{m=0}(t)=1$. Each trajectory ends at its transfer time $T=\tau+t_d$.}
 \label{fig:chapter4-waiting-stage}
\end{figure}

For the spectral-zero protocols, choosing $t_d>\tau$ gives a waiting stage between the end of emission at $t=\tau$ and the onset of absorption at $t=t_d$ (for the fixed emission sources of Table~\ref{tab:chapter4-waveform-cases}, this nonoverlapping branch corresponds to $T\ge 7.5t_0$ and $T\ge 8t_0$ for the symmetric and asymmetric cases, respectively, distinct from the overlapping $T=6t_0$ operating point). In the ideal lossless model, the transfer probability is independent of the duration of this stage. Figure~\ref{fig:chapter4-waiting-stage} shows the central-mode occupation for both spectral-zero examples with fixed $s_A$ and variable $t_d$. At $t_d=\tau$, the occupation reaches $1$ at the end of emission. At $t_d=\tau+t_0$, it remains at $1$ throughout the waiting stage of duration $t_0$.

For $t_d\ge \tau$, absorption contributes nothing to the emitter response during emission, so $\mathcal P_{A,K}$ and $g_{A,K}$ are independent of $t_d$. At $t=\tau$ the emitter has been depleted, and Eq.~\eqref{eq:core-response} gives
\begin{equation}
 \bar c_m(\tau)=-\ii e^{-\ii m\Delta \tau}\widetilde s_A(m\Delta).
 \label{eq:chapter4-emission-closure}
\end{equation}
Thus $\bar c_m(\tau)=0$ for $m\ne0$. Since absorption has yet to populate node $B$, the normalized excitation lies entirely in $m=0$.
Both controls vanish during the waiting stage, and the central mode is stationary in the common rotating frame.
Consequently, $|c_{0,K}(t)|^2=1$ throughout the waiting interval $\tau\le t\le t_d$ of duration $t_{\mathrm{w}}=t_d-\tau$, realizing an exact multimode generalization of sequential SWAP across the waiting-stage region ($t_d>\tau$) of Fig.~\ref{fig:unified-regime-map}.
For all $t_d\ge \tau$, Eq.~\eqref{eq:core-general-controls-state} and time reversal give the same local absorption pulse, $g_{B,K}(t_d+x)=g_{A,K}(\tau-x)$ for $0\le x\le \tau$. In the absence of loss, shifting the onset of this pulse selects the duration of the waiting stage.

In a real link the stored excitation decays at the channel rate $\kappa_{\mathrm{ch}}$, so the excitation survival probability acquires an additional factor $e^{-\kappa_{\mathrm{ch}}t_{\mathrm{w}}}$ and the useful waiting time is bounded by the channel lifetime. The waiting stage is therefore most useful for synchronization on timescales short compared with $1/\kappa_{\mathrm{ch}}$, or in links whose resonant mode has a long lifetime.

This timing flexibility allows absorption on demand and helps synchronize gate sequences across chips. Coordinating the timing of quantum state transfer and local gate operations in this way addresses a key scheduling problem in distributed quantum circuits~\cite{Ferrari2023,DelleDonne2025}.

\section{Two-stage bidirectional state exchange}
\label{sec:main-application}

In Sec.~\ref{sec:waiting-stage}, an idle waiting stage served as a passive storage interval that left one-way transfer fidelity invariant. Here we show that the same multimode framework turns an idle wait into an \emph{active} phase-control knob for bidirectional state exchange. Whereas an exact one-way protocol specifies the evolution of a single sender excitation, simultaneously swapping both node states ($\ket A\leftrightarrow\ket B$) requires steering two orthogonal inputs with the same pulse sequence. By combining an exact ESI half-transfer with a time-reversed, phase-shifted second stage, we protect one superposition input identically and isolate the exchange residual of the orthogonal input to the off-resonant channel modes. Timing an interstage wait then aligns the free-evolution phase of the dominant detuned mode pair ($m=\pm 1$) to cancel its contribution destructively, suppressing the exchange error by more than two orders of magnitude. Finally, for passive linear cavity nodes, we show that this single-excitation residual governs both arbitrary multiphoton bosonic exchange and thermal-photon leakage from an initially populated channel.

\subsection{Exchange residual from a half-transfer sequence}
\label{sec:chapter5-swap-construction}

Lacour \emph{et al.}~\cite{Lacour2006} showed how to implement a two-state rotation with two adiabatic passages by reversing the pulse order and shifting one pulse's phase in the second passage.
We use these operations on an exact finite-time half-transfer and derive the condition for exchanging the node states through a multimode channel.

\begin{figure}[tbp]
 \centering
 \includegraphics[width=\columnwidth]{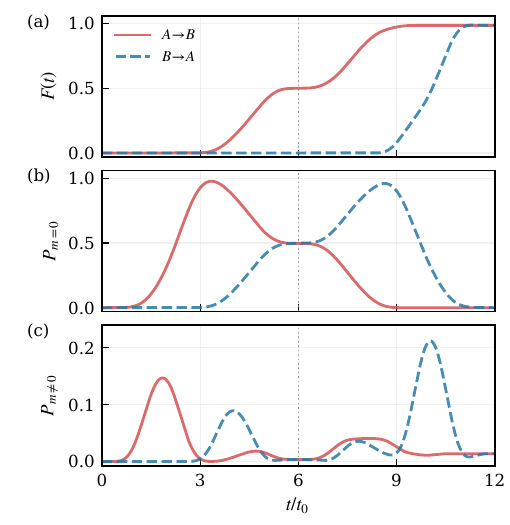}
 \caption{Two-stage exchange dynamics for the asymmetric spectral-zero protocol of Table~\ref{tab:chapter4-waveform-cases} with $\beta=0.1$ ($K=6$, single-stage duration $T=6t_0$).
 Red solid and blue dashed curves show $A\to B$ and $B\to A$ trajectories, respectively; the vertical dotted line at $t=T$ marks the boundary between stages.
 (a) Target-node population $F(t)$ ($|b(t)|^2$ for $A\to B$ and $|a(t)|^2$ for $B\to A$).
 (b) Central-mode population $P_{m=0}=|c_0(t)|^2$.
 (c) Total off-resonant mode population $P_{m\ne 0}=\sum_{m\ne 0}|c_m(t)|^2$.}
 \label{fig:asymmetric-exchange-dynamics}
\end{figure}

We build the sequence from the exact half-transfer obtained by setting $\eta=1/2$ in Eq.~\eqref{eq:core-fractional-controls-state} of Appendix~\ref{app:fractional-transfer}. It maps $\ket A$ to $\ket D=(\ket A-\ket B)/\sqrt{2}$ with zero final channel occupation. The orthogonal node state is $\ket S=(\ket A+\ket B)/\sqrt{2}$. Let $g_{A,f},g_{B,f}$ denote the half-transfer controls and $T$ its duration. For local time $u\in[0,T]$, we set
\begin{equation}
 \begin{aligned}
 g_{A,1}(u)&=g_{B,f}(T-u),&g_{B,1}(u)&=g_{A,f}(T-u),\\
 g_{A,2}(u)&=-g_{B,f}(u),&g_{B,2}(u)&=g_{A,f}(u).
 \end{aligned}
 \label{eq:main-two-stage-controls}
\end{equation}
For contiguous stages (total duration $2T$), Appendix~\ref{app:swap-proof} shows that the stage propagators $U_1$ and $U_2$ satisfy $U_1\ket D=-\ket B$ and $U_2\ket B=\ket S$ for the multimode Hamiltonian, so the two stages map $\ket D$ to $-\ket S$. In the single-mode dressed-state picture of Sec.~\ref{sec:single-mode-shortcuts}, these two passages correspond to the reference dark-state mixing angles $\pi/4\to\pi/2$ and $-\pi/2\to-\pi/4$, respectively.

Exact bidirectional exchange also requires the sequence to map $\ket S$ to $\ket D$. Let $c_{m,S}$ denote the channel-mode amplitudes at the end of the first stage for input $\ket S$, and define the exchange residual $r=\sum_m[\operatorname{Re}c_{m,S}]^2\in[0,1]$. As derived in Appendix~\ref{app:swap-proof} from time-reversal symmetry of the two-stage propagator, $r$ alone fixes the entire node block in the ordered basis $(\ket A,\ket B)$:
\begin{equation}
 U_{\mathrm{nodes}}(2T)=
 \begin{pmatrix}-r&1-r\\
 r-1&r\end{pmatrix}.
 \label{eq:main-swap-block}
\end{equation}
For either bare node input, the target-node population is $(1-r)^2$, so the swap infidelity is $\epsilon_{\mathrm{swap}}=2r-r^2$. The original node retains population $r^2$, leaving $N_{\mathrm{ch}}^{\mathrm{final}}=2r(1-r)$ in the channel. Exact exchange with the phases $\ket A\mapsto-\ket B$ and $\ket B\mapsto\ket A$ therefore occurs if and only if $r=0$.

To express $r$ directly in terms of the first-stage dynamics, we propagate stage one from $\ket B$ with an empty channel and denote its node and channel amplitudes by $a_B(u)$, $b_B(u)$, and $c_{m,B}(u)$. Since $\ket S=\ket D+\sqrt2\ket B$ and the protected path leaves the channel empty ($c_{m,D}(T)=0$), linearity gives $c_{m,S}=\sqrt2c_{m,B}(T)$. Integrating the mode equations and pairing $\pm m$ yields (Appendix~\ref{app:swap-proof})
\begin{equation}
 \begin{aligned}
 &r=4\sum_{m=1}^{K}\bigl[\operatorname{Re}c_{m,B}(T)\bigr]^2,\\
 &\operatorname{Re}c_{m,B}(T)=-\int_0^T\sin[m\Delta(T-u)]\\
 &\qquad\times\bigl[g_{B,1}(u)b_B(u)+(-1)^mg_{A,1}(u)a_B(u)\bigr]\dd u.
 \end{aligned}
 \label{eq:main-swap-residual-integral}
\end{equation}

The prescribed effective sources ensure channel closure for $\ket D$. The response to $\ket B$ is generated by its own node amplitudes, which generally give nonzero sine moments in the off-resonant modes. When only $m=0$ is retained, the sine kernel vanishes identically and the SATD sequence gives exact exchange. In the multimode case, Eq.~\eqref{eq:main-swap-residual-integral} provides an exact residual identity that identifies the mode pairs that must be controlled (evaluated from the first-stage propagation starting from $\ket B$).

\subsection{Suppression of off-resonant exchange residuals}
\label{sec:asymmetric-exchange}

\begin{figure}[tbp]
 \centering
 \includegraphics[width=\columnwidth]{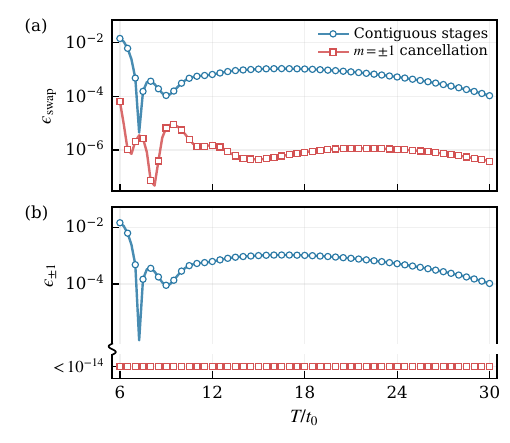}
 \caption{Single-excitation swap infidelity versus single-stage duration $T$ at $K=6$ and $t_d=\mu=2t_0$, with envelope width $w=T-4t_0$ and asymmetry $\beta(T)=0.1\sqrt{2t_0/w}$ following the dark-state scaling of Eq.~\eqref{eq:asymmetric-dark-limit-condition}.
 Solid curves show the analytical predictions for contiguous stages [blue, Eq.~\eqref{eq:main-swap-residual-integral}] and paused stages with the targeted wait $t_{\mathrm{w}}$ that cancels the $m=\pm1$ residual [red, Eq.~\eqref{eq:swap-proof-waiting-residual}; identically zero in (b)]; open markers show direct numerical integration of Eq.~\eqref{eq:core-hamiltonian} (total duration $2T$ for blue circles and $2T+t_{\mathrm{w}}$ for red squares).
 (a) Total swap infidelity after both stages.
 (b) Contribution of the $m=\pm1$ mode pair, $\epsilon_{\pm1}=(2-r)r_1$. Red squares below $10^{-14}$ are plotted at a common level below the axis break.}
 \label{fig:chapter5-asymmetric-duration}
\end{figure}

To illustrate two-stage state exchange, we use an asymmetric spectral-zero solution from the family of Sec.~\ref{sec:representative-transfer-dynamics}, choosing a smaller asymmetry $\beta=0.1$ (versus $\beta=0.5$ in Table~\ref{tab:chapter4-waveform-cases}) to move closer to the dark-state regime and suppress higher-mode residuals after phase cancellation. We construct the half-transfer with Eq.~\eqref{eq:core-fractional-controls-state} and propagate the node and channel state through both stages with the controls in Eq.~\eqref{eq:main-two-stage-controls}. At $T=6t_0$ and $K=6$, reducing $\beta$ incurs no coupling penalty: the peak drive is $g_{\max}/\Delta\simeq 0.254$ (slightly below $0.274$ at $\beta=0.5$), falling further to $0.089$ at $T=30t_0$ along the scan of Fig.~\ref{fig:chapter5-asymmetric-duration}.

In Fig.~\ref{fig:asymmetric-exchange-dynamics}(a), $A\to B$ rises smoothly across both stages while $B\to A$ stays small during stage one and climbs sharply once coupling at $A$ resumes at $t=T+t_d$, with both directions reaching $F(2T)\simeq0.986$. While the central mode $P_{m=0}$ nearly empties by $2T$ [Fig.~\ref{fig:asymmetric-exchange-dynamics}(b)], off-resonant modes $P_{m\ne 0}$ carry most of the remaining channel population [Fig.~\ref{fig:asymmetric-exchange-dynamics}(c)].

Scaling the single-stage duration $T$ along the fixed-delay dark-state path ($t_d=\mu=2t_0$, $w=T-4t_0$, $\beta(T)=0.1\sqrt{2t_0/w}$), contiguous-stage swap infidelity drops from $1.43\times10^{-2}$ at $T=6t_0$ to $1.06\times10^{-4}$ at $T=30t_0$ [Fig.~\ref{fig:chapter5-asymmetric-duration}(a)], with Eq.~\eqref{eq:main-swap-residual-integral} matching direct propagation everywhere. Nonmonotonic oscillations and sharp downward dips (such as near $T\approx 7.2t_0$, where $\operatorname{Re}c_{1,B}(T)$ crosses zero naturally) arise from shifting phase alignment between the first-stage drive and the sine kernel in Eq.~\eqref{eq:main-swap-residual-integral}. Crucially, the nearest detuned pair $m=\pm1$ [$r_1=4[\operatorname{Re}c_{1,B}(T)]^2$, Fig.~\ref{fig:chapter5-asymmetric-duration}(b)] accounts for over $90\%$ of the total infidelity across most durations, suggesting that a targeted interstage phase shift can suppress the error dramatically.

During an interstage wait $t_{\mathrm{w}}$, both couplings vanish, keeping the protected input parked at node $B$ while the leaked off-resonant amplitudes evolve freely [Eq.~\eqref{eq:swap-proof-waiting-residual}, Appendix~\ref{app:swap-proof}]. Whenever $c_{1,B}(T)\ne0$, setting the shortest nonnegative wait $t_{\mathrm{w}}=[(2\arg c_{1,B}(T)-\pi)\bmod 2\pi]/\Delta$ cancels the $m=\pm1$ pair to numerical precision [red squares below $10^{-14}$ in Fig.~\ref{fig:chapter5-asymmetric-duration}(b)]. At $T=6t_0$, this gives $t_{\mathrm{w}}\simeq1.124t_0$ (total duration $2T+t_{\mathrm{w}}\simeq13.124t_0$) and cuts the single-excitation swap infidelity by more than two orders of magnitude to $6.47\times10^{-5}$ (versus $2.84\times 10^{-4}$ at $\beta=0.5$; target population $99.9935\%$ for both $A\to B$ and $B\to A$), leaving only higher-mode residuals. Moreover, these exchange metrics converge rapidly with mode cutoff: increasing $K$ from $6$ to $40$ at $T=6t_0$ alters the peak coupling ($0.254\to 0.256\Delta$), contiguous infidelity ($1.43\times10^{-2}\to 1.42\times10^{-2}$), and post-wait infidelity ($6.47\times10^{-5}\to 6.54\times10^{-5}$) by roughly $1\%$ or less.

For passive linear cavity nodes, the single-excitation propagator governs the full bosonic mode transformation across all photon numbers
(Sec.~\ref{sec:chapter5-thermal-noise}): at $r=0$, arbitrary cavity states are exchanged up to known local phases,
whereas nonzero $r$ quantifies residual mode mixing and leakage
(complementing photon-loss detection in bosonically encoded cavity links~\cite{Burkhart2021}).

\subsection{Initial thermal-channel noise in linear cavities}
\label{sec:chapter5-thermal-noise}

In practical interconnects, channel modes begin with finite thermal occupation near the ambient stage temperature. Active cooling such as quantum-circuit refrigeration~\cite{Tan2017QuantumRefrigerator} lowers this occupation temporarily, after which the link gradually rethermalizes~\cite{Qiu2026}.

State transfer itself can provide passive protection in a lossless linear system. While exact one-way transfer shields the receiving node, making its final state independent of the channel's initial thermal occupation~\cite{Vermersch2017,Xiang2017}, the emitting node can still absorb thermal photons and must then be reset. By contrast, exact bidirectional exchange protects both nodes simultaneously. For our two-stage exchange protocol in a multimode channel, thermal photons leak into both outputs whenever $0<r<1$; the channel coupling vanishes at both $r=0$ (exact exchange) and $r=1$ (sign-flipped self-return without exchange). If each channel mode initially has a mean thermal occupation of $\bar n$, the mean number of thermal photons added at either output $X=A,B$ is
\begin{equation}
 n_X^{\mathrm{th}}=2\bar n\,r(1-r)
      =\bar n N_{\mathrm{ch}}^{\mathrm{final}},
 \label{eq:main-thermal-residual}
\end{equation}
where $N_{\mathrm{ch}}^{\mathrm{final}}$ is the channel population remaining after exchange for a single excitation initially at either node (Appendix~\ref{app:swap-proof}). In particular, $n_X^{\mathrm{th}}\simeq\bar n\epsilon_{\mathrm{swap}}$ for small $r$.

Equation~\eqref{eq:main-thermal-residual} accounts for the initial thermal occupation of a lossless channel. Two further contributions must be included in a complete noise budget. First, if the channel modes decay at rate $\kappa_{\mathrm{ch}}$ into a bath with mean occupation $\bar n$, thermal photons are injected throughout the protocol. To leading order in $\kappa_{\mathrm{ch}}$, linearity gives an added occupation at each output of order $\kappa_{\mathrm{ch}}\bar n\,\mathcal A_{\mathrm{ch}}$, where $\mathcal A_{\mathrm{ch}}$ is the time-integrated channel population of the time-reversed trajectory that ends in that output; for $\mathcal A_{\mathrm{ch}}$ of a few $t_0$, this dynamical contribution can exceed $\bar n\,\epsilon_{\mathrm{swap}}$. Second, for qubit nodes a thermal channel populates multi-excitation sectors, and the node nonlinearity invalidates the linear mode-transformation argument; Eq.~\eqref{eq:main-thermal-residual} therefore applies to linear cavity nodes.

\section{Discussion}
\label{sec:discussion}

Effective-source inversion (ESI) separates the linear causal response of the channel from the bilinear coupling between the unknown controls and node amplitudes,
reducing exact boundary-control design to explicit realizability conditions on the effective emission and absorption sources (Theorem~\ref{thm:completeness}).
This separation makes it possible to test directly whether prescribed emission and absorption histories admit a bounded physical realization,
including at complete node depletion, and reveals that single-mode adiabatic passage (STIRAP) and its dressed-state shortcut (SATD)~\cite{Baksic2016}, sequential SWAP,
traveling-wave CZKM matching~\cite{Cirac1997}, and finite-mode ADSC~\cite{HeZhang2025} are not disconnected paradigms,
but limiting regimes within a unified ESI framework (Fig.~\ref{fig:unified-regime-map} and Table~\ref{tab:source-space-map}).

A central physical consequence of this framework is a reappraisal of propagation memory. In a unidirectional traveling-wave description, exact finite-time emitter depletion requires a divergent switch-off coupling~\cite{Nurdin2016} and bounded unidirectional links remain trapped behind the coupling-limited error floor $1-P_B(T)\ge e^{-\kappa_*(T-t_0)/2}$. Coherent radiation returning to the emitter fundamentally alters these endpoint dynamics and can sustain a nonzero terminal field as the emitter population vanishes. Exploiting this mechanism, our integer-delay and spectral-zero constructions achieve exact transfer via bounded controls of tunable $C^j$ switching regularity, whose waveforms converge uniformly as the mode cutoff is removed and incur at most an $O(K^{-1})$ population error when the limiting infinite-mode waveform is applied at finite $K$. Conversely, in the lossless, dispersionless delay-line limit, Sec.~\ref{sec:two-routes-picture} and Appendix~\ref{app:causal-speed-limit} establish that returning radiation is necessary for exact bounded transfer, imposing the sharp bounds $\tau>2t_0$, $T>3t_0$, and $\mathcal A_{\mathrm{ch}}=t_0+2t_0E_{\mathrm{return}}>t_0$. Symmetric spectral-zero protocols populate the entire causally allowed quadrant $t_d>t_0,\,\tau>2t_0$ and approach both duration and occupation limits simultaneously along the short-window branch.

In practical hardware, the advantage of echo-regularized exact control depends on the interplay between coherent precision, control resources, and dissipation.
As quantified by the equal-resource crossover in Fig.~\ref{fig:chapter4-loss-crossover} and the leading-order loss balance
$1-P_B(T)\simeq\gamma_{\mathrm{n}} T+(\kappa_{\mathrm{ch}}-\gamma_{\mathrm{n}})\mathcal A_{\mathrm{ch}}$ (Sec.~\ref{sec:numerical-results}),
eliminating coherent errors is decisive in low-loss interconnects such as cryogenic waveguides and superconducting coaxial links ($Q_{\mathrm{ch}}\sim 10^5\text{--}10^6$ at modest couplings),
whereas stronger channel dissipation eventually favors shorter-residence approximate wave-packet protocols once channel exposure dominates the error budget.

Beyond one-way transfer, spectral-zero protocols exhibit weak sensitivity to timing offsets over the sampled range and support programmable retrieval after storage in the resonant mode for nonoverlapping pulses, offering a natural primitive for interchip gate synchronization. Moreover, our two-stage single-excitation exchange construction admits targeted interstage phase cancellation of dominant $m=\pm 1$ off-resonant residuals and yields an exact residual identity that simultaneously governs bidirectional exchange errors and initial thermal-channel noise leakage in passive linear cavity networks (with dynamical bath injection and qubit nonlinearity setting the additional boundaries of a full hardware noise budget).

Several scope boundaries of the present analytical constructions point directly to open theoretical problems. Our closed-form protocol families assume real controls, resonant nodes, an equidistant mode spectrum, and mode-independent local couplings within the single-excitation subspace. While this single-excitation propagator completely fixes the multiphoton bosonic transformation for passive linear cavities, implementing a full two-qubit SWAP gate requires independent verification in the doubly excited $\ket{11}$ sector. Furthermore, the delay-line bounds $T>3t_0$ and $\mathcal A_{\mathrm{ch}}>t_0$ rely on an ideal dispersionless light cone with local boundary couplings; waveguide dispersion, nonlocal multipoint couplings (such as giant atoms), and finite coupler bandwidth modify this causal structure and merit dedicated investigation. Appendix~\ref{app:general-mode-inversion} extends these realizability conditions to arbitrary finite spectra, complex controls, detuned nodes, and mode-dependent port couplings, yet constructing closed-form admissible source families in such general dispersive or nonuniform channels remains open.

Looking ahead, ESI provides a natural analytical foundation for hybrid optimal control and broader non-Markovian quantum architectures. Because exact transfer is encoded directly in the admissible source constraints, numerical optimal control~\cite{Dong2025} can focus squarely on hardware-level objectives such as minimizing channel exposure, enforcing finite control bandwidth, compensating coupler-induced frequency shifts, or routing excitations across multinode networks. The same design principles are especially relevant to platforms where propagation delays are inherently long compared with local gate times, including meter-scale cryogenic microwave links, slow-wave acoustic resonators, and fiber-coupled optical cavities. More broadly, these results elevate coherent propagation memory from a parasitic obstacle to a controllable resource, expanding the class of state-transfer tasks realizable exactly with bounded boundary controls in distributed quantum networks.

\begin{acknowledgments}
This work was partially supported by the Quantum Science and Technology--National Science and Technology Major Project (Grant Nos. 2021ZD0301702 and 2024ZD0302000), the Natural Science Foundation of Jiangsu Province (Grant Nos. BK20232002 and BK20233001), the Basic Research Program of Jiangsu (Grant No. BK20251248), the National Natural Science Foundation of China (Grant Nos. 12074179 and 12504579), the Postdoctoral Fellowship Program of CPSF (Grant No. GZC20261876), and the Natural Science Foundation of Shandong Province (Grant No. ZR2023LZH002).
\end{acknowledgments}

\appendix
\section{Derivation of effective-source inversion}
\label{app:real-amplitudes}

This appendix derives the real-amplitude symmetry, population integrals, time-reversal reflection, and exact realizability theorem used in Sec.~\ref{sec:unified-framework}, for the symmetric integer spectrum $m=-K,\ldots,K$, real controls $g_A,g_B$, and initial state $a(0)=1$, $b(0)=c_m(0)=0$.

\subsection{Real-control amplitude symmetry}

Substituting $\ket\psi=a\ket A+b\ket B+\sum_m c_m\ket{C_m}$ into the Schr\"odinger equation with Eq.~\eqref{eq:core-hamiltonian} yields
\begin{equation}
 \begin{aligned}
  \ii\dot b&=g_B\sum_m c_m,\qquad
  \ii\dot a=g_A\sum_m (-1)^mc_m,\\
  \ii\dot c_m&=m\Delta c_m+g_B b+(-1)^mg_A a.
 \end{aligned}
 \label{eq:core-amplitude-equations}
\end{equation}
For real controls, channel modes at opposite detunings $\pm m\Delta$ carry the same port parity, $(-1)^{-m}=(-1)^m$. Complex conjugation combined with mode reflection, $(a,b,c_m)\mapsto(a^*,b^*,-c_{-m}^*)$, therefore leaves both Eq.~\eqref{eq:core-amplitude-equations} and the initial state invariant. For continuous (and more generally bounded measurable) real controls, uniqueness of the absolutely continuous solution enforces
\begin{equation}
 a(t),b(t)\in\mathbb R,\qquad c_{-m}(t)=-c_m(t)^*.
 \label{eq:core-real-amplitude-symmetry}
\end{equation}
The node amplitudes thus remain real throughout the evolution while the mode amplitudes pair under complex conjugation.

\subsection{Control inversion via population integrals}

Introducing $g_A a=\alpha s_A$, $g_B b=-\alpha s_B$, and $c_m=\alpha(-1)^m\bar c_m$ converts the mode equation into $\ii\dot{\bar c}_m=m\Delta \bar c_m+s_A-(-1)^ms_B$, whose integral from $\bar c_m(0)=0$ is Eq.~\eqref{eq:core-response}. By Eq.~\eqref{eq:core-real-amplitude-symmetry}, $\bar c_{-m}=-\bar c_m^*$, so the local fields $\mathcal E_A$ and $\mathcal E_B$ of Sec.~\ref{sec:source-response-inversion} are real and the node equations reduce to
\begin{equation}
 \dot a=-\alpha g_A\mathcal E_A,\qquad
 \dot b=-\alpha g_B\mathcal E_B.
 \label{eq:core-endpoint-source-equations}
\end{equation}
Multiplying by $2a$ and $2b$ and substituting the effective-source definitions eliminates the controls:
\begin{equation}
 \frac{\dd a^2}{\dd t}=-2\alpha^2s_A\mathcal E_A,\qquad
 \frac{\dd b^2}{\dd t}=2\alpha^2s_B\mathcal E_B.
 \label{eq:core-population-derivatives}
\end{equation}

Switching off $g_A$ after $\tau$ leaves $a(t)=a(\tau)$ constant for $t\ge\tau$, without fixing the residual population $P_{\mathrm{res}}=a(\tau)^2\ge0$. Integrating Eq.~\eqref{eq:core-population-derivatives} from $\tau$ and $0$ gives $a(t)^2=P_{\mathrm{res}}+\alpha^2\mathcal P_A(t)$ and $b(t)^2=\alpha^2\mathcal P_B(t)$ in terms of Eq.~\eqref{eq:core-tail}; note that $\mathcal P_A(\tau)=0$ holds by definition and does not by itself force $P_{\mathrm{res}}=0$. Complete transfer ($\ket{\psi(T)}=-\ket B$) requires $a(\tau)=a(T)=0$, which sets $P_{\mathrm{res}}=0$ and yields
\begin{equation}
 a(t)^2=\alpha^2\mathcal P_A(t),\qquad b(t)^2=\alpha^2\mathcal P_B(t),
 \label{eq:core-population-integrals}
\end{equation}
with normalization $\alpha=1/\sqrt{\mathcal P_A(0)}$ ($\mathcal P_A(0)>0$). Choosing the canonical sign branch $a\ge0$ and $b\le0$ maps nonnegative sources $s_A,s_B\ge0$ to nonnegative controls $g_A,g_B\ge0$ via $g_A a=\alpha s_A$ and $g_B b=-\alpha s_B$, giving Eq.~\eqref{eq:core-general-controls-state}.

Similarly, $\dd\sum_m|\bar c_m|^2/\dd t=2s_A\mathcal E_A-2s_B\mathcal E_B$ integrates with $\bar c_m(0)=\mathcal P_B(0)=0$ to
\begin{equation}
 \mathcal P_A(t)+\mathcal P_B(t)+\sum_m|\bar c_m(t)|^2=\mathcal P_A(0).
 \label{eq:core-excitation-conservation}
\end{equation}
Dividing by $\mathcal P_A(0)$ expresses probability conservation for complete emission. Physical populations therefore require $0\le \mathcal P_A,\mathcal P_B\le \mathcal P_A(0)$ (whereas $P_{\mathrm{res}}>0$ allows negative $\mathcal P_A$ as long as $P_{\mathrm{res}}+\alpha^2\mathcal P_A\ge0$).

\subsection{Population reflection under time reversal}

Impose $s_B(t)=s_A(T-t)$ [Eq.~\eqref{eq:core-source-time-reversal}], so $s_B$ is supported on $[T-\tau,T]$ and $\mathcal P_B(t)=0$ for $t\le T-\tau$. When every channel mode closes at $T$ [$\bar c_m(T)=0$], integrating Eq.~\eqref{eq:core-response} backward from $T$ gives
\begin{equation*}
 \bar c_m(t)=\ii\int_t^T e^{-\ii m\Delta(t-t')}\bigl[s_A(t')-(-1)^ms_A(T-t')\bigr]\dd t'.
\end{equation*}
Substituting $t'=T-u$ and comparing with the complex conjugate of the forward integral yields $\bar c_m(T-t)=-(-1)^m\bar c_m(t)^*$, and hence $\mathcal E_B(t)=\mathcal E_A(T-t)$. The absorber population integral therefore reflects the emitter tail:
\begin{equation}
 \mathcal P_B(t)=2\int_0^t s_A(T-t')\mathcal E_A(T-t')\dd t'=\mathcal P_A(T-t).
 \label{eq:core-population-reflection}
\end{equation}

\subsection{Proof of Theorem~\ref{thm:completeness}}
\label{app:completeness-proof}

We prove Theorem~\ref{thm:completeness} in full generality for bounded measurable ($L^\infty$) real sources and controls, using Eqs.~\eqref{eq:core-amplitude-equations}, \eqref{eq:core-response}--\eqref{eq:core-tail}, and~\eqref{eq:core-excitation-conservation} (which follows from the channel equation alone). Because $s_A$ vanishes for $t\ge\tau$, we have $\mathcal P_A(t)=0$ on $[\tau,T]$.

\emph{Necessity.} Suppose bounded measurable controls $g_A,g_B$ (with $|g_A(t)|,|g_B(t)|\le g_*$ for some finite $g_*>0$) realize the sources almost everywhere via $g_A a=\alpha s_A$ and $g_B b=-\alpha s_B$ and achieve exact transfer at $T$. Since $g_A=0$ after $\tau$ and $a(T)=0$, we have $P_{\mathrm{res}}=0$ and Eq.~\eqref{eq:core-population-integrals} holds with $\alpha=\mathcal P_A(0)^{-1/2}$. Thus $\mathcal P_A(0)>0$ and $\mathcal P_A=a^2/\alpha^2\ge0$, $\mathcal P_B=b^2/\alpha^2\ge0$ everywhere, giving condition~(ii). Taking magnitudes in the source relations gives $|s_A|=|g_A|\sqrt{\mathcal P_A}\le g_*\sqrt{\mathcal P_A}$ and $|s_B|=|g_B|\sqrt{\mathcal P_B}\le g_*\sqrt{\mathcal P_B}$ almost everywhere, proving condition~(iii). Finally, $c_m(T)=0$ gives mode closure~(i).

\emph{Sufficiency on positive-population intervals.} Assume conditions~(i)--(iii) hold, set $\alpha=\mathcal P_A(0)^{-1/2}$, and construct $(a,b,c_m,g_A,g_B)$ via Eq.~\eqref{eq:core-general-controls-state}, setting $g_A=0$ on $\{\mathcal P_A=0\}$ and $g_B=0$ on $\{\mathcal P_B=0\}$. Under condition~(iii), $|s_A|\le g_*\sqrt{\mathcal P_A}$ automatically forces $s_A=0$ almost everywhere on $\{\mathcal P_A=0\}$ and $|g_A|=|s_A|/\sqrt{\mathcal P_A}\le g_*$ almost everywhere on $\{\mathcal P_A>0\}$ (and identically for $s_B,g_B$ with $\mathcal P_B$). Hence $g_A a=\alpha s_A$ and $g_B b=-\alpha s_B$ hold almost everywhere, and modifying $g_A,g_B$ on a null set if needed makes $|g_A(t)|,|g_B(t)|\le g_*$ everywhere with the prescribed supports. The mode equation in Eq.~\eqref{eq:core-amplitude-equations} follows directly from the definition of $\bar c_m$. On any open interval where $\mathcal P_A>0$, differentiating $a=\sqrt{\mathcal P_A/\mathcal P_A(0)}$ gives
\begin{equation*}
 \dot a=\frac{\dot{\mathcal P}_A}{2\sqrt{\mathcal P_A\,\mathcal P_A(0)}}=-\frac{s_A\mathcal E_A}{\sqrt{\mathcal P_A\,\mathcal P_A(0)}}=-\frac{g_A\mathcal E_A}{\sqrt{\mathcal P_A(0)}},
\end{equation*}
matching the emitter equation in Eq.~\eqref{eq:core-amplitude-equations} almost everywhere via $\sum_m(-1)^mc_m=-\ii\mathcal E_A/\sqrt{\mathcal P_A(0)}$.

\emph{Extension across population zeros.} On $\{\mathcal P_A>0\}$, the derivative satisfies $|\dot a|\le M_a=\|g_A\|_\infty\|\mathcal E_A\|_\infty/\sqrt{\mathcal P_A(0)}$. Because $a$ is continuous and vanishes on $\{\mathcal P_A=0\}$, bounding increments across intermediate zeros shows that $a$ is globally Lipschitz with constant $M_a$, hence absolutely continuous. Almost everywhere on $\{\mathcal P_A=0\}$, $\dot a=0$ (since $a\ge0$ attains its minimum) while $g_A=0$ makes the right-hand side vanish, so the emitter equation holds everywhere in integral form. The exact same argument for $b=-\sqrt{\mathcal P_B/\mathcal P_A(0)}$, using $\dot b=-\dot{\mathcal P}_B/(2\sqrt{\mathcal P_B\,\mathcal P_A(0)})=-g_B\mathcal E_B/\sqrt{\mathcal P_A(0)}$ and $\sum_m c_m=-\ii\mathcal E_B/\sqrt{\mathcal P_A(0)}$, verifies the receiver equation. Because Eq.~\eqref{eq:core-amplitude-equations} is linear with bounded measurable coefficients, Carath\'eodory's theorem guarantees a unique absolutely continuous solution matching the initial data $a(0)=1$, $b(0)=c_m(0)=0$. At $T$, $\mathcal P_A(T)=0$ and closure~(i) give $a(T)=c_m(T)=0$, and Eq.~\eqref{eq:core-excitation-conservation} yields $\mathcal P_B(T)=\mathcal P_A(0)$, hence $b(T)=-1$.

\emph{Uniqueness and control freedoms.} The source pair uniquely fixes $\alpha=\mathcal P_A(0)^{-1/2}$, the populations $a^2=\mathcal P_A/\mathcal P_A(0)$ and $b^2=\mathcal P_B/\mathcal P_A(0)$, and the channel amplitudes $c_m$. On each maximal interval where $\mathcal P_A>0$ (other than the initial component pinned by $a(0)=1$), reversing the signs of $a$ and $g_A$ simultaneously leaves $g_A a$ and the equations of motion unchanged; the same holds for $(b,g_B)$ on each maximal interval where $\mathcal P_B>0$. Thus interior population zeros permit distinct sign branches (whereas if $\mathcal P_A>0$ on $[0,\tau)$ and $\mathcal P_B>0$ on $(t_d,T]$, only the overall sign of $(b,g_B)$ is free). Up to these sign choices, the controls are unique almost everywhere except on subsets where a node population and its local field vanish simultaneously ($\mathcal P_A=\mathcal E_A=0$ or $\mathcal P_B=\mathcal E_B=0$), where any bounded control value leaves the trajectory from $\ket A$ unaffected (though it can affect other inputs). \hfill$\square$

\section{Extension to fractional transfer}
\label{app:fractional-transfer}

To leave a prescribed excitation fraction $1-\eta$ at the emitter and transfer $\eta\in(0,1]$ to the receiver with an empty channel,
\begin{equation}
 \ket{\psi_\eta(T)}=\sqrt{1-\eta}\ket A-\sqrt\eta\ket B,\qquad
 c_{m,\eta}(T)=0,
 \label{eq:core-fractional-transfer}
\end{equation}
we need to modify only the emission control while keeping the absorption control identical to that of complete transfer.

Start from any realizable time-reversed complete-transfer source pair $s_A$, $s_B(t)=s_A(T-t)$, and its associated functions $\bar c_m$, $\mathcal P_A$, and $\mathcal P_B=\mathcal P_A(T-t)$. Because Eqs.~\eqref{eq:core-response}, \eqref{eq:core-excitation-conservation}, and~\eqref{eq:core-population-reflection} depend only on the sources, we simply integrate Eq.~\eqref{eq:core-population-derivatives} with the nonzero residual population $a_\eta(\tau)^2=1-\eta$ instead of $0$. Matching $a_\eta(0)=1$ fixes $\alpha_\eta=\sqrt{\eta/\mathcal P_A(0)}$, and inverting $g_{A,\eta}a_\eta=\alpha_\eta s_A$ and $g_{B,\eta}b_\eta=-\alpha_\eta s_B$ yields
\begin{equation}
 \begin{aligned}
  g_{A,\eta}(t)&=\frac{\sqrt\eta\,s_A(t)}{\sqrt{(1-\eta)\mathcal P_A(0)+\eta \mathcal P_A(t)}},\\
  g_{B,\eta}(t)&=\frac{s_A(T-t)}{\sqrt{\mathcal P_A(T-t)}},\\
  a_\eta(t)&=\sqrt{1-\eta+\frac{\eta \mathcal P_A(t)}{\mathcal P_A(0)}},\\
  b_\eta(t)&=-\sqrt{\frac{\eta \mathcal P_A(T-t)}{\mathcal P_A(0)}},\\
  c_{m,\eta}(t)&=\frac{\sqrt\eta\,(-1)^m\bar c_m(t)}{\sqrt{\mathcal P_A(0)}}.
 \end{aligned}
 \label{eq:core-fractional-controls-state}
\end{equation}

Compared with complete transfer ($\eta=1$), both node drives in the linear channel equation are scaled by the same constant factor $\sqrt\eta$: $g_{A,\eta}a_\eta=\sqrt\eta\,g_{A,1}a_1$ and $g_{B,\eta}b_\eta=\sqrt\eta\,g_{B,1}b_1$. Linearity therefore scales every channel amplitude identically, $c_{m,\eta}(t)=\sqrt\eta\,c_{m,1}(t)$, preserving final mode closure $c_{m,\eta}(T)=0$ and reducing the transient channel population uniformly by $\eta$. Direct differentiation confirms Eq.~\eqref{eq:core-endpoint-source-equations}, and $\mathcal P_A(\tau)=0$ gives the target state~\eqref{eq:core-fractional-transfer}. For $0<\eta<1$, the denominator of $g_{A,\eta}$ stays positive even at switch-off, so the original positivity and switching conditions remain sufficient while the physical controls no longer obey $g_{B,\eta}(t)=g_{A,\eta}(T-t)$.

\section{Causal limits on quantum state transfer}
\label{app:input-output}

This appendix establishes the delayed input-output description of the ideal lossless, dispersionless delay line ($K\to\infty$ at fixed $\Delta$) and proves the causal transfer limits discussed in Sec.~\ref{sec:two-routes-picture}: exact transfer with bounded local couplings requires returning radiation, total duration $T>3t_0$, and integrated channel occupation $\mathcal A_{\mathrm{ch}}>t_0$. We also quantify the time-margin and occupation costs of a finite peak coupling, show that a short-window spectral-zero branch approaches both bounds simultaneously, and derive the universal infidelity floor for unidirectional or pre-echo transfer.

\emph{Delayed input-output description.} On the nonnegative real-control branch of Sec.~\ref{sec:continuous-transfer}, set $\sqrt{\kappa_A}=\sqrt{2t_0}\,g_A$ and $\sqrt{\kappa_B}=\sqrt{2t_0}\,g_B$, extend all source and field histories by zero to negative times, and separate the instantaneous self-response from the incoming fields via $\xi_{A,\mathrm{in}}=(\alpha\mathcal E_{A,\infty}-t_0g_Aa)/\sqrt{2t_0}$ and $\xi_{B,\mathrm{in}}=(\alpha\mathcal E_{B,\infty}-t_0g_Bb)/\sqrt{2t_0}$. Substituting these definitions into Eq.~\eqref{eq:core-endpoint-source-equations} yields the local node equations
\begin{equation}
 \begin{aligned}
  \dot a&=-\frac{\kappa_A}{2}a-\sqrt{\kappa_A}\,\xi_{A,\mathrm{in}},\\
  \dot b&=-\frac{\kappa_B}{2}b-\sqrt{\kappa_B}\,\xi_{B,\mathrm{in}},
 \end{aligned}
 \label{eq:appendix-input-output-node-dynamics}
\end{equation}
while substituting Eq.~\eqref{eq:infinite-independent-source-responses} with $\alpha s_A=g_Aa$ and $\alpha s_B=-g_Bb$ expresses the incoming fields as delayed source sums:
\begin{equation}
 \begin{aligned}
  \xi_{A,\mathrm{in}}(t)
  &=\alpha\sqrt{2t_0}\Bigl[\sum_{n\ge1}s_A(t-2nt_0)\\
  &\hspace{4em}-\sum_{n\ge0}s_B(t-(2n+1)t_0)\Bigr],\\
  \xi_{B,\mathrm{in}}(t)
  &=\alpha\sqrt{2t_0}\Bigl[\sum_{n\ge0}s_A(t-(2n+1)t_0)\\
  &\hspace{4em}-\sum_{n\ge1}s_B(t-2nt_0)\Bigr].
 \end{aligned}
 \label{eq:appendix-input-field-histories}
\end{equation}
Shifting either sum by $t_0$ reindexes all delayed terms into the opposite port's incoming field up to the $n=0$ local emission term. Defining the outgoing fields
\begin{equation}
 \xi_{A,\mathrm{out}}=\xi_{A,\mathrm{in}}+\sqrt{\kappa_A}\,a,\qquad
 \xi_{B,\mathrm{out}}=\xi_{B,\mathrm{in}}+\sqrt{\kappa_B}\,b,
 \label{eq:appendix-output-field-relations}
\end{equation}
the shifted sums close into the propagation relations $\xi_{B,\mathrm{in}}(t)=\xi_{A,\mathrm{out}}(t-t_0)$ and $\xi_{A,\mathrm{in}}(t)=\xi_{B,\mathrm{out}}(t-t_0)$. In particular, the CZKM source pair $s_B(t)=s_A(t-t_0)$ cancels every echo in Eq.~\eqref{eq:appendix-input-field-histories}, yielding $\xi_{A,\mathrm{in}}=\xi_{B,\mathrm{out}}=0$ and $\xi_{B,\mathrm{in}}(t)=\xi_{A,\mathrm{out}}(t-t_0)=\xi(t-t_0)$ with the normalized envelope $\xi(t)=\sqrt{2t_0/\mathcal P_{A,\infty}(0)}\,s_A(t)$ of Sec.~\ref{sec:continuous-transfer}.

\subsection{Why exact transfer takes more than three transits}
\label{app:causal-speed-limit}

An echo can empty the emitter in finite time only if it returns early enough for the final emitted radiation to reach the receiver by $T$. To establish this limit in full generality, consider an initially empty, lossless, dispersionless delay line ($a(0)=1$, $b(0)=0$, fields vanishing for $t<0$) with arbitrary bounded complex port couplings $\lambda_A(t),\lambda_B(t)\in\mathbb C$ ($\kappa_j=|\lambda_j|^2$) and arbitrary bounded real time-dependent node detunings $\delta_A(t),\delta_B(t)$, with no direct node-node coupling. Including phases and detunings generalizes Eqs.~\eqref{eq:appendix-input-output-node-dynamics}--\eqref{eq:appendix-output-field-relations} to
\begin{equation}
 \begin{aligned}
  \dot a&=-\!\left(\ii\delta_A+\frac{\kappa_A}{2}\right)a-\lambda_A^*\xi_{A,\mathrm{in}},\\
  \dot b&=-\!\left(\ii\delta_B+\frac{\kappa_B}{2}\right)b-\lambda_B^*\xi_{B,\mathrm{in}},\\
  \xi_{A,\mathrm{out}}&=\xi_{A,\mathrm{in}}+\lambda_A a,\quad
  \xi_{B,\mathrm{out}}=\xi_{B,\mathrm{in}}+\lambda_B b,\\
  \xi_{B,\mathrm{in}}(t)&=\xi_{A,\mathrm{out}}(t-t_0),\\
  \xi_{A,\mathrm{in}}(t)&=\xi_{B,\mathrm{out}}(t-t_0).
 \end{aligned}
 \label{eq:app-signed-delay-line}
\end{equation}

\emph{Energy balance and channel occupation.} Independently of detunings and coupling phases, Eq.~\eqref{eq:app-signed-delay-line} implies local flux conservation at each port, $\dd|a|^2/\dd t=|\xi_{A,\mathrm{in}}|^2-|\xi_{A,\mathrm{out}}|^2$ and $\dd|b|^2/\dd t=|\xi_{B,\mathrm{in}}|^2-|\xi_{B,\mathrm{out}}|^2$. Summing both balances and applying the delay relations expresses the instantaneous channel population as the field energy currently in flight:
\begin{equation}
 \begin{aligned}
  N_{\mathrm{ch}}(t)&=1-|a(t)|^2-|b(t)|^2\\
  &=\int_{t-t_0}^t\bigl(|\xi_{A,\mathrm{out}}(u)|^2+|\xi_{B,\mathrm{out}}(u)|^2\bigr)\dd u.
 \end{aligned}
 \label{eq:app-delay-line-energy}
\end{equation}
Exact transfer at time $T$ requires $a(T)=0$, $|b(T)|=1$, and $N_{\mathrm{ch}}(T)=0$, so both outgoing fields vanish almost everywhere on the final transit $[T-t_0,T]$. Integrating Eq.~\eqref{eq:app-delay-line-energy} over $[0,T]$ then gives
\begin{equation*}
 \mathcal A_{\mathrm{ch}}=t_0\int_0^{T-t_0}\bigl(|\xi_{A,\mathrm{out}}|^2+|\xi_{B,\mathrm{out}}|^2\bigr)\dd u.
\end{equation*}
Meanwhile, integrating node $A$'s energy balance over $[0,T]$ yields $\int_0^T|\xi_{A,\mathrm{out}}|^2\dd u=1+\int_0^T|\xi_{A,\mathrm{in}}|^2\dd u=1+E_{\mathrm{return}}$, with $E_{\mathrm{return}}=\int_0^T|\xi_{B,\mathrm{out}}|^2\dd u$. Combining the two identities proves Eq.~\eqref{eq:delay-line-area-bound}, $\mathcal A_{\mathrm{ch}}=t_0+2t_0E_{\mathrm{return}}$. Equality $\mathcal A_{\mathrm{ch}}=t_0$ would force $\xi_{B,\mathrm{out}}=0$ and hence $\xi_{A,\mathrm{in}}=0$ almost everywhere, leaving $|a(T)|=\exp(-\tfrac12\int_0^T\kappa_A\,\dd u)>0$ for bounded $\kappa_A$, a contradiction. Returning radiation is therefore indispensable, and $\mathcal A_{\mathrm{ch}}>t_0$.

\emph{Earliest return.} As illustrated in Fig.~\ref{fig:causal-spacetime-limit}(a) (Sec.~\ref{sec:two-routes-picture}), no radiation reaches $B$ before $t_0$, so $b(t)=\xi_{B,\mathrm{out}}(t)=0$ on $[0,t_0]$ and no echo can return to $A$ before $2t_0$ ($\xi_{A,\mathrm{in}}=0$ on $[0,2t_0]$). Solving $\dd|a|^2/\dd t=-\kappa_A|a|^2$ gives
\begin{equation}
 |a(t)|=\exp\!\left(-\frac12\int_0^t\kappa_A(u)\dd u\right)>0
 \quad(0\le t\le 2t_0).
 \label{eq:app-first-two-transits}
\end{equation}
For any bounded coupling, finite excitation therefore remains at the emitter when the earliest echo can arrive. In particular, any protocol whose emitter coupling vanishes after $\tau\le 2t_0$ retains $|a(T)|=|a(\tau)|>0$, excluding the entire horizontal band $\tau\le 2t_0$ in Fig.~\ref{fig:unified-regime-map} independently of $t_d$.

\emph{Latest depletion.} Because $\xi_{A,\mathrm{out}}=0$ almost everywhere on the final transit $[T-t_0,T]$, Eq.~\eqref{eq:app-signed-delay-line} sets $\xi_{A,\mathrm{in}}=-\lambda_A a$ and hence $\dd|a|^2/\dd t=+\kappa_A|a|^2$ almost everywhere on that interval. Integrating backward from the empty emitter $|a(T)|^2=0$ with bounded $\kappa_A$ shows that $a(t)=0$ throughout $[T-t_0,T]$, and in particular $a(T-t_0)=0$. Reconciling this with Eq.~\eqref{eq:app-first-two-transits} forces
\begin{equation*}
 T-t_0>2t_0,\qquad\text{hence}\qquad T>3t_0.
\end{equation*}
Neither time-dependent detunings nor complex coupling phases alter this population bound.

\subsection{What a finite peak coupling costs}

Approaching the $3t_0$ limit leaves only an echo-depletion window $\tau_{\mathrm{e}}=T-3t_0>0$ to remove the surviving population $|a(2t_0)|^2$. Suppose the emitter decay rate is bounded by $\kappa_A(t)\le\kappa_*$ (with no restriction yet on $\kappa_B$). Multiplying the emitter equation in Eq.~\eqref{eq:app-signed-delay-line} on $[2t_0,2t_0+\tau_{\mathrm{e}}]$ by the integrating factor $\exp\!\bigl(\int_{2t_0}^t[\ii\delta_A(u)+\tfrac12\kappa_A(u)]\dd u\bigr)$, integrating to $2t_0+\tau_{\mathrm{e}}=T-t_0$ where $a=0$, and applying Cauchy--Schwarz yields
\begin{equation}
 \begin{aligned}
  e^{-2\kappa_*t_0}&\le|a(2t_0)|^2\\
  &\le\bigl(e^{\kappa_*\tau_{\mathrm{e}}}-1\bigr)\int_{2t_0}^{2t_0+\tau_{\mathrm{e}}}|\xi_{A,\mathrm{in}}|^2\dd t\\
  &\le\bigl(e^{\kappa_*\tau_{\mathrm{e}}}-1\bigr)E_{\mathrm{return}},
 \end{aligned}
 \label{eq:app-peak-bound-chain}
\end{equation}
using $\xi_{A,\mathrm{in}}(t)=\xi_{B,\mathrm{out}}(t-t_0)$ in the final step. Substituting the resulting lower bound on $E_{\mathrm{return}}$ into Eq.~\eqref{eq:delay-line-area-bound} gives a peak-constrained channel-occupation bound for every $T>3t_0$:
\begin{equation}
 \mathcal A_{\mathrm{ch}}\ge t_0\!\left[1+\frac{2e^{-2\kappa_*t_0}}{e^{\kappa_*(T-3t_0)}-1}\right].
 \label{eq:peak-constrained-area-bound}
\end{equation}

When $0<\tau_{\mathrm{e}}\le 2t_0$, passivity of the receiver on $[t_0,t_0+\tau_{\mathrm{e}}]$ bounds the returning energy by the energy emitted during $[0,\tau_{\mathrm{e}}]$:
\begin{equation*}
 \begin{aligned}
  \int_{2t_0}^{2t_0+\tau_{\mathrm{e}}}|\xi_{A,\mathrm{in}}|^2\dd t
  &\le\int_0^{\tau_{\mathrm{e}}}|\xi_{A,\mathrm{out}}|^2\dd t\\
  &=1-|a(\tau_{\mathrm{e}})|^2\le 1-e^{-\kappa_*\tau_{\mathrm{e}}}.
 \end{aligned}
\end{equation*}
Inserting this into Eq.~\eqref{eq:app-peak-bound-chain} and taking square roots yields a necessary lower bound on the required echo margin $\tau_{\mathrm{e}}=T-3t_0$ under $\kappa_A\le\kappa_*$:
\begin{equation}
 2\sinh\!\left(\frac{\kappa_*\tau_{\mathrm{e}}}{2}\right)\ge e^{-\kappa_*t_0}.
 \label{eq:peak-constrained-speed-limit}
\end{equation}
Thus a fixed peak coupling rate enforces a positive time margin beyond $3t_0$; approaching $T\downarrow 3t_0$ necessarily demands increasing the peak drive. Note that Eqs.~\eqref{eq:peak-constrained-area-bound}--\eqref{eq:peak-constrained-speed-limit} constrain only the emitter rate $\kappa_A$, whereas the unidirectional infidelity floor in Appendix~\ref{app:pre-echo-floor} assumes both ports satisfy $\kappa_A,\kappa_B\le\kappa_*$.

\subsection{Approaching the causal limit with short pulses}
\label{app:short-window-branch}

We now show that both delay-line bounds $T>3t_0$ and $\mathcal A_{\mathrm{ch}}>t_0$ are simultaneously sharp via an explicit spectral-zero branch that also remains exact at every finite cutoff $K$. Given any $T>3t_0$, set $\mu=2t_0$, $w=(T-3t_0)/2>0$, $t_d=t_0+w$, and $\tau=2t_0+w$, and choose the symmetric unit-area envelope $\varphi_w(t)=630u^4(1-u)^4/w$ ($u=t/w\in[0,1]$). Denote its cumulative area by $\mathcal F_w(t)=\Phi(t/w)$, where $\Phi(x)=\int_0^x 630u^4(1-u)^4\dd u$ on $[0,1]$ (extended by $0$ for $x\le0$ and $1$ for $x\ge1$) satisfies $\Phi(1-x)=1-\Phi(x)$. The filtered sources $s_A=\zeta_{2t_0}*\varphi_w$ and $s_B(t)=s_A(t-t_d)=s_A(T-t)$ then take the closed form
\begin{equation}
 s_A(t)=\frac{\mathcal F_w(t)-\mathcal F_w(t-2t_0)}{2t_0},\quad s_B(t)=s_A(t-t_d).
 \label{eq:app-short-branch-sources}
\end{equation}
Mode closure holds at every finite $K$ because $\widetilde\zeta_{2t_0}(m\Delta)=0$ ($m\ne0$) and $\widetilde s_B(0)=\widetilde s_A(0)=1$.

\emph{Positive response and normalization.} In the delay-line limit, inserting Eq.~\eqref{eq:app-short-branch-sources} into Eq.~\eqref{eq:infinite-independent-source-responses} telescopes every infinite echo sum directly:
\begin{equation*}
 \mathcal E_{A,\infty}(t)=\tfrac12\bigl[\mathcal F_w(t)+\mathcal F_w(t-2t_0)\bigr]-\mathcal F_w(t-\tau).
\end{equation*}
During emission ($0<t\le\tau$), $\mathcal F_w(t-\tau)=0$, so $\mathcal E_{A,\infty}(t)>0$ everywhere with exact terminal field $\mathcal E_{A,\infty}(\tau)=1$. Integrating $\mathcal P_{A,\infty}'(t)=-2s_A\mathcal E_{A,\infty}=-[\mathcal F_w(t)^2-\mathcal F_w(t-2t_0)^2]/(2t_0)$ from $t$ to $\tau$ yields
\begin{equation*}
 \mathcal P_{A,\infty}(t)=1-\frac{1}{2t_0}\int_{t-2t_0}^t\mathcal F_w(u)^2\dd u
 \qquad(0\le t\le\tau),
\end{equation*}
confirming $\mathcal P_{A,\infty}(0)=1$ and $\mathcal P_{A,\infty}(t)>0$ on $[0,\tau)$.

\emph{Full delay-line quadrant.} More generally, for any symmetric positive unit-area envelope $\varphi_w$ vanishing to order $p\ge 1$ at its endpoints, arbitrary $w>0$ ($\tau=2t_0+w>2t_0$), and arbitrary delay $t_d>t_0$, the same telescoping of Eq.~\eqref{eq:infinite-independent-source-responses} rearranges on $(0,\tau]$ into $\mathcal E_{A,\infty}(t)=t_0s_A(t)+\mathcal F_w(t-2t_0)-\mathcal F_w(t-t_d-t_0)$. Here $t_0s_A(t)>0$ on $(0,\tau)$ and vanishes at $\tau$, while the cumulative difference is nonnegative everywhere by monotonicity of $\mathcal F_w$ and positive at switch-off, $\mathcal E_{A,\infty}(\tau)=1-\mathcal F_w(w+t_0-t_d)>0$. Symmetric spectral-zero protocols therefore realize exact bounded, continuously switched transfer ($C^j$-smooth for $p>2j$, such as $C^1$ for the $p=4$ envelope above) across the entire open quadrant $t_d>t_0,\,\tau>2t_0$ in Fig.~\ref{fig:unified-regime-map}, with the short-window branch $t_d=t_0+w$ ($0<w<t_0$) forming the upper boundary of the finite-$K$ admissible strip below. Moreover, telescoping Eqs.~\eqref{eq:appendix-input-field-histories}--\eqref{eq:appendix-output-field-relations} across this entire quadrant gives $\xi_{B,\mathrm{out}}(t)=(\alpha/\sqrt{2t_0})[\mathcal F_w(t-t_0)-\mathcal F_w(t-t_d)]$; taking $t_d\to t_0^+$ at fixed $w>0$ therefore sends $E_{\mathrm{return}}\to 0^+$, $\mathcal A_{\mathrm{ch}}\to t_0^+$, and $\mathcal E_{A,\infty}(t)\to t_0 s_A(t)$ uniformly, recovering exact CZKM matching as the echo-free boundary limit while $\mathcal E_{A,\infty}(\tau)\to 0^+$ triggers the switch-off coupling divergence.

\emph{Smooth switch-off and receiver symmetry.} Since $s_A(\tau-\varepsilon)=O(\varepsilon^5)$ and $\mathcal E_{A,\infty}(\tau)=1$, Eq.~\eqref{eq:unified-generic-control-endpoint} yields $g_{A,\infty}(\tau-\varepsilon)=O(\varepsilon^2)$, so the zero-extended control is bounded and $C^1$. By symmetry of $\varphi_w$ ($\Phi(1-x)=1-\Phi(x)$), the same telescoping gives $\mathcal E_{B,\infty}(t)=\mathcal E_{A,\infty}(T-t)$ on $[t_d,T]$, whence $\mathcal P_{B,\infty}(t)=\mathcal P_{A,\infty}(T-t)$ and $g_{B,\infty}(t)=g_{A,\infty}(T-t)$.

\emph{Outgoing fields and exact overhead.} Specializing to the short-window branch ($\alpha=1$ and $t_d+t_0=\tau$) gives
\begin{equation*}
 \begin{aligned}
  \xi_{A,\mathrm{out}}(t)&=\frac{\mathcal F_w(t)-\mathcal F_w(t-\tau)}{\sqrt{2t_0}},\\
  \xi_{B,\mathrm{out}}(t)&=\frac{\mathcal F_w(t-t_0)-\mathcal F_w(t-t_d)}{\sqrt{2t_0}},
 \end{aligned}
\end{equation*}
both vanishing identically on $[T-t_0,T]$ and confirming exact transfer. Splitting the support $[t_0,t_0+2w]$ of $\xi_{B,\mathrm{out}}$ at $t_d=t_0+w$ and using symmetry yields $E_{\mathrm{return}}=(w/t_0)\int_0^1\Phi(x)^2\dd x$. With $2w=T-3t_0$, Eq.~\eqref{eq:delay-line-area-bound} gives the exact linear overhead
\begin{equation}
 \mathcal A_{\mathrm{ch}}-t_0=C_\varphi(T-3t_0),
 \label{eq:simultaneous-sharpness}
\end{equation}
where $C_\varphi=\int_0^1\Phi(x)^2\dd x=38251/92378\simeq0.4141$. Thus $T\downarrow 3t_0$ and $\mathcal A_{\mathrm{ch}}\downarrow t_0$ occur simultaneously. Physically, across the short-window regime $t_0<t_d<2t_0$ ($3t_0<T<5t_0$), $A$'s own reflected echo returns after $2t_0$ and sustains the terminal field $\mathcal E_{A,\infty}(\tau)=1$, whereas radiation generated by the receiver reaches $A$ only as emission ends ($t_d+t_0=\tau$). In this domain ($0<w\le t_0$), $g_{A,\infty}$ increases monotonically on $[0,2t_0]$ and attains its peak on $[2t_0,\tau]$, scaling as $g_{\max}/\Delta\simeq0.541371\sqrt{t_0/(T-3t_0)}$.

\emph{Finite-cutoff admissibility.} The same source pair remains exact at every finite cutoff $K$ across the entire strip $t_d\in[t_0+w,2t_0]$ ($2t_0<\tau\le t_d+t_0$, bounded above by the short-window branch $t_d=t_0+w$). With $\psi_w=\varphi_w$, Eq.~\eqref{eq:unified-response-comparison} reads $\mathcal E_{A,K}(t)=\int_0^w[U_K(t-s)-P_K(t-t_d-s)]\varphi_w(s)\dd s$. Setting $v=t-t_d-s$, the kernel is simply $U_K(t-s)\ge0$ when $v<0$ (positive for $s<t$). For $v\ge0$, emission times $t\le\tau\le t_d+t_0$ ensure $0\le v\le t_0$, and Eq.~\eqref{eq:unified-rectangle-identities} yields
\begin{equation*}
 \begin{aligned}
  U_K(t_d+v)-P_K(v)
  &=\frac12+U_K(t_0-v)\\
  &\quad-U_K\!\bigl(\max(0,2t_0-t_d-v)\bigr).
 \end{aligned}
\end{equation*}
Because $U_0$ is monotone on $[0,t_0]$ and the alternating half-waves of $U_K'$ ($K\ge1$) have decreasing weights, any drop $U_K(u_1)-U_K(u_2)$ ($0\le u_1<u_2\le t_0$) is bounded by the first negative half-wave, $\tfrac12\int_\pi^{2\pi}|\sin z|\,\dd z/z\le1/\pi$. Since $2t_0-t_d-v<t_0-v\le t_0$ for $t_d>t_0$, $U_K(t_d+v)-P_K(v)\ge\tfrac12-1/\pi>0$ for all $0\le v\le t_0$. Consequently $\mathcal E_{A,K}(t)>0$ on $(0,\tau]$, with the uniform terminal bound $\mathcal E_{A,K}(\tau)=\int_0^w[1-P_K(\tau-t_d-s)]\varphi_w(s)\dd s\ge\tfrac12$ (since $\tau-s\ge2t_0$ gives $U_K(\tau-s)=1$ and $\tau-t_d-s\le t_0$ gives $P_K\le\tfrac12$), guaranteeing exact bounded $C^1$-switched controls at every finite $K$.

\begin{table}[tbp]
 \caption{Normalized peak coupling $g_{\max}/\Delta$ and time-integrated channel occupation $\mathcal A_{\mathrm{ch}}/t_0$ along the short-window spectral-zero branch as $T$ approaches the $3t_0$ delay-line limit. Direct numerical integration at $K=6$ confirms residual infidelities below $10^{-12}$ for every entry. At $T=3.125t_0$, $\mathcal A_{\mathrm{ch},6}<t_0$ illustrates that the delay-line lower bound $\mathcal A_{\mathrm{ch}}>t_0$ does not constrain finite-$K$ truncations, which lack a strict causal light cone.}
 \label{tab:short-window-speed-limit}
 \begingroup
 \small
 \begin{ruledtabular}
 \begin{tabular}{lrrrrr}
 $T/t_0$ & $5$ & $4$ & $3.5$ & $3.25$ & $3.125$\\
 \hline
 $g_{\max}/\Delta$ ($K=6$) & $0.375$ & $0.514$ & $0.701$ & $0.937$ & $1.454$\\
 $g_{\max}/\Delta$ ($K\to\infty$) & $0.383$ & $0.541$ & $0.766$ & $1.083$ & $1.531$\\
 $\mathcal A_{\mathrm{ch},6}/t_0$ & $1.801$ & $1.385$ & $1.174$ & $1.051$ & $0.994$\\
 $\mathcal A_{\mathrm{ch},\infty}/t_0$ & $1.828$ & $1.414$ & $1.207$ & $1.104$ & $1.052$\\
 \end{tabular}
 \end{ruledtabular}
 \endgroup
\end{table}

Table~\ref{tab:short-window-speed-limit} [plotted in Fig.~\ref{fig:causal-spacetime-limit}(b)] illustrates the simultaneous approach $T\downarrow3t_0$ and $\mathcal A_{\mathrm{ch},\infty}\downarrow t_0$ alongside the growing peak drive required by Eq.~\eqref{eq:peak-constrained-speed-limit}. Two scope distinctions apply: first, the tabulated peak drives belong to this chosen symmetric family and need not be globally minimal over all exact protocols at fixed $T$; second, any finite-$K$ truncation lacks a strict light cone, so $T>3t_0$ and $\mathcal A_{\mathrm{ch}}>t_0$ are delay-line bounds rather than finite-$K$ constraints (as seen in $\mathcal A_{\mathrm{ch},6}<t_0$ at $T=3.125t_0$), even though the short-window construction itself remains exact for every finite $K$.

\subsection{Universal infidelity floor without returning echoes}
\label{app:pre-echo-floor}

How large is the transfer error when no echo can assist emitter depletion? Consider either a unidirectional link ($\xi_{A,\mathrm{in}}\equiv0$) of total duration $T=\tau+t_0$, or the closed delay line~\eqref{eq:app-signed-delay-line} with $t_0<T\le3t_0$ (where $\tau=T-t_0\le2t_0$, so any reflected field reaches $A$ too late to arrive at $B$ by $T$). Assume arbitrary bounded complex couplings satisfying $\kappa_A,\kappa_B\le\kappa_*$ at both ports and arbitrary real detunings $\delta_A(t),\delta_B(t)$, and set $\Lambda=e^{-\kappa_*\tau/2}$.

\emph{Universal lower bound.} Split the emission window $[0,\tau]$ at its midpoint $\tau/2$, let $\mathcal W_1=1-|a(\tau/2)|^2=\int_0^{\tau/2}|\xi_{A,\mathrm{out}}|^2\dd t$ be the energy emitted in the first half, and set $t_{\mathrm m}=t_0+\tau/2$. Integrating the receiver equation from $b(t_0)=0$ over $[t_0,t_{\mathrm m}]$ and applying Cauchy--Schwarz bounds the absorbed midpoint population by
\begin{equation*}
 |b(t_{\mathrm m})|^2
 \le\bigl(1-e^{-\int_{t_0}^{t_{\mathrm m}}\kappa_B\dd u}\bigr)\mathcal W_1
 \le(1-\Lambda)\mathcal W_1.
\end{equation*}
Over the second half $[\tau/2,\tau]$, free decay leaves $|a(\tau)|^2\ge\Lambda(1-\mathcal W_1)$, so the remaining emitted energy satisfies $\mathcal W_2=|a(\tau/2)|^2-|a(\tau)|^2\le(1-\Lambda)(1-\mathcal W_1)$. Energy balance at node $B$ over $[t_{\mathrm m},T]$ then gives
\begin{equation*}
 \begin{aligned}
  P_B(T)&=|b(t_{\mathrm m})|^2+\mathcal W_2-\int_{t_{\mathrm m}}^T|\xi_{B,\mathrm{out}}(t)|^2\dd t\\
  &\le(1-\Lambda)\mathcal W_1+(1-\Lambda)(1-\mathcal W_1)=1-\Lambda,
 \end{aligned}
\end{equation*}
proving the universal infidelity floor $1-P_B(T)\ge e^{-\kappa_*(T-t_0)/2}$. Under uniform zero-temperature channel decay $\kappa_{\mathrm{ch}}$ with negligible node loss ($\gamma_{\mathrm{n}}=0$), one-way propagation attenuates the field arriving at the receiver to $\xi_{B,\mathrm{in}}(t)=e^{-\kappa_{\mathrm{ch}}t_0/2}\xi_{A,\mathrm{out}}(t-t_0)$, scaling both $\mathcal W_1$ and $\mathcal W_2$ entering node $B$ by $e^{-\kappa_{\mathrm{ch}}t_0}$. Repeating the two lines above directly yields the dissipative unidirectional lower bound $1-P_B^{\mathrm{uni}}(T)\ge 1-e^{-\kappa_{\mathrm{ch}}t_0}\bigl[1-e^{-\kappa_*(T-t_0)/2}\bigr]$ plotted in Fig.~\ref{fig:chapter4-loss-crossover}.

\emph{Asymptotic tightness and benchmark.} This bound is saturated to leading order by the truncated symmetric double-exponential pulse~\cite{Cirac1997,Korotkov2011,Wenner2014}, $\kappa_A(t)=\kappa_*/[2e^{\kappa_*(\tau/2-t)}-1]$ on $[0,\tau/2]$ and $\kappa_A(t)=\kappa_*$ on $[\tau/2,\tau]$ with $\kappa_B(t)=\kappa_A(T-t)$ on $[t_0,T]$. Direct integration yields $\xi_{A,\mathrm{out}}(t)=\sqrt{\kappa_*/(2-\Lambda)}\,e^{-\kappa_*|t-\tau/2|/2}$ and $b(T)=-2(1-\Lambda)/(2-\Lambda)$, giving infidelity
\begin{equation*}
 1-P_B(T)=\frac{\Lambda(4-3\Lambda)}{(2-\Lambda)^2}=\Lambda\bigl[1+O(\Lambda)\bigr]
\end{equation*}
with $\mathcal A_{\mathrm{ch}}\approx t_0$. At the peak coupling $g_{\max}/\Delta\simeq0.541$ ($\kappa_*t_0\simeq5.78$) of Table~\ref{tab:short-window-speed-limit}, any unidirectional or pre-echo transfer with $t_0<T\le 3t_0$ remains trapped above an error floor of $3.1\times10^{-3}$ (and even at $T=4t_0$, unidirectional transfer faces a floor of $1.7\times10^{-4}$), whereas Table~\ref{tab:short-window-speed-limit} provides an exact echo protocol lasting $T=4t_0$ at this same peak coupling.

\section{Bounded controls for the two transfer protocols}
\label{app:unified-response-positivity}

Closing every channel mode ensures that the link is empty at the end of the protocol, but it does not by itself guarantee that the emitter can be depleted with a finite coupling. This appendix proves that both protocol families of Sec.~\ref{sec:perfect-conditions} maintain a positive emitter response $\mathcal E_{A,K}(t)>0$ throughout emission, and in particular a nonzero field at switch-off, at every finite cutoff $K$ (summarized in Table~\ref{tab:mode-closure-conditions}). We then determine how the controls vanish at the endpoints, prove uniform $O(K^{-1})$ waveform convergence as $K\to\infty$, and establish the joint dark-state limit.

\begin{table*}[t]
 \caption{Sufficient conditions for zero final channel occupation and a positive emitter response at any finite cutoff $K$.
 Envelopes are continuous, nonnegative, supported on $[0,w]$ ($w>0$), and positive on $(0,w)$.
 The last column lists additional endpoint conditions for $C^j$-smooth switching of the zero-extended controls, assuming $C^j$ zero-extended envelopes with termwise-differentiable endpoint expansions through order $j$ (Appendix~\ref{app:response-endpoints}), where $p_{\mathrm{on}}$ and $p_{\mathrm{off}}$ are the envelope vanishing orders at onset and switch-off ($p_{\mathrm{on}}=p_{\mathrm{off}}=p$ for symmetric envelopes).}
 \label{tab:mode-closure-conditions}
 \begin{ruledtabular}
 \begin{tabular}{llll}
 Construction & Envelope condition & Filtering and delay & $C^j$ switching\\
 \hline
 Integer delay & Symmetric & $\mu\ge2t_0,\quad t_d=(2\ell+1)t_0\ge w+t_0,\quad \ell\ge1$ & $p>2j$\\
 Spectral zeros & Eq.~\eqref{eq:general-envelope-conditions} & $\mu=2t_0,\quad t_d\ge2t_0+\sigma_\varphi$ & $p_{\mathrm{on}}+1>j,\quad p_{\mathrm{off}}>2j$\\
 Spectral zeros (short-delay) & Symmetric & $\mu=2t_0,\quad t_0+w\le t_d\le 2t_0$ (App.~\ref{app:short-window-branch}) & $p>2j$\\
 \end{tabular}
 \end{ruledtabular}
\end{table*}

\subsection{Bounds on causal rectangular responses}
\label{app:rectangular-response-bounds}

To test when the emitter population decreases without premature zeros, we decompose the net field acting on node $A$ into same-port emission and opposite-port absorption contributions. Summing Eq.~\eqref{eq:core-response} over $m=-K,\ldots,K$ gives
\begin{equation}
 \mathcal E_{A,K}=D_K^+*s_A-D_K^-*s_B,
 \label{eq:unified-mode-to-response}
\end{equation}
with causal port kernels (vanishing for $u<0$)
\begin{equation}
 \begin{aligned}
  D_K^+(u)&=\sum_{m=-K}^K e^{-\ii m\Delta u},\\
  D_K^-(u)&=\sum_{m=-K}^K(-1)^m e^{-\ii m\Delta u}.
 \end{aligned}
 \label{eq:unified-port-kernels}
\end{equation}
Pairing $\pm m$ shows that both kernels are real, and the parity factor $(-1)^m=e^{-\ii m\Delta t_0}$ shifts the same-port kernel by one transit time: $D_K^-(u)=D_K^+(u+t_0)$ for $u\ge0$.

Inserting the filtered sources~\eqref{eq:unified-filtered-source-pair}, with $s_B(t)=(\zeta_\mu*\psi_w)(t-t_d)$ and reflected envelope $\psi_w(t)=\varphi_w(w-t)$, and grouping the rectangular window $\zeta_\mu$ with each kernel yields
\begin{equation}
 \begin{aligned}
  \mathcal E_{A,K}(t)&=\mathcal E_{\mathrm{em},K}(t)-\mathcal E_{\mathrm{abs},K}(t)\\
  &=(U_{K,\mu}*\varphi_w)(t)-(P_{K,\mu}*\psi_w)(t-t_d),
 \end{aligned}
 \label{eq:unified-response-comparison}
\end{equation}
where the rectangular port responses are
\begin{equation}
 U_{K,\mu}=D_K^+*\zeta_\mu,\qquad P_{K,\mu}=D_K^-*\zeta_\mu.
 \label{eq:unified-rectangular-responses}
\end{equation}

\begin{figure}[tbp]
 \centering
 \includegraphics[width=\columnwidth]{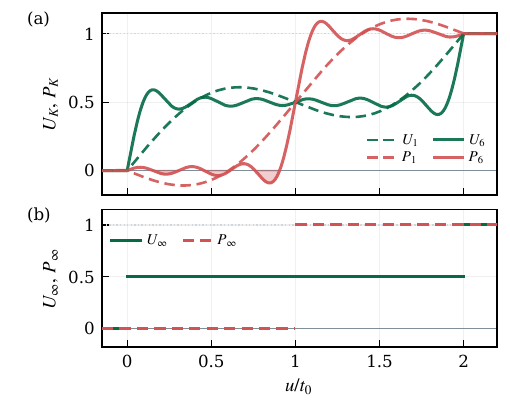}
 \caption{Same-port ($U_K$, green) and opposite-port ($P_K$, red) rectangular responses from Eq.~\eqref{eq:rectangular-responses-explicit} for $\mu=2t_0$. (a) Finite-cutoff responses for $K=1$ (dashed) and $K=6$ (solid). Red shading highlights $P_6<0$; the minima are $P_1(t_0/3)\simeq-0.109$ and $P_6(11t_0/13)\simeq-0.0905$. (b) Infinite-mode limits $U_\infty$ (green solid) and $P_\infty$ (red dashed), with line segments showing the one-sided limits at each jump. At the jump discontinuities, the pointwise values are $U_\infty(0)=0$, $U_\infty(2t_0)=1$, and $P_\infty(t_0)=1/2$.}
 \label{fig:rectangular-port-responses}
\end{figure}

\emph{Round-trip filter ($\mu=2t_0$).} Writing $U_K=U_{K,2t_0}$ and $P_K=P_{K,2t_0}$, direct integration over $0\le u\le 2t_0$ gives
\begin{equation}
 \begin{aligned}
  U_K(u)&=\frac{1}{2t_0}\int_0^u D_K^+(v)\dd v\\
  &=\frac{u}{2t_0}+\sum_{m=1}^K\frac{\sin(m\Delta u)}{m\pi},\\
  P_K(u)&=\frac{1}{2t_0}\int_0^u D_K^-(v)\dd v\\
  &=\frac{u}{2t_0}+\sum_{m=1}^K\frac{(-1)^m\sin(m\Delta u)}{m\pi}.
 \end{aligned}
 \label{eq:rectangular-responses-explicit}
\end{equation}
Both vanish for $u\le0$ and equal unity for $u\ge2t_0$, where the window spans a full period of every off-resonant mode. On $0<u\le t_0$, $U_0(u)=u/(2t_0)$, while for $K\ge1$ the Dirichlet derivative $U_K'(u)=\sin[(K+\tfrac12)\Delta u]/[2t_0\sin(\Delta u/2)]$ consists of alternating half-waves of decreasing weight. Each positive half-wave therefore outweighs the following negative one, ensuring $U_K(u)>0$, while the first peak is largest and bounded via $\sin(\Delta u/2)\ge u/t_0$ by $\tfrac12\int_0^\pi(\sin z/z)\dd z\simeq0.926<1$. Reflection about $t_0$ in Eq.~\eqref{eq:rectangular-responses-explicit} extends these bounds across $(0,2t_0)$ and links $P_K$ to $U_K$:
\begin{equation}
 \begin{gathered}
  U_K(u)=P_K(u)=0\quad(u\le0),\\
  U_K(u)=P_K(u)=1\quad(u\ge2t_0),\\
  0<U_K(u)<1\quad(0<u<2t_0),\\
  U_K(2t_0-u)=1-U_K(u),\\
  P_K(2t_0-u)=1-P_K(u),\\
  P_K(t_0\pm\varepsilon)=\tfrac12\pm U_K(\varepsilon)\quad(0\le\varepsilon\le t_0).
 \end{gathered}
 \label{eq:unified-rectangle-identities}
\end{equation}
As shown in Fig.~\ref{fig:rectangular-port-responses}, finite-$K$ Gibbs oscillations create negative lobes in $P_K$ before $t_0$ whenever $U_K(t_0-u)>1/2$, so positivity of the net emitter response cannot be assumed by pointwise comparison alone.

\emph{Wider filters ($\mu\ge2t_0$) and nonoverlapping pulses.} By Eq.~\eqref{eq:unified-rectangular-responses}, $\mu U_{K,\mu}(u)$ is the difference of integrals of $D_K^+$ up to $u$ and $\max(0,u-\mu)$. Writing $u=2nt_0+u_0$ and $\max(0,u-\mu)=2jt_0+u_1$ ($0\le u_0,u_1<2t_0$) gives $U_{K,\mu}(u)=(2t_0/\mu)[n-j+U_K(u_0)-U_K(u_1)]$. Since $j=u_1=0$ for $0<u\le\mu$ and $n-j\ge1$ for $u>\mu$ (because $\mu\ge2t_0$), Eq.~\eqref{eq:unified-rectangle-identities} yields
\begin{equation}
 U_{K,\mu}(u)>0\qquad(u>0,\ \mu\ge2t_0).
 \label{eq:route-one-box-response-positivity}
\end{equation}
Whenever emission and absorption do not overlap ($t_d\ge\tau$), causality removes the absorption term in Eq.~\eqref{eq:unified-response-comparison} during emission, so Eq.~\eqref{eq:route-one-box-response-positivity} immediately guarantees $\mathcal E_{A,K}(t)>0$ on $(0,\tau]$. Overlapping protocols ($t_d<\tau$) require balancing the two terms, which we analyze next for each route.

\subsection{Integer-delay positivity}
\label{app:integer-delay-positivity}

For a delayed symmetric source $s_B(t)=s_A(t-t_d)$ at phase-matched delay $t_d=(2\ell+1)t_0$ ($\ell\ge1$), Eq.~\eqref{eq:unified-port-kernels} gives $D_K^-(u-t_d)=D_K^+(u)$ for $u\ge t_d$. Absorption therefore cancels the emitter kernel at all lags $u\ge t_d$, truncating Eq.~\eqref{eq:unified-mode-to-response} to
\begin{equation}
 \mathcal E_{A,K}(t)=\int_0^{\min(t,t_d)}D_K^+(u)s_A(t-u)\dd u.
 \label{eq:integer-delay-truncated-response}
\end{equation}
For $0<t\le t_d$, this reduces to $(U_{K,\mu}*\varphi_w)(t)>0$ by Eq.~\eqref{eq:route-one-box-response-positivity} whenever $\mu\ge2t_0$.

For overlapping emission times $t_d<t\le\tau$ under $t_d\ge w+t_0$, inserting $s_A=\zeta_\mu*\varphi_w$ into Eq.~\eqref{eq:integer-delay-truncated-response} and exchanging the integrals gives
\begin{equation*}
 \mathcal E_{A,K}(t)=\frac{1}{\mu}\int_0^w\varphi_w(s)
 \left[\int_{\max(0,t-s-\mu)}^{\min(t_d,t-s)}D_K^+(u)\dd u\right]\dd s.
\end{equation*}
When $t-s\le t_d$, the inner integral equals $\mu U_{K,\mu}(t-s)>0$. When $t-s>t_d$, the lower limit satisfies $a_s=\max(0,t-s-\mu)\le w\le t_d-t_0$, so the integration interval contains the full half-period $[t_d-t_0,t_d]$:
\begin{equation*}
 \int_{a_s}^{t_d}D_K^+(u)\dd u
 =\int_{a_s}^{t_d-t_0}D_K^+(u)\dd u
 +\int_{2\ell t_0}^{(2\ell+1)t_0}D_K^+(u)\dd u.
\end{equation*}
Over the second interval, every cosine mode $m\ge1$ integrates to zero, leaving the central-mode contribution $t_0$. In the first integral, reversing $u\mapsto t_d-t_0-u$ uses periodicity $D_K^+(2\ell t_0-u)=D_K^+(u)$ to rewrite it as $\mu U_{K,\mu}(t_d-t_0-a_s)\ge0$ (since $0\le t_d-t_0-a_s<\mu$). Every inner integral is therefore positive, giving $\mathcal E_{A,K}(t)>0$ on $(0,\tau]$ for every finite $K$.

\subsection{Delay offsets for spectral-zero positivity}
\label{app:spectral-zero-proof}

We now set $\mu=2t_0$, which places spectral zeros at all nonzero modal frequencies $m\Delta$ ($m\ne0$) for both $s_A$ and its time-reversed partner $s_B$, while preserving equal zero-frequency areas $\widetilde s_A(0)=\widetilde s_B(0)=S$. To establish $\mathcal E_{A,K}(t)>0$ on $(0,\tau]$ for overlapping pulses ($t_d<\tau$), we separate the long-lag unit-response areas from the finite-window Gibbs corrections.

\subsubsection{General envelope and delay conditions}
\label{app:general-spectral-positivity}

For a continuous envelope $\varphi_w$ supported on $[0,w]$ and positive on $(0,w)$, let $\mathcal F_w(x)=\int_{-\infty}^x\varphi_w(v)\dd v$ and $S=\mathcal F_w(w)>0$. Suppose an offset $\sigma_\varphi\ge0$ satisfies
\begin{equation}
 \begin{gathered}
  \mathcal F_w(x)+\mathcal F_w(w+\sigma_\varphi-x)\ge S\qquad(0\le x\le w),\\
  \frac{\varphi_w(x)}{(x-\sigma_\varphi)^2}\quad\text{is nonincreasing for }x>\sigma_\varphi.
 \end{gathered}
 \label{eq:general-envelope-conditions}
\end{equation}
(Setting $\sigma_\varphi=w$ always satisfies Eq.~\eqref{eq:general-envelope-conditions} and recovers the nonoverlapping bound $t_d\ge\tau$.)

\begin{figure}[tbp]
 \centering
 \includegraphics[width=\columnwidth]{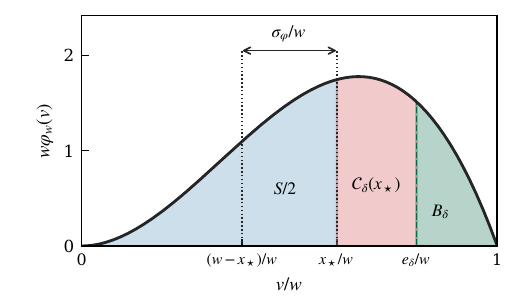}
 \caption{Delay threshold for the asymmetric envelope $w\varphi_w(v)=12(v/w)^2(1-v/w)$ on $[0,w]$, illustrated at $\delta/w=0.42$. At its median $x_\star$, the blue region $[0,x_\star]$ has area $S/2$, and a shift $\sigma_\varphi=2x_\star-w$ moves the tail boundary from $w-x_\star$ to $x_\star$ so that both halves equal $S/2$. For $\delta>\sigma_\varphi$, the boundary shifts right to $e_\delta=w+\delta-x_\star$ (dashed green line); the remaining green tail $B_\delta$ is smaller than $S/2$, yielding a positive red excess $\mathcal C_\delta(x_\star)=S/2-B_\delta>0$.}
 \label{fig:spectral-envelope-area-balance}
\end{figure}

\emph{Positive decomposition of the emitter field.} On $0\le t\le\tau$, set $\delta=t_d-\mu$ and $e=w+\delta-(t-\mu)=w+t_d-t$. Because $U_K(s)=P_K(s)=1$ for $s\ge\mu$, splitting the emission convolution in Eq.~\eqref{eq:unified-response-comparison} at $s=\mu$ gives $(U_K*\varphi_w)(t)=\mathcal F_w(t-\mu)+\int_0^\mu U_K(s)\varphi_w(t-s)\dd s$, while subtracting $1-P_K(s)$ from the unit response in the absorption convolution yields $(P_K*\psi_w)(t-t_d)=S-\mathcal F_w(e)-\mathcal R_K(e)$, with the window correction $\mathcal R_K(e)=\int_0^\mu[1-P_K(s)]\varphi_w(e+s)\dd s$. Defining the cumulative area balance
\begin{equation}
 \mathcal C_\delta(x)=\mathcal F_w(x)+\mathcal F_w(w+\delta-x)-S,
 \label{eq:general-cumulative-balance}
\end{equation}
the net emitter response separates into three pieces:
\begin{equation}
 \begin{aligned}
  \mathcal E_{A,K}(t)&=\mathcal C_\delta(t-\mu)+\mathcal R_K(e)\\
  &\quad+\int_0^\mu U_K(s)\varphi_w(t-s)\dd s.
 \end{aligned}
 \label{eq:general-positive-decomposition}
\end{equation}
As illustrated in Fig.~\ref{fig:spectral-envelope-area-balance}, taking $t_d\ge\mu+\sigma_\varphi$ gives $e\ge\delta\ge\sigma_\varphi$, so the first condition of Eq.~\eqref{eq:general-envelope-conditions} and monotonicity of $\mathcal F_w$ guarantee $\mathcal C_\delta(t-\mu)\ge0$ for all $t\le\tau$.

\emph{Positivity of the absorption correction.} Setting $s=t_0y$, introduce the dimensionless weighted primitive
\begin{equation}
 Q_K(x)=\int_0^x y^2\bigl[1-P_K(t_0y)\bigr]\dd y\qquad(0\le x\le2).
 \label{eq:reception-primitive-explicit}
\end{equation}
Because $1-P_K(t_0y)\ge1/2$ on $[0,1]$ [Eq.~\eqref{eq:unified-rectangle-identities}], $Q_K(x)\ge x^3/6>0$ for $0<x\le1$ at every $K$; for $K=0$, the integrand $y^2(1-y/2)$ is positive on $(0,2)$. For $K=1$ on $1\le x<2$, the sign of $Q_1'(x)$ matches $\tfrac12-\sin(\pi z)/(\pi z)$ ($z=2-x$), which changes sign once from positive to negative, so its minimum lies at an endpoint where $Q_1(1)\ge1/6$ and $Q_1(2)=2/3-4/\pi^2>0$.

\begin{figure}[tbp]
 \centering
 \includegraphics[width=\columnwidth]{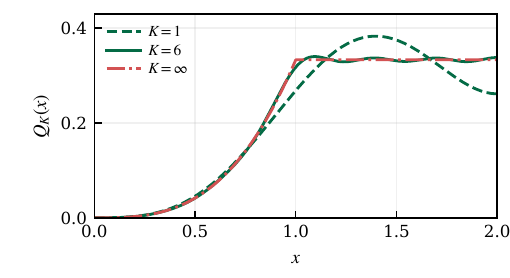}
 \caption{Weighted absorption primitive $Q_K(x)$ from Eq.~\eqref{eq:reception-primitive-explicit} for $K=1$ (green dashed), $K=6$ (green solid), and the infinite-mode limit $Q_\infty(x)=[\min(x,1)]^3/3$ (red dash-dotted).}
 \label{fig:spectral-reception-primitive}
\end{figure}

For $K\ge2$ and $1\le x\le2$, Eq.~\eqref{eq:rectangular-responses-explicit} gives the infinite-mode limit $Q_\infty(x)=\tfrac13[\min(x,1)]^3=\tfrac13$ via bounded convergence, with truncation remainder $Q_K(x)-\tfrac13=\sum_{m=K+1}^\infty\frac{(-1)^m}{m\pi}\int_0^x y^2\sin(m\pi y)\dd y$. A single integration by parts yields $\bigl|\int_0^x y^2\sin(m\pi y)\dd y\bigr|\le 2x^2/(m\pi)\le 8/(m\pi)$, whence
\begin{equation*}
 \left|Q_K(x)-\frac13\right|
 \le\frac{8}{\pi^2}\sum_{m=3}^\infty\frac1{m^2}
 =\frac43-\frac{10}{\pi^2}<\frac13.
\end{equation*}
Hence $Q_K(x)>0$ on $(0,2]$ for every finite $K$ (Fig.~\ref{fig:spectral-reception-primitive}).

Now define the shifted envelope weight $W_e(x)=\varphi_w(e+t_0x)/x^2$ ($x>0$). For $e\ge\sigma_\varphi$, writing $W_e(x)=\bigl[\varphi_w(e+t_0x)/(e+t_0x-\sigma_\varphi)^2\bigr]\bigl[t_0+(e-\sigma_\varphi)/x\bigr]^2$ shows via Eq.~\eqref{eq:general-envelope-conditions} that $W_e(x)$ is nonnegative and nonincreasing. Integrating by parts on $[\epsilon_0,2]$ and letting $\epsilon_0\downarrow0$ (using $Q_K(\epsilon_0)=O(\epsilon_0^3)$ and $W_e(\epsilon_0)=O(\epsilon_0^{-2})$) gives
\begin{equation*}
 \frac{\mathcal R_K(e)}{t_0}
 =Q_K(2)W_e(2)+\int_0^2 Q_K(x)\dd\bigl[-W_e(x)\bigr]\ge0,
\end{equation*}
with strict inequality whenever $e<w$ (since $W_e(x_0)>0$ for some $x_0\in(0,2)$).

In Eq.~\eqref{eq:general-positive-decomposition}, all three terms are therefore nonnegative. For $0<t<\tau$, the emission integral is positive on $\max(0,t-w)<s<\min(\mu,t)$. At switch-off ($t=\tau$), $e=\delta$ gives $\mathcal E_{A,K}(\tau)=\mathcal F_w(\delta)+\mathcal R_K(\delta)$, which is positive both for $\delta<w$ (via $\mathcal R_K(\delta)>0$) and for $\delta\ge w$ (where $\mathcal F_w(\delta)=S>0$). Thus $\mathcal E_{A,K}(t)>0$ on $(0,\tau]$ for every finite $K$.

\subsubsection{Polynomial mother envelopes and delay offsets}
\label{app:mother-envelope-offsets}

Factor the tilted polynomial envelope~\eqref{eq:illustrated-tilt-family} ($u=t/w\in[0,1]$, $\rho\ge2$, $\gamma\ge0$, $\beta>0$) as $[u^\rho(1-u)^\rho/w]\,[(1-u)/(1-u+\beta)]^\gamma$. Because the rational tilt is nonincreasing, $\varphi_w(t)\ge\varphi_w(w-t)$ on the first half, giving $\mathcal C_{\sigma_\varphi}\ge\mathcal C_0\ge0$ for any $\sigma_\varphi\ge0$. Checking monotonicity of the symmetric factor's shifted weight in Eq.~\eqref{eq:general-envelope-conditions} requires $\sigma_\varphi/w\ge\sup_{0<u<1/2}\bigl\{u-2u(1-u)/[\rho(1-2u)]\bigr\}$, which vanishes at $\rho=2$ and attains its maximum at $1-2u=1/\sqrt{\rho-1}$ for $\rho>2$. This yields the sufficient offset and delay threshold
\begin{equation}
 \begin{gathered}
  \sigma_\varphi=\lambda_\rho w,\qquad t_d\ge2t_0+\lambda_\rho w,
 \end{gathered}
 \label{eq:polynomial-offset-maximization}
\end{equation}
with $\lambda_\rho=\frac12-\frac{\sqrt{\rho-1}}{\rho}$.

\subsection{Smooth switching from endpoint scaling}
\label{app:response-endpoints}

The positive terminal field $\mathcal E_{A,K}(\tau)>0$ governs how the reconstructed control approaches zero at switch-off. If a fixed effective source vanishes as $s_A(\tau-\varepsilon)=C\varepsilon^\nu[1+O(\varepsilon)]$ ($C>0$, $\nu>1$), integrating Eq.~\eqref{eq:core-tail} gives
\begin{equation}
 \begin{aligned}
  \mathcal P_{A,K}(\tau-\varepsilon)&=\frac{2C\mathcal E_{A,K}(\tau)}{\nu+1}\varepsilon^{\nu+1}[1+O(\varepsilon)],\\
  g_{A,K}(\tau-\varepsilon)&=\sqrt{\frac{(\nu+1)C}{2\mathcal E_{A,K}(\tau)}}\varepsilon^{(\nu-1)/2}[1+O(\varepsilon)].
 \end{aligned}
 \label{eq:unified-generic-control-endpoint}
\end{equation}
Because convolution with $\zeta_\mu$ raises the envelope vanishing orders $p_{\mathrm{on}}$ and $p_{\mathrm{off}}$ by one, $g_{A,K}$ inherits onset order $p_{\mathrm{on}}+1$ (since $\mathcal P_{A,K}(0)>0$) and switch-off order $p_{\mathrm{off}}/2$ by Eq.~\eqref{eq:unified-generic-control-endpoint}, with the reverse orders at the receiver. Assuming the zero-extended envelope is $C^j$ with termwise differentiable endpoint expansions, the zero-extended controls are $C^j$ whenever $p_{\mathrm{on}}+1>j$ and $p_{\mathrm{off}}>2j$ (reducing to $p>2j$ for a symmetric envelope of order $p$). The same conditions remain sufficient for fractional transfer.

For $s_A\in C^1([0,\tau])$ and $\mathcal P_{A,K}(t)>0$ on $[0,\tau)$, direct differentiation of $g_{A,K}=s_A/\sqrt{\mathcal P_{A,K}}$ yields the exact $C^1$ switching criterion
\begin{equation}
 \begin{gathered}
  s_A(0)=s_A'(0)=0,\qquad
  \lim_{t\uparrow\tau}\frac{s_A(t)}{\sqrt{\mathcal P_{A,K}(t)}}=0,\\
  \lim_{t\uparrow\tau}\frac{s_A'(t)\mathcal P_{A,K}(t)+s_A(t)^2\mathcal E_{A,K}(t)}{\mathcal P_{A,K}(t)^{3/2}}=0.
 \end{gathered}
 \label{eq:main-c1-criterion}
\end{equation}
For the asymmetric quadratic family [Eq.~\eqref{eq:illustrated-tilt-family} with $\rho=2$ and $\gamma>0$], the envelope orders are $2$ and $\gamma+2$, so at any finite cutoff the control switches on with order $3$ and off with order $(\gamma+2)/2$ ($\gamma>0$ suffices for $C^1$). In the separate single-mode reference using the unfiltered envelope itself as the source, $\mathcal E_0$ vanishes cubically at switch-off, making $\mathcal P_{A,0}$ vanish with order $\gamma+6$ and giving $g_{A,0}$ a switch-off exponent of $(\gamma-2)/2$: thus $g_{A,0}$ diverges for $0<\gamma<2$, approaches a nonzero constant at $\gamma=2$, and vanishes only for $\gamma>2$. Choosing integer $\gamma\ge5$ therefore ensures $C^1$ switching for both the filtered and unfiltered controls.

\subsection{Why the control stays bounded as more modes are included}
\label{app:cutoff-convergence}

At switch-off, the reconstructed control $g_{A,K}=s_A/\sqrt{\mathcal P_{A,K}}$ is a ratio of two vanishing quantities, so uniform convergence of the channel field alone does not guarantee convergence of the control unless the relative error of the denominator $\mathcal P_{A,K}$ stays controlled. Physically, both protocol families keep the infinite-mode terminal field $\mathcal E_{A,\infty}(\tau)$ positive, unlike the CZKM limit, where echo cancellation sets $\mathcal E_{A,\infty}=t_0s_A\to0$ and forces $g_{A,\infty}\propto(\tau-t)^{-1/2}$ to diverge. Below we formalize this mechanism using the source-weighted mean field over the pulse tail. Throughout this subsection, we fix the mode spacing $\Delta$ and an admissible source from Table~\ref{tab:mode-closure-conditions}, and suppress the delay subscript $t_d$ on $\mathcal E_{A,K}$, $\mathcal P_{A,K}$, and $g_{A,K}$.

\emph{Limiting fields and $O(K^{-1})$ field convergence.} In the infinite-mode limit, dominated convergence in Eq.~\eqref{eq:unified-response-comparison} with the limiting step responses of Fig.~\ref{fig:rectangular-port-responses}(b) yields the spectral-zero response
\begin{equation}
 \begin{aligned}
  \mathcal E_{A,\infty}(t)&=\frac{\mathcal F_w(t)+\mathcal F_w(t-\mu)}{2}\\
  &\quad+\mathcal F_w(w+t_d-t+t_0)-S,
 \end{aligned}
 \label{eq:cutoff-spectral-infinite-response}
\end{equation}
whereas for integer delays $t_d=(2\ell+1)t_0$, echo cancellation in Eq.~\eqref{eq:infinite-independent-source-responses} at lags $\ge 2(\ell+1)t_0$ leaves the local response plus the first $\ell$ echoes,
\begin{equation}
 \mathcal E_{A,\infty}(t)=t_0s_A(t)+2t_0\sum_{n=1}^{\ell}s_A(t-2nt_0).
 \label{eq:main-echo-response}
\end{equation}

Extend $s_A$ by zero outside $[0,\tau]$ and assume $s_A'$ is absolutely continuous with finite derivative norm
\begin{equation}
 M_s=2\max_t|s_A'(t)|+\int_{-\infty}^{\infty}|s_A''(t)|\dd t<\infty.
 \label{eq:cutoff-source-regularity}
\end{equation}
Pairing opposite modes $\pm m$ in Eq.~\eqref{eq:core-response} gives $\mathcal E_{A,K'}(t)-\mathcal E_{A,K}(t)=2\sum_{m=K+1}^{K'}\bigl(I_m[s_A](t)-(-1)^mI_m[s_B](t)\bigr)$ with $I_m[h](t)=\int_0^t h(u)\cos[m\Delta(t-u)]\dd u$. Integrating $I_m[h]$ twice by parts (the first boundary term vanishes since $h(0)=0$) bounds each mode pair by $4M_s/(m\Delta)^2$. Summing over $m>K$ via $\sum_{m=K+1}^\infty m^{-2}\le 1/K$ establishes uniform field convergence in both emission time $t\in[0,\tau]$ and allowed delay $t_d$:
\begin{equation}
 \|\mathcal E_{A,K}-\mathcal E_{A,\infty}\|_{\infty}\le\frac{4M_s}{\Delta^2K}.
 \label{eq:cutoff-uniform-response-error}
\end{equation}

\emph{Averaging over the pulse tail.} Let $G(t)=\int_t^\tau s_A(u)\dd u$ be the remaining source area. For $t<\tau$, Eq.~\eqref{eq:core-tail} defines the source-weighted mean field
\begin{equation*}
 \overline{\mathcal E}_K(t)=\frac{\mathcal P_{A,K}(t)}{2G(t)}
 =\frac{\int_t^\tau s_A(u)\mathcal E_{A,K}(u)\dd u}{\int_t^\tau s_A(u)\dd u},
\end{equation*}
which extends continuously to the terminal value $\overline{\mathcal E}_K(\tau)=\mathcal E_{A,K}(\tau)$ (and analogously for $\overline{\mathcal E}_\infty$). Because the averaging weights are nonnegative and integrate to unity, averaging cannot increase the uniform field error: $\|\overline{\mathcal E}_K-\overline{\mathcal E}_\infty\|_\infty\le 4M_s/(\Delta^2K)$.

The limiting field $\mathcal E_{A,\infty}$ is nonnegative on $[0,\tau]$ and positive at switch-off: Eq.~\eqref{eq:main-echo-response} gives $\mathcal E_{A,\infty}(\tau)\ge2t_0s_A(\tau-2t_0)>0$ for integer delays (from the first returning echo alone), while Eq.~\eqref{eq:cutoff-spectral-infinite-response} gives $\mathcal E_{A,\infty}(\tau)=\mathcal F_w(t_d-t_0)>0$ for spectral zeros (vanishing precisely at $t_d=t_0$). Hence $\overline{\mathcal E}_\infty(t)>0$ for every $t\in[0,\tau]$. Because all delays $t_d\ge\tau$ produce the same field during emission, the distinct delay values form either a finite set (integer delays) or a compact interval $[2t_0+\sigma_\varphi,\tau]$ (general spectral zeros), or $[t_0+w,\tau]$ for symmetric short-delay envelopes ($0<w\le t_0$, Appendix~\ref{app:short-window-branch}). Joint continuity on this compact domain yields a positive minimum $\inf_{t,t_d}\overline{\mathcal E}_\infty(t)>0$. Uniform convergence then gives a common positive lower bound on $\overline{\mathcal E}_K$ for all sufficiently large $K$, while the same compactness argument applies to each of the finitely many smaller cutoffs by finite-$K$ positivity.

\emph{From the mean field to the control.} Factorizing the reconstructed control as
\begin{equation*}
 g_{A,K}(t)=\frac{s_A(t)}{\sqrt{2G(t)}}\,\frac{1}{\sqrt{\overline{\mathcal E}_K(t)}}
\end{equation*}
separates pulse geometry from channel memory. Using only the slope bound $L=\max_t|s_A'(t)|\le M_s/2<\infty$ from Eq.~\eqref{eq:cutoff-source-regularity} together with $s_A(\tau)=0$, nonnegativity gives $s_A(u)\ge s_A(t)-L(u-t)$ on $[t,t+s_A(t)/L]\subseteq[t,\tau]$, whence the triangle-area lower bound $G(t)\ge s_A(t)^2/(2L)$ immediately implies $s_A(t)/\sqrt{2G(t)}\le\sqrt{L}$ uniformly on $[0,\tau)$ and independently of $K$ and $t_d$ (without requiring an explicit endpoint power law). Because $x\mapsto x^{-1/2}$ is globally Lipschitz away from zero, the uniform lower bound on $\overline{\mathcal E}_K$ yields both a uniform peak-coupling bound across all $K$ and allowed delays $t_d$, and uniform waveform convergence
\begin{equation}
 \|g_{A,K}-g_{A,\infty}\|_{\infty,[0,\tau]}=O(K^{-1}),
 \label{eq:cutoff-control-error}
\end{equation}
with the same estimate for $g_{B,K}(t)=g_{A,K}(T-t)$. For a fixed emission envelope and width $w$, these control bounds and convergence estimates are uniform in the mode cutoff $K$ and the corresponding admissible delays; the constants depend on $w$ and diverge as $w\downarrow0$ when approaching the causal limit $T\downarrow3t_0$ [Fig.~\ref{fig:causal-spacetime-limit}(b)].

\emph{Population error when applying $(g_{A,\infty},g_{B,\infty})$ at finite $K$.} Let $\ket{\psi_K(t)}$ be the exact trajectory under $H_K[g_{A,K},g_{B,K}]$ and $\ket{\psi_{\infty\to K}(t)}$ the trajectory generated by applying the fixed limiting waveforms $(g_{A,\infty},g_{B,\infty})$ to the same finite-$K$ Hamiltonian. Since each port coupling operator has norm $\bigl\|\sum_{m=-K}^K(\pm 1)^m\ket{C_m}\bra X+\mathrm{h.c.}\bigr\|_{\mathrm{op}}=\sqrt{2K+1}$, Duhamel's formula combined with Eq.~\eqref{eq:cutoff-control-error} gives
\begin{equation*}
 \begin{aligned}
  &\bigl\|\ket{\psi_K(T)}-\ket{\psi_{\infty\to K}(T)}\bigr\|\\
  &\quad\le\sqrt{2K+1}\bigl(\|g_{A,K}-g_{A,\infty}\|_1+\|g_{B,K}-g_{B,\infty}\|_1\bigr)\\
  &\quad=O(K^{-1/2}).
 \end{aligned}
\end{equation*}
Projecting onto the orthogonal complement of $\ket{\psi_K(T)}=-\ket B$ yields the population-transfer error bound
\begin{equation}
 \begin{aligned}
  1-P_{B,\infty\to K}(T)
  &=\bigl\|(I-\ket B\bra B)\ket{\psi_{\infty\to K}(T)}\bigr\|^2\\
  &\le\bigl\|\ket{\psi_{\infty\to K}(T)}-\ket{\psi_K(T)}\bigr\|^2\\
  &=O(K^{-1}).
 \end{aligned}
 \label{eq:duhamel-cutoff-population-bound}
\end{equation}
Thus the limiting infinite-mode waveforms can be applied directly to a finite-$K$ resonator with a population error vanishing at least as $O(K^{-1})$.

\emph{Unbounded peak growth of the one-transit sinusoidal reference.} To show that finite-$K$ boundedness alone does not imply a cutoff-independent coupling bound, consider the $T=6t_0$ reference of Fig.~\ref{fig:chapter4-waveform-convergence}(a), $s_A(t)=\sin(\nu_0\Delta t)$ on $[0,5t_0]$ ($\nu_0=1/5$) paired with $s_B(t)=s_A(t-t_0)$ ($t_d=t_0$). By Eq.~\eqref{eq:unified-port-kernels}, $D_K^-(u-t_0)=D_K^+(u)$ for $u\ge t_0$, so absorption cancels the emitter kernel at all lags $u\ge t_0$ and truncates the emitter field to $\mathcal E_{A,K}(t)=\int_0^{\min(t,t_0)}D_K^+(v)s_A(t-v)\dd v$. On $(0,t_0]$, integrating by parts with $U_K'(v)=D_K^+(v)/(2t_0)$ [Eq.~\eqref{eq:rectangular-responses-explicit}], $s_A(0)=0$, $s_A'>0$, and $U_K>0$ [Eq.~\eqref{eq:unified-rectangle-identities}] gives $\mathcal E_{A,K}(t)=2t_0\int_0^t U_K(v)s_A'(t-v)\dd v>0$, in particular $\mathcal E_{A,K}(t_0)>0$. On $[t_0,5t_0]$, trigonometric expansion gives $\mathcal E_{A,K}(t)=A_K\sin(\nu_0\Delta t)-B_K\cos(\nu_0\Delta t)$, where $A_K=\int_0^{t_0}D_K^+(v)\cos(\nu_0\Delta v)\dd v=\frac{\nu_0 t_0}{\pi}\sin(\nu_0\pi)\bigl[\nu_0^{-2}-2\sum_{m=1}^K(-1)^m/(m^2-\nu_0^2)\bigr]>0$ and $B_K=\mathcal E_{A,K}(5t_0)=\int_0^{t_0}D_K^+(v)\sin(\nu_0\Delta v)\dd v$. Subtracting the vanishing continuum sum $\mathcal E_{A,\infty}(5t_0)=t_0s_A(5t_0)=0$ leaves the positive tail
\begin{equation}
 B_K=\frac{2\nu_0 t_0}{\pi}\sum_{m=K+1}^{\infty}\frac{1-(-1)^m\cos(\nu_0\pi)}{m^2-\nu_0^2}>0.
 \label{eq:one-transit-sine-tail}
\end{equation}
Because $\nu_0\Delta t\in[\pi/5,\pi]$ spans less than $\pi$ and $\mathcal E_{A,K}$ is positive at both endpoints $t_0$ and $5t_0$, we have $\mathcal E_{A,K}(t)>0$ on $(0,5t_0]$ and hence $\mathcal P_{A,K}(t)>0$ on $[0,5t_0)$ for every $K\ge0$. Integrating $2s_A\mathcal E_{A,K}$ over $[5t_0-\varepsilon,5t_0]$ with $x=\nu_0\Delta\varepsilon\in(0,4\pi/5]$ gives $\mathcal P_{A,K}(5t_0-\varepsilon)=[A_K(2x-\sin2x)+2B_K\sin^2x]/(2\nu_0\Delta)$. Since $A_K>0$ and $(2x-\sin2x)/\sin^2x>0$ vanishes as $x\to0^+$, $g_{A,K}(t)$ stays below its switch-off limit $g_{A,K}(5t_0^-)=\sqrt{\nu_0\Delta/B_K}$ throughout $[t_0,5t_0)$; on $[0,t_0]$, $s_A(t)\le s_A(t_0)$ and $\mathcal P_{A,K}(t)\ge \mathcal P_{A,K}(t_0)$ imply $g_{A,K}(t)\le g_{A,K}(t_0)<g_{A,K}(5t_0^-)$. Thus exact transfer is realized by bounded controls at every finite $K$, with exact peak coupling
\begin{equation}
 \begin{aligned}
  \frac{g_{\max,K}}{\Delta}
  &=\left[2\sum_{m=K+1}^{\infty}\frac{1-(-1)^m\cos(\pi/5)}{m^2-1/25}\right]^{-1/2}\\
  &=\sqrt{\frac{K}{2}}\bigl[1+O(K^{-1})\bigr],
 \end{aligned}
 \label{eq:one-transit-sine-peak}
\end{equation}
which diverges as $K\to\infty$ despite boundedness at every finite cutoff.

\subsection{Joint dark-state limit}
\label{app:asymmetric-dark-limit}

How do the asymmetric spectral-zero protocols recover the STIRAP dark-state limit while suppressing transient channel occupation uniformly in $K$? Take the quadratic tilted envelope [Eq.~\eqref{eq:illustrated-tilt-family} with $\rho=2$] at fixed integer $\gamma\ge5$ and admissible delay $t_d\ge2t_0$. Decreasing $\beta\to0$ symmetrizes the envelope and lowers the single-mode channel occupation, but it also shrinks the normalization $\mathcal P_{A,0,\beta}(0)\propto\beta$, so the pulse width $w$ must grow fast enough for finite-delay corrections to remain small relative to $\mathcal P_{A,0,\beta}(0)$. This leads to the joint limit
\begin{equation}
 \beta\longrightarrow0,\qquad \frac{t_d+t_0}{w\beta}\longrightarrow0.
 \label{eq:asymmetric-dark-limit-condition}
\end{equation}

\emph{Single-mode reference.} In the single-mode limit (Sec.~\ref{sec:single-mode-shortcuts}), $\mathcal E_0(t)$ integrates $\varphi_{w,\beta}(t)-\varphi_{w,\beta}(w-t)$, matching the zero-offset balance $\mathcal C_0(t)$ of Eq.~\eqref{eq:general-cumulative-balance}. Writing $h_\beta(u)=w\varphi_{w,\beta}(wu)$ ($u\in[0,1]$), expanding around the symmetric profile $h_0(u)=u^2(1-u)^2$ gives $[h_\beta(u)-h_\beta(1-u)]/\beta\to\gamma u(1-u)(1-2u)$ uniformly (dominated by an integrable bound independent of $\beta$). Integrating from $0$ to $x=t/w$ and evaluating Eq.~\eqref{eq:core-tail} yields the uniform limits
\begin{equation}
 \begin{aligned}
  \frac{\mathcal E_0(wx)}{\beta}&\longrightarrow\frac{\gamma}{2}x^2(1-x)^2,\\
  \frac{\mathcal P_{A,0,\beta}(wx)}{\beta}&\longrightarrow\gamma\int_x^1 u^4(1-u)^4\dd u.
 \end{aligned}
 \label{eq:asymmetric-small-dressing-scaling}
\end{equation}
In particular, $\mathcal P_{A,0,\beta}(0)\sim\gamma\beta/630$, so the peak single-mode channel occupation $\max_t\mathcal E_0(t)^2/\mathcal P_{A,0,\beta}(0)$ scales as $O(\beta)$.

\emph{Uniform multimode comparison.} Subtracting $\mathcal C_0(t)$ from Eq.~\eqref{eq:general-positive-decomposition} leaves three mismatch terms: the delay shift in the reception area, the $2t_0$ emission-window shift combined with $U_K-1$, and the reception correction weighted by $1-P_K$. By Eq.~\eqref{eq:unified-rectangle-identities}, the weights $|U_K-1|\le1$ and $|1-P_K|\le3/2$ are bounded independently of $K$, while $\|\varphi_{w,\beta}\|_\infty=O(w^{-1})$, $\|\varphi_{w,\beta}'\|_1=O(w^{-1})$, and $\|s_A-\varphi_{w,\beta}\|_1=O(t_0/w)$ uniformly in $\beta$. Hence both the response and tail integrals satisfy $K$-uniform bounds
\begin{equation*}
 \begin{aligned}
  \max_{0\le t\le\tau}|\mathcal E_{A,K}(t)-\mathcal E_0(t)|&=O\!\left(\frac{t_d+t_0}{w}\right),\\
  \max_t|\mathcal P_{A,K}(t)-\mathcal P_{A,0,\beta}(t)|&\equiv\varepsilon_{\mathcal P}=O\!\left(\frac{t_d+t_0}{w}\right).
 \end{aligned}
\end{equation*}
Because the receiver profile is shifted by $T-w=t_d+2t_0$ and $|\mathcal P_{A,0,\beta}'|=O(w^{-1})$, this time shift contributes an error of the same order $O((t_d+t_0)/w)$ as $\varepsilon_{\mathcal P}$. After normalization, both node populations $\mathcal P_{A,K}(t)/\mathcal P_{A,K}(0)$ and $\mathcal P_{A,K}(T-t)/\mathcal P_{A,K}(0)$ therefore track the single-mode reference within $O\bigl((t_d+t_0)/(w\beta)\bigr)$, uniformly in $K$, which vanishes under Eq.~\eqref{eq:asymmetric-dark-limit-condition}. Excitation conservation therefore yields the $K$-uniform channel-occupation bound
\begin{equation}
 \max_{0\le t\le T}N_{\mathrm{ch},K}(t)
 \le C_\gamma\left(\beta+\frac{t_d+t_0}{w\beta}\right)
 \longrightarrow0,
 \label{eq:asymmetric-joint-population-limit}
\end{equation}
with $C_\gamma$ depending only on $\gamma$. Simultaneously, Eq.~\eqref{eq:asymmetric-small-dressing-scaling} shows that in scaled time $x=t/w$ the absorber population converges uniformly to the STIRAP-like dark-state profile $630\int_0^x u^4(1-u)^4\dd u$, and the emitter population to its complement.

\section{Propagator proof of the two-stage exchange}
\label{app:swap-proof}

This appendix derives the protected paths and the node block and proves the criterion for exact exchange used in Sec.~\ref{sec:chapter5-swap-construction}. We use the lossless single-excitation Hamiltonian of Eq.~\eqref{eq:core-hamiltonian}, with real controls and the paired integer spectrum $m=-K,\ldots,K$. The only effective-source requirement is a realizable exact half-transfer with the time-reversed effective absorption source $s_B(u)=s_A(T-u)$ and zero final channel occupation. Midpoint symmetry of $s_A$ and nonoverlap of the controls are not required. The proof therefore applies to the integer-delay, symmetric spectral-zero, and asymmetric spectral-zero routes.

\subsection{Two-stage propagator for exact exchange}

Write the auxiliary path as $\ket{\psi_f(u)}=U_f(u,0)\ket A$. At $\eta=1/2$, Eq.~\eqref{eq:core-fractional-controls-state} gives the half-transfer controls
\begin{equation*}
 \begin{aligned}
  g_{A,f}(u)&=\frac{s_A(u)}{\sqrt{\mathcal P_A(0)+\mathcal P_A(u)}},\\
  g_{B,f}(u)&=\frac{s_A(T-u)}{\sqrt{\mathcal P_A(T-u)}},
 \end{aligned}
\end{equation*}
mapping $\ket{\psi_f(0)}=\ket A$ to $\ket{\psi_f(T)}=\ket D=(\ket A-\ket B)/\sqrt2$ with $c_{m,f}(T)=0$. Let $H[g_A,g_B]$ denote Eq.~\eqref{eq:core-hamiltonian} with coupling $g_A$ at node $A$ and $g_B$ at node $B$, and define the real, symmetric operators
\begin{equation*}
 \begin{aligned}
 J&=\ket B\bra A+\ket A\bra B+\sum_m(-1)^m\ket{C_m}\bra{C_m},\\
 Z_A&=\mathbf 1-2\ket A\bra A.
 \end{aligned}
\end{equation*}
In Eq.~\eqref{eq:core-hamiltonian}, conjugation by $J$ exchanges the node kets and multiplies $\bra{C_m}$ by $(-1)^m$, giving the coupling factor $g_A\ket B+(-1)^mg_B\ket A$ and hence $JH[g_A,g_B]J=H[g_B,g_A]$. The sign flip on $\ket A$ gives $Z_AH[g_A,g_B]Z_A=H[-g_A,g_B]$. Both conjugations preserve the mode detunings. Let $H_f(u)=H[g_{A,f}(u),g_{B,f}(u)]$ be the auxiliary Hamiltonian. The controls in Eq.~\eqref{eq:main-two-stage-controls} then give
\begin{equation}
 \begin{aligned}
 H_1(u)&=H[g_{B,f}(T-u),g_{A,f}(T-u)]\\
       &=J H_f(T-u)J,\\
 H_2(u)&=H[-g_{B,f}(u),g_{A,f}(u)]\\
       &=Z_AJ H_f(u)JZ_A.
 \end{aligned}
 \label{eq:swap-proof-hamiltonians}
\end{equation}

Let $U_j(u,0)$ be the propagator generated by $H_j$. From Eq.~\eqref{eq:swap-proof-hamiltonians}, $H_1(u)J=JH_f(T-u)$ and $H_2(u)Z_AJ=Z_AJH_f(u)$. Since $H_f$ is real in the bare basis, the paths with inputs $-J\ket D=\ket D$ and $Z_AJ\ket A=\ket B$ are
\begin{equation}
 \begin{aligned}
 U_1(u,0)\ket D&=-J\ket{\psi_f(T-u)}^*,\\
 U_2(u,0)\ket B&=Z_AJ\ket{\psi_f(u)}.
 \end{aligned}
 \label{eq:swap-proof-protected-paths}
\end{equation}
Write $U_j=U_j(T,0)$ and $\ket S=(\ket A+\ket B)/\sqrt2$. Evaluating the paths at $u=T$ gives the endpoint relations $U_1\ket D=-J\ket A=-\ket B$, $U_2\ket B=-Z_A\ket D=\ket S$, and $U_2U_1\ket D=U_2(-\ket B)=-\ket S$, where $U_2$ acts on the full first-stage output.

The endpoint relations fix the output for $\ket D$. To obtain the output for the orthogonal input $\ket S$, we express $U_2$ in terms of $U_1$. Write $U_f=U_f(T,0)$ and take transposes in the bare basis. Since $H_f$ is real symmetric, each short-time factor $e^{-\ii H_f(u)\delta u}$ is symmetric. The schedule $H_f(T-u)$ places the factors in reverse order, giving $U_f^{\mathsf T}$. Applying the conjugations in Eq.~\eqref{eq:swap-proof-hamiltonians} gives
\begin{equation}
 \begin{aligned}
 U_1&=J U_f^{\mathsf T}J,\\
 U_2&=Z_AJ U_f JZ_A=Z_AU_1^{\mathsf T}Z_A,\\
 U_{\mathrm{tot}}&=Z_AU_1^{\mathsf T}Z_AU_1.
 \end{aligned}
 \label{eq:swap-proof-transpose}
\end{equation}
By unitarity, $U_1\ket S$ is orthogonal to $U_1\ket D=-\ket B$ and therefore has no $B$ component. The real-amplitude symmetry of Appendix~\ref{app:real-amplitudes} and normalization give
\begin{equation*}
 U_1\ket S=a_S\ket A+\sum_m c_{m,S}\ket{C_m},
\end{equation*}
with $a_S\in\mathbb R$, $c_{-m,S}=-c_{m,S}^*$, and $a_S^2+\sum_m|c_{m,S}|^2=1$.
Let $r=\sum_m[\operatorname{Re}c_{m,S}]^2$ as in Sec.~\ref{sec:chapter5-swap-construction}. The mode symmetry makes $\sum_m c_{m,S}^2$ real. Using $\operatorname{Re}(c^2)=2(\operatorname{Re}c)^2-|c|^2$ and noting that the bare-basis transpose $U_1^{\mathsf T}$ acts without complex conjugation, the output from $\ket S$ gives
\begin{equation}
 \begin{aligned}
 \bra S U_1^{\mathsf T}Z_AU_1\ket S
 &=-a_S^2+\sum_m c_{m,S}^2\\
 &=-a_S^2-\sum_m|c_{m,S}|^2+2r\\
 &=-1+2r.
 \end{aligned}
 \label{eq:swap-proof-bilinear-overlap}
\end{equation}
For input $\ket D$, the first stage gives $-\ket B$, which is invariant under $Z_A$, while $U_1\ket S$ has no $\ket B$ component so both off-diagonal overlaps vanish. Combining this with Eq.~\eqref{eq:swap-proof-bilinear-overlap} gives the diagonal node block $\left.U_1^{\mathsf T}Z_AU_1\right|_{D,S}=\operatorname{diag}(1,-1+2r)$ in the $(\ket D,\ket S)$ basis.

Applying the leftmost $Z_A$ in Eq.~\eqref{eq:swap-proof-transpose} maps $\ket D\mapsto-\ket S$ and $\ket S\mapsto-\ket D$, yielding the node output $(1-2r)\ket D$ for input $\ket S$ with residual channel population $4r(1-r)$ by unitarity. Transforming back to the bare basis $(\ket A,\ket B)$ immediately yields Eq.~\eqref{eq:main-swap-block}. For either bare input, the target and original node populations are $(1-r)^2$ and $r^2$, leaving $2r(1-r)$ in the channel. Because $0\le r\le1$, exact bidirectional exchange ($\ket A\mapsto-\ket B$, $\ket B\mapsto\ket A$) occurs if and only if $r=0$.

\subsection{Explicit expression for the exchange residual}

The preceding subsection gives the target population $(1-r)^2$ and thus the swap infidelity $2r-r^2$. To evaluate it for a given protocol, we express $r$ in terms of the sine moments of the first-stage dynamics from $\ket B$.

For first-stage input $\ket D$, Eq.~\eqref{eq:swap-proof-protected-paths} gives $a_D(u)=-b_f(T-u)$ and $b_D(u)=-a_f(T-u)$, which yield $c_{m,D}(T)=0$ by time reflection of the exact half-transfer. Since $\ket S=\ket D+\sqrt2\ket B$, linearity gives $c_{m,S}(T)=\sqrt2c_{m,B}(T)$. Integrating the channel-mode equation in Eq.~\eqref{eq:core-amplitude-equations} for first-stage input $\ket B$ (whose node amplitudes $a_B,b_B$ remain real by Appendix~\ref{app:real-amplitudes}) gives
\begin{equation*}
 \begin{aligned}
 c_{m,B}(T)&=-\ii\int_0^T e^{-\ii m\Delta(T-u)}\\
 &\quad\times\bigl[g_{B,1}(u)b_B(u)+(-1)^mg_{A,1}(u)a_B(u)\bigr]\dd u,
 \end{aligned}
\end{equation*}
whose real part reproduces the sine moment in Eq.~\eqref{eq:main-swap-residual-integral}. The $m=0$ real part vanishes and the real parts for $m$ and $-m$ have equal squares. Substituting $c_{m,S}(T)=\sqrt2c_{m,B}(T)$ into the definition of $r$ gives $r=4\sum_{m=1}^{K}[\operatorname{Re}c_{m,B}(T)]^2$ for contiguous stages, establishing Eq.~\eqref{eq:main-swap-residual-integral}.

For a wait $t_{\mathrm{w}}$ between stages, define the free propagator $V$ to be the identity on the nodes and $V\ket{C_m}=e^{-\ii m\Delta t_{\mathrm{w}}}\ket{C_m}$. The overlap in Eq.~\eqref{eq:swap-proof-bilinear-overlap} becomes $\bra S U_1^{\mathsf T}Z_AVU_1\ket S$. The paired-mode symmetry is preserved by $V^{1/2}$, so the swap infidelity $2r-r^2$ uses the residual
\begin{equation}
 r(T,t_{\mathrm{w}})=2\sum_{m=1}^{K}
 \bigl[\operatorname{Re}(e^{-\ii m\Delta t_{\mathrm{w}}/2}c_{m,S}(T))\bigr]^2.
 \label{eq:swap-proof-waiting-residual}
\end{equation}
This residual is periodic in $t_{\mathrm{w}}$ with period $2t_0$, so a single period suffices to select the analytic $m=\pm1$ cancellation wait used in Fig.~\ref{fig:chapter5-asymmetric-duration} (as well as any further optimization over all mode pairs).

\subsection{Decoupling from initial channel excitations}

For passive linear cavities, the single-excitation propagator $U=U_{\mathrm{tot}}$ also governs the Heisenberg evolution of the annihilation operators; its node rows are
\begin{equation}
 \begin{aligned}
 \hat a_A(2T)&=-r\hat a_A(0)+(1-r)\hat a_B(0)\\
 &\quad+\sum_m U_{AC_m}\hat c_m(0),\\
 \hat a_B(2T)&=(r-1)\hat a_A(0)+r\hat a_B(0)\\
 &\quad+\sum_m U_{BC_m}\hat c_m(0).
 \end{aligned}
 \label{eq:swap-proof-node-operators}
\end{equation}
Row normalization and Eq.~\eqref{eq:main-swap-block} give $\sum_m|U_{XC_m}|^2=1-r^2-(1-r)^2=2r(1-r)$ for either node $X=A,B$.
For independent thermal channel modes of equal mean occupation $\bar n$, the added mean photon number is therefore $n_X^{\mathrm{th}}=2\bar n\,r(1-r)$, proving Eq.~\eqref{eq:main-thermal-residual}. For unequal occupations, the mode-resolved expression is
\begin{equation}
 n_X^{\mathrm{th}}=\sum_m\bar n_m|U_{XC_m}|^2
 \le2\bar n_{\max}\,r(1-r).
 \label{eq:swap-proof-unequal-thermal}
\end{equation}
At $r=0$, every channel coefficient in both node rows vanishes, so the operator map reduces to $\hat a_A(2T)=\hat a_B(0)$ and $\hat a_B(2T)=-\hat a_A(0)$. Thus arbitrary bosonic input states, including their correlations with an external reference, are exchanged with known local phases and without dependence on the initial channel state. 

\section{Effective-source inversion for general finite spectra}
\label{app:general-mode-inversion}

How far does ESI extend beyond the equidistant, uniform-coupling model of Sec.~\ref{sec:unified-framework}? Here we generalize the inversion and completeness criteria to an arbitrary finite set of channel modes with mode-dependent complex port weights, detuned nodes, and complex controls. Two main differences emerge: the real parts of the source-response products determine node populations while the imaginary parts drive node phases (imposing an endpoint phase-alignment constraint for bounded frequency chirp), and mode-dependent weights or nonuniform detunings generally prevent a single delay from closing every mode simultaneously.

\subsection{General multimode causal response}

Let $\mathcal M$ be an arbitrary finite set of mode indices with independent real detunings $\omega_m$ and node detunings $\delta_A,\delta_B$ in the rotating frame (no spectral symmetry or zero-detuning mode is required). With complex controls $g_A(t),g_B(t)$ and complex mode weights $v_{Am},v_{Bm}$, the single-excitation Hamiltonian reads
\begin{equation}
 \begin{aligned}
 H(t)={}&\delta_A\ket A\bra A+\delta_B\ket B\bra B
 +\sum_{m\in\mathcal M}\omega_m\ket{C_m}\bra{C_m}\\
 &+\sum_{m\in\mathcal M}\bigl\{
 [v_{Am}g_A(t)\ket{C_m}\bra A\\
 &\hspace{3.6em}+v_{Bm}g_B(t)\ket{C_m}\bra B]
 +\mathrm{h.c.}\bigr\}.
 \end{aligned}
 \label{eq:general-mode-hamiltonian}
\end{equation}
When the relative interport phase takes the uniform form $m\theta$ (for instance, the azimuthal angle $\theta$ between ports in a ring waveguide~\cite{Hazra2021}, reducing to $\theta=\pi$ in Sec.~\ref{sec:source-response-inversion}), taking port $B$ as phase reference gives
\begin{equation}
 v_{Am}=\rho_{Am}e^{\ii m\theta},\qquad
 v_{Bm}=\rho_{Bm},
 \label{eq:general-mode-port-weights}
\end{equation}
with nonnegative magnitudes $\rho_{Am},\rho_{Bm}$, though the inversion below holds for arbitrary complex weights.

Starting from $a(0)=1$, $b(0)=c_m(0)=0$, define the effective sources (supported on $[0,\tau]$ and $[t_d,T]$, $\tau\le T$) and rephased amplitudes by
\begin{equation}
 g_A a=\alpha s_A,\qquad g_B b=-\alpha s_B,\qquad c_m=\alpha e^{\ii m\theta}\bar c_m,
 \label{eq:general-mode-source-definitions}
\end{equation}
with $\alpha>0$ (and $\theta$ an arbitrary phase convention for general weights). Integrating $\ii\dot c_m=\omega_m c_m+\alpha(v_{Am}s_A-v_{Bm}s_B)$ gives
\begin{equation}
 \begin{aligned}
  \bar c_m(t)&=-\ii e^{-\ii m\theta}\int_0^t e^{-\ii\omega_m(t-t')}\\
  &\qquad\times\bigl[v_{Am}s_A(t')-v_{Bm}s_B(t')\bigr]\dd t'.
 \end{aligned}
 \label{eq:general-mode-response}
\end{equation}
The local responses $\mathcal E_j(t)=\ii\sum_{m\in\mathcal M}v_{jm}^*e^{\ii m\theta}\bar c_m(t)$ ($j=A,B$) then take the causal convolution form
\begin{equation}
 \begin{aligned}
  \mathcal E_j(t)&=\int_0^t\bigl[K_{jA}(t-t')s_A(t')\\
  &\qquad-K_{jB}(t-t')s_B(t')\bigr]\dd t',\\
  K_{jk}(t')&=\sum_{m\in\mathcal M}v_{jm}^*v_{km}e^{-\ii\omega_m t'}.
 \end{aligned}
 \label{eq:general-mode-port-kernels}
\end{equation}

\subsection{Complex-amplitude reconstruction}

From Eq.~\eqref{eq:general-mode-hamiltonian}, $\dot a=-\ii\delta_A a-\alpha g_A^*\mathcal E_A$ and $\dot b=-\ii\delta_B b-\alpha g_B^*\mathcal E_B$. Multiplying by $a^*$ and $b^*$ and inserting Eq.~\eqref{eq:general-mode-source-definitions} yields
\begin{equation}
 \begin{aligned}
  a^*\dot a&=-\ii\delta_A|a|^2-\alpha^2s_A^*\mathcal E_A,\\
  b^*\dot b&=-\ii\delta_B|b|^2+\alpha^2s_B^*\mathcal E_B.
 \end{aligned}
 \label{eq:general-mode-node-products}
\end{equation}
We impose complete emission by setting the residual emitter population $|a(\tau)|^2=0$ when integrating twice the real part of Eq.~\eqref{eq:general-mode-node-products} (with the receiver initially empty, $b(0)=0$). This gives $|a|^2=\alpha^2\mathcal P_A$ and $|b|^2=\alpha^2\mathcal P_B$, with real population integrals
\begin{equation}
 \begin{aligned}
  \mathcal P_A(t)&=2\int_t^{\tau}\operatorname{Re}[s_A^*(t')\mathcal E_A(t')]\dd t',\\
  \mathcal P_B(t)&=2\int_0^t\operatorname{Re}[s_B^*(t')\mathcal E_B(t')]\dd t',
 \end{aligned}
 \label{eq:general-mode-populations}
\end{equation}
extended by $\mathcal P_A(t)=0$ for $t\ge\tau$, and normalization $\alpha=1/\sqrt{\mathcal P_A(0)}$.

Writing $a=\alpha\sqrt{\mathcal P_A}\,e^{\ii\phi_A}$ and $b=-\alpha\sqrt{\mathcal P_B}\,e^{\ii\phi_B}$, the imaginary parts of Eq.~\eqref{eq:general-mode-node-products} govern the node phases wherever the populations are positive:
\begin{equation}
 \begin{aligned}
  \dot\phi_A&=-\delta_A-\frac{\operatorname{Im}[s_A^*\mathcal E_A]}{\mathcal P_A},\\
  \dot\phi_B&=-\delta_B+\frac{\operatorname{Im}[s_B^*\mathcal E_B]}{\mathcal P_B},
 \end{aligned}
 \label{eq:general-mode-phases}
\end{equation}
with $\phi_A(0)=0$ and $\phi_B$ integrated backward from the desired output phase $\phi_B(T)$ on the final connected component of $\{\mathcal P_B>0\}$ (and an independent constant on any earlier component). Substituting back into Eq.~\eqref{eq:general-mode-source-definitions} yields the generalized inversion
\begin{equation}
 \begin{aligned}
  g_A(t)&=\frac{s_A(t)e^{-\ii\phi_A(t)}}{\sqrt{\mathcal P_A(t)}},
  &a(t)&=\sqrt{\frac{\mathcal P_A(t)}{\mathcal P_A(0)}}e^{\ii\phi_A(t)},\\
  g_B(t)&=\frac{s_B(t)e^{-\ii\phi_B(t)}}{\sqrt{\mathcal P_B(t)}},
  &b(t)&=-\sqrt{\frac{\mathcal P_B(t)}{\mathcal P_A(0)}}e^{\ii\phi_B(t)},\\
  c_m(t)&=\frac{e^{\ii m\theta}\bar c_m(t)}{\sqrt{\mathcal P_A(0)}}.
 \end{aligned}
 \label{eq:general-mode-inversion}
\end{equation}

\emph{Endpoint phase-rate regularity.} Where a population vanishes, Eq.~\eqref{eq:general-mode-phases} can produce a singular chirp even when the control magnitude remains bounded. Specifically, if $s_B(t)\simeq c\,(t-t_d)^\nu$ ($\nu>0$) near absorption onset with $\operatorname{Re}[c^*\mathcal E_B(t_d)]>0$, then $\mathcal P_B(t)\propto(t-t_d)^{\nu+1}$ and
\begin{equation*}
 \dot\phi_B(t)\simeq\frac{\nu+1}{2}\,
 \frac{\operatorname{Im}[c^*\mathcal E_B(t_d)]}{\operatorname{Re}[c^*\mathcal E_B(t_d)]}\,
 \frac{1}{t-t_d}.
\end{equation*}
Unless $\operatorname{Im}[c^*\mathcal E_B(t_d)]=0$, $\phi_B$ diverges logarithmically (preventing a continuous control limit at $\nu=1$ and causing a $1/(t-t_d)$ frequency divergence whenever $\partial_t\arg s_B=o((t-t_d)^{-1})$, or even stronger singularities if $\operatorname{Re}[c^*\mathcal E_B(t_d)]=0$). Repeating this analysis as $t\to\tau^-$ shows that bounded phase rates $\dot\phi_A,\dot\phi_B$ require the endpoint phase-alignment conditions
\begin{equation}
 \begin{gathered}
  \operatorname{Im}[s_B^*\mathcal E_B]=O(\mathcal P_B)\quad(t\to t_d^+),\\
  \operatorname{Im}[s_A^*\mathcal E_A]=O(\mathcal P_A)\quad(t\to\tau^-),
 \end{gathered}
 \label{eq:general-mode-phase-alignment}
\end{equation}
which hold identically for the real model of Sec.~\ref{sec:unified-framework} ($\omega_m=m\Delta$, $\delta_A=\delta_B=0$, $\rho_{Am}=\rho_{Bm}=1$, $\theta=\pi$).

\subsection{Necessary and sufficient conditions for exact transfer}
\label{app:general-completeness}

Generalizing conditions~(i)--(iii) of Theorem~\ref{thm:completeness}, a prescribed bounded measurable complex source pair $(s_A,s_B)$ is realized by bounded measurable complex controls achieving exact transfer to $\ket{\psi(T)}=-e^{\ii\phi_B(T)}\ket B$ (with complete emission $|a(\tau)|^2=0$ and an initially empty receiver $b(0)=0$) if and only if:
\begin{itemize}
 \item \emph{Mode closure:} $\bar c_m(T)=0$ for every $m\in\mathcal M$;
 \item \emph{Physical populations:} $\mathcal P_A(0)>0$ with $\mathcal P_A(t)\ge0$ and $\mathcal P_B(t)\ge0$ everywhere;
 \item \emph{Bounded coupling:} for some finite coupling bound $g_*>0$, $|s_A(t)|\le g_*\sqrt{\mathcal P_A(t)}$ and $|s_B(t)|\le g_*\sqrt{\mathcal P_B(t)}$
 for almost every $t$.
\end{itemize}
Bounded endpoint phase rates additionally require Eq.~\eqref{eq:general-mode-phase-alignment}. The proof directly parallels Appendix~\ref{app:completeness-proof}, with the continuous node phases $\phi_A,\phi_B$ playing the role of the real sign convention (even if a phase diverges at a zero boundary, the amplitudes remain absolutely continuous by boundedness of the node derivatives).

With $\widetilde h(\omega)=\int_0^T e^{\ii\omega t}h(t)\dd t$, Eq.~\eqref{eq:general-mode-response} turns mode closure into the linear spectral constraint
\begin{equation}
 v_{Am}\widetilde s_A(\omega_m)=v_{Bm}\widetilde s_B(\omega_m)
 \qquad\text{for all }m\in\mathcal M,
 \label{eq:general-mode-closure}
\end{equation}
which is satisfied, for instance, by placing common spectral zeros at $\omega_m$. For a scaled delayed copy $s_B(t)=\lambda_0 s_A(t-t_d)$ ($\lambda_0\in\mathbb C$, $T\ge\tau+t_d$) under Eq.~\eqref{eq:general-mode-port-weights}, Eq.~\eqref{eq:general-mode-closure} becomes
\begin{equation}
 \bigl[\rho_{Am}e^{\ii m\theta}-\lambda_0\rho_{Bm}e^{\ii\omega_m t_d}\bigr]\widetilde s_A(\omega_m)=0.
 \label{eq:general-mode-delayed-closure}
\end{equation}
Because nonuniform mode detunings or mode-dependent port weights generally cannot be compensated by a single delay $t_d$, closed-form generalizations of the Sec.~\ref{sec:perfect-conditions} protocol families to arbitrary dispersive channels remain an open problem where ESI provides exact linear and integral constraints for numerical optimal control.

%

\end{document}